\documentclass[aps,pra,reprint,amsmath,amssymb,longbibliography,superscriptaddress,floatfix]{revtex4-2}
\usepackage{amsthm,bm,mathtools}
\usepackage{graphicx,xcolor}
\usepackage{microtype}
\usepackage[bookmarksdepth=3,colorlinks=true,linkcolor=blue!45!black,citecolor=blue!45!black,urlcolor=blue!45!black]{hyperref}
\usepackage{hypcap}
\ifdefined\pdfglyphtounicode
  \InputIfFileExists{glyphtounicode-cmex.tex}{}{}
\fi
\hypersetup{pdftitle={Squared errors in joint measurements of three sharp binary observables with exactly two anticommuting pairs},pdfauthor={Jin Cai and Sixia Yu}}
\newtheorem{theorem}{Theorem}
\newtheorem{lemma}{Lemma}
\newtheorem{corollary}{Corollary}
\begin{document}
\title{Squared errors in joint measurements of three sharp binary observables\texorpdfstring{\\}{ }with exactly two anticommuting pairs}
\author{Jin Cai}
\affiliation{Department of Modern Physics and National Laboratory for Physical Sciences at Microscale,
University of Science and Technology of China, Hefei, Anhui 230026, China}

\author{Sixia Yu}
\email[Contact author: ]{yusixia@ustc.edu.cn}
\affiliation{Department of Modern Physics and National Laboratory for Physical Sciences at Microscale,
University of Science and Technology of China, Hefei, Anhui 230026, China}
\affiliation{Hefei National Laboratory,
University of Science and Technology of China,
Hefei 230088, China}
\date{December 18, 2026}
\begin{abstract}
We study joint approximations to three pairwise noncommuting sharp binary
observables with exactly two anticommuting pairs. Each error is the
square of the sum of absolute differences between target and readout probabilities.
We compare errors maximized separately with the error vectors of all inputs
maximizing a positively weighted sum for each apparatus. For two oblique
qubit spins and a third normal to their plane, we construct the individual Pareto
surface and determine when one planar readout must copy the other up to
relabeling. We find the exact interval of axial weights for which every
measurement minimizing the worst-case loss covers the full common-state
Pareto triangle as the input varies. Outside it, higher-loss Pareto points
approach every point of the minimum-loss segment. In finite dimensions one
qubit block fixes the individual error region. Another can raise the minimum
loss or enlarge the set of error allocations at unchanged loss. Duplicating
a qubit block preserves the individual region, minimum loss and all minimizing
allocations for every choice of positive weights. Yet for each oblique pair there is an
interval of weights on which the second copy lowers the least axial error
at zero planar errors. This change in the full Pareto boundary
requires a measurement coupling the copies and a pure entangled input.
\end{abstract}
\maketitle

\section{Introduction}\label{sec:introduction}

How well can one apparatus measure three spin components?
Compatibility means that classical processing of one
parent measurement reproduces all target distributions
on every input~\cite{guhne2023}. Noncommuting sharp
observables are incompatible~\cite{heinosaari2008}. We seek
joint approximations to three such binary observables
with exactly two anticommuting pairs. For a qubit these
are two oblique spins and the spin normal to their plane.

We can test each readout on its own worst input or ask
how the errors combine on one state. For outcomes $\pm1$
the full statistical $\ell^1$ distance equals the absolute
difference of the mean signs. Squaring preserves individual
error orderings but can change which inputs maximize a sum.
Measure one planar spin exactly and toss fair coins for the
other two signs. Their target axes are orthogonal, so the
distances are $|u|,|v|$ for Bloch projections $u,v$ with
$u^2+v^2\le1$. Each reaches one on its own axis. Their
sum peaks at $|u|=|v|=1/\sqrt2$, whereas the sum of
squares peaks on the whole unit circle. Giving one
square more weight selects only the poles of its axis.

For nondegenerate sharp targets in finite dimensions,
Schwonnek, Reeb, and Werner~\cite{schwonnek2016} characterized
the region of separately maximized transport costs by
supporting hyperplanes. For individual $\ell^1$ errors, Yu and
Oh~\cite{yuoh2014} derived the tradeoff for sharp qubit pairs
and Reardon-Smith~\cite{reardon2019} obtained the region
for three orthogonal Pauli observables.

Barchielli, Gregoratti, and Toigo~\cite{bgt2018} minimized
the worst-case sum of relative entropies from target to
marginal distributions on a common input.
Ma \emph{et al.}~\cite{ma2016} tested a qubit-pair bound
with costs summed on one input before maximization. Their squared
Wasserstein distance of order two~\cite{blw2014} is twice
the full $\ell^1$ distance since moving mass between signs
costs four per unit.

For qubit triples the Bloch formulas of Qin
\emph{et al.}~\cite{qin2019} and Qin and Fei~\cite{qin2022}
use this same cost for unbiased approximations. In
Ref.~\cite{qin2019} the factor of two in Eq.~(2) is absent
from the definition before Eq.~(1). External numbering
refers to the listed arXiv versions. Yu \emph{et al.}~\cite{yu2023}
allowed bias. In the perpendicular geometry of
Refs.~\cite{qin2022,yu2023}, averaging gives a symmetric
optimum for the worst-case sum of absolute mean differences
(Theorem~3 and Eq.~(10b) of Ref.~\cite{yu2023}).
Mao \emph{et al.}~\cite{mao2023} tested a triple bound with
single photons.

For squared $\ell^1$ distances we follow Cai and
Yu~\cite{caiyu2026}. For each apparatus we retain the
error vector of every input maximizing a fixed positively
weighted sum. These vectors form the common-state error
region. On its global strong lower Pareto boundary no
error can decrease without another increasing.
Cai and Yu proved that this boundary is a segment for
any incompatible sharp binary pair. For
pairwise anticommuting targets it is a full simplex
exactly when the minimum worst-case loss does not exceed
the smallest weight. Otherwise higher-loss Pareto points
approach the entire proper face attained at minimum loss.
In both settings the intercept vectors of full boundary
simplices are exactly the strictly positive individual
Pareto points.

For our triple the minimum worst-case loss fixes a
supporting plane. Its attainable part is the minimum-loss
slice. The weights can change the maximizing inputs and
hence the region. Do the entire individual region and the
minima and slices for \emph{all} positive weights determine
the full common-state Pareto boundary?

Section~\ref{sec:framework} defines both evaluations.
In Sec.~\ref{sec:individual} we show that every individually
Pareto-optimal qubit approximation preserves the planar
and axial decomposition. Using the compatibility criterion
of Yu and Oh~\cite{yuoh2013}, we construct the individual
surface. Section~\ref{sec:common} relates its two parts to
complete triangles and minimum-loss segments.
Section~\ref{sec:fd-common} shows how another block can
move the supporting plane or enlarge its slice. Even an
identical copy can change the boundary above the plane
while preserving all slices. Section~\ref{sec:conclusions}
summarizes the implications.

\section{Errors and their Pareto boundaries}\label{sec:framework}
On a complex Hilbert space $\mathcal H$ of finite dimension $d$,
let $A_j=A_j^\dagger$, $A_j^2=I$ for $j=1,2,3$. Our three
sharp binary targets satisfy
\begin{equation}\label{eq:targets}
 \begin{gathered}
 \{A_1,A_3\}=\{A_2,A_3\}=0,\\
 [A_1,A_2]\ne0,\qquad \{A_1,A_2\}\ne0 .
 \end{gathered}
\end{equation}
Both nonzero conditions concern the full space. The target
effects are $(I\pm A_j)/2$.

Identify a binary measurement with the difference $N_j$ of
its two effects $(I\pm N_j)/2$. A \emph{compatible approximation}
$N=(N_j)_j$ obtains all three marginals by stochastic readouts
of a single \emph{parent measurement}, a positive operator-valued
measure. Sampling the three signs independently
conditional on the parent outcome gives a \emph{joint measurement}
$G$ on $\nu\in\{-1,1\}^3$ with
\begin{equation}\label{eq:parent-definition}
 G_\nu\ge0,\qquad \sum_\nu G_\nu=I,\qquad N_j=\sum_\nu\nu_jG_\nu .
\end{equation}
Conversely, use $G$ as the parent and report the coordinates
of $\nu$. We allow all compatible approximations, including
biased marginals and couplings between subspaces.
The targets are pairwise incompatible. A sharp marginal
commutes with every other marginal [Ref.~\cite{heinosaari2008},
Proposition~8] because each joint effect lies below one
of its projections and is supported on its range.

For $H_j=N_j-A_j$ the two probability differences in
state $\rho$ are $\pm\operatorname{Tr}(\rho H_j)/2$.
We take the \emph{marginal error} to be the square of the full
statistical $\ell^1$ distance $\sum_{a=\pm1}|p_a-p'_a|$
between target and marginal distributions. Thus
\begin{equation}\label{eq:loss}
 q^N(\rho)=\bigl(q_j^N(\rho)\bigr)_{j=1}^3,\qquad
 q_j^N(\rho)=[\operatorname{Tr}(\rho H_j)]^2 .
\end{equation}
Only the marginals enter. We suppress $N$ when clear and
use the two evaluations of Ref.~\cite{caiyu2026}, Sec.~II.

\emph{Individual evaluation.}
Maximizing each coordinate separately gives one
\emph{individual worst-case error vector} $Q^{\rm ind}(N)$
per approximation. By the spectral theorem,
\begin{equation}\label{eq:individual}
 Q_j^{\rm ind}(N)=\max_\rho q_j^N(\rho)=\|N_j-A_j\|^2 .
\end{equation}
Here $\|\cdot\|$ denotes the operator norm. A state
attains the maximum exactly when supported on a single
eigenspace of $H_j$ at an eigenvalue of largest magnitude.
These states may differ across targets. The region is
$\mathcal A=\{Q^{\rm ind}(N):N\text{ compatible}\}$.

\emph{Common-state evaluation.}
Fix weights $\alpha_j>0$. Maximizing the weighted loss
$\alpha\cdot q^N(\rho)$ gives the \emph{worst-case common loss}
and the set of \emph{maximizing states},
\[
 W_\alpha(N)=\max_\rho\alpha\cdot q^N(\rho),\quad
 M_\alpha(N)=\underset{\rho}{\operatorname{argmax}}\,\alpha\cdot q^N(\rho).
\]
We retain the \emph{common-state error vector} $y=q^N(\rho)$
of every maximizing state, including mixed states. This gives
the common-state error region
\begin{equation}\label{eq:common-region}
 \mathcal C_\alpha=\bigcup_{N\text{ compatible}}
 \{q^N(\rho):\rho\in M_\alpha(N)\}.
\end{equation}
Only the weight ratios matter since a common positive factor
rescales $W_\alpha$ and leaves $M_\alpha$ unchanged.
Testing each individual maximizing state and using $q_j^N\le Q_j^{\rm ind}$
give, for the same $N$,
\begin{equation}\label{eq:fixed-device-bounds}
 \max_j\alpha_j Q_j^{\rm ind}\le W_\alpha(N)\le\alpha\cdot Q^{\rm ind}.
\end{equation}
Equality on the right holds exactly when one state attains
all three individual maxima.

\emph{Global strong lower Pareto boundary.}
A vector $x'$ dominates $x$ if $x'\le x$ coordinatewise
and $x'\ne x$. For either region $\mathcal R$ we seek
\begin{equation}\label{eq:pareto}
 \operatorname{Min}\mathcal R
 =\{x\in\mathcal R:\nexists\,x'\in\mathcal R,\ x'\leq x,\ x'\ne x\}.
\end{equation}
All points compete, including those with zero coordinates.
Call $N$ \emph{individually Pareto optimal} if
$Q^{\rm ind}(N)\in\operatorname{Min}\mathcal A$. The measurement realizes
$Q^{\rm ind}(N)$ and every $q^N(\rho)$ for $\rho\in M_\alpha(N)$
in the respective regions.

Both regions are compact~\cite{caiyu2026}. Indeed joint
measurements and states range over compact sets, and the
maximizing condition is closed by continuity of $W_\alpha$.
Thus every $y\in\mathcal R$ has a Pareto point $x\le y$,
obtained by minimizing the coordinate sum over
$\{x\in\mathcal R:x\le y\}$.

\section{Individual worst-case errors}\label{sec:individual}
\subsection{The qubit surface and its measurements}\label{sec:atlas}

Fix the accuracy of the third readout. How well can we
then approximate the two planar targets?

With Pauli matrices $\bm\sigma=(\sigma_x,\sigma_y,\sigma_z)$ write
$\rho=(I+\bm r\cdot\bm\sigma)/2$, $|\bm r|\le1$.
Anticommutation excludes trivial targets, so
\[
 A_j=\bm a_j\cdot\bm\sigma,\qquad
 N_j=x_j I+\bm n_j\cdot\bm\sigma,
\]
where $|\bm a_j|=1$ and $|x_j|+|\bm n_j|\le1$.
Let $H$ be the plane normal to $\bm a_3$. The Pauli product
rule puts $\bm a_1,\bm a_2$ in $H$. Reverse target 2 and
its readout together if needed, so that
\begin{equation}\label{eq:geometry}
 0<g=\bm a_1\cdot\bm a_2<1,\qquad
 \Delta=\sqrt{1-g^2}.
\end{equation}
Orthogonal changes of Bloch coordinates preserve positivity,
including reflections, so only $g$ matters.
With $B_j=\bm a_j-\bm n_j$, the residual operator is
$H_j=x_jI-B_j\cdot\bm\sigma$. Equations~\eqref{eq:loss}
and \eqref{eq:individual} give
\begin{equation}\label{eq:bloch}
 q_j=(B_j\cdot\bm r-x_j)^2,\qquad Q_j^{\rm ind}=(|B_j|+|x_j|)^2 .
\end{equation}

\emph{What optimality forces.}
Removing all biases $x_j$ at fixed $\bm n_j$ preserves
compatibility of binary qubit triples [Yu \emph{et al.}~\cite{yu2023}, arXiv v3,
p.~2, lemma following Eq.~(4)]. Indeed, for
$G_\nu=\pi_\nu I+\bm z_\nu\cdot\bm\sigma$ average the
joint effects with $\pi_{-\nu} I-\bm z_{-\nu}\cdot\bm\sigma$.
Positivity follows from $|\bm z_\nu|\le\pi_\nu$.
By \eqref{eq:bloch} only the biased coordinates change,
all strictly improving. Every individually Pareto-optimal
approximation is thus unbiased. Its marginals are unique at fixed $Q^{\rm ind}$,
since mixing distinct solutions equally would improve each
differing coordinate by strict convexity of $|B_j|^2$.

A half turn about $\bm a_3$ followed by reversal of signs
1 and 2 fixes the targets and preserves $Q^{\rm ind}$. Uniqueness
forces the marginals to be invariant. Reversing sign 3
would improve a negative axial coefficient, so
\begin{equation}\label{eq:block}
 \bm n_1,\bm n_2\in H,\qquad \bm n_3=c\bm a_3,\quad 0\le c\le1 .
\end{equation}

\emph{How much planar accuracy remains?}
For unbiased qubit marginals with $\bm n_3$ perpendicular
to both planar vectors, Yu and Oh~\cite{yuoh2013},
Example~2, Eq.~(17), give the necessary and sufficient
condition (their $\bm\lambda_j=\bm n_j$)
\begin{equation}\label{eq:body}
 \Lambda=\frac{|\bm n_1+\bm n_2|+|\bm n_1-\bm n_2|}{2},
 \qquad \Lambda^2+c^2\le1 .
\end{equation}
Fixing the axial error $(1-c)^2$ sets the bound
$\Lambda\le s=\sqrt{1-c^2}$. By homogeneity the planar
compatibility region shrinks by the factor $s$ from
the ordinary pair region at $s=1$ (a fair third sign)
to zero at $s=0$ (a sharp third readout). Pareto
optimality requires $\Lambda=s$, since slack allows a larger
$c$ at unchanged planar errors.

\emph{Equal and opposite signs.}
Saturation also fixes how often the planar signs agree.
Group the outcomes by $\eta=\nu_1\nu_2=\pm1$ and put
$\bm b_\eta=(\bm n_1+\eta\bm n_2)/2$. Let $\bm d_\eta$
be the unit vector along $\bm b_\eta$ (arbitrary in $H$
at zero). For joint effects realizing \eqref{eq:block},
\begin{equation}\label{eq:sign-vectors}
 \begin{aligned}
 \bm t_\nu&=\nu_1 \Lambda\bm d_{\nu_1\nu_2}+\nu_3 c\bm a_3,\\
 \Lambda^2+c^2&=\sum_\nu\bm t_\nu\cdot\bm z_\nu
 \le\sqrt{\Lambda^2+c^2}\sum_\nu\pi_\nu .
 \end{aligned}
\end{equation}
Here $\bm b_\eta=\sum_{\nu_1\nu_2=\eta}\nu_1\bm z_\nu$
and $\sum_\nu\pi_\nu=1$. At saturation $|\bm t_\nu|=1$
and $\bm t_\nu\cdot\bm z_\nu=\pi_\nu$ term by term, so
$\bm z_\nu=\pi_\nu\bm t_\nu$. Taking the component of
$\bm b_\eta$ along $\bm d_\eta$ gives the group probability on $I/2$,
\begin{equation}\label{eq:sign-mass}
 w_\eta=\sum_{\nu_1\nu_2=\eta}\pi_\nu
       =|\bm b_\eta|/s\qquad(s>0).
\end{equation}

\begin{figure}[!htbp]
\capstart
\centering
\includegraphics[width=\columnwidth,trim=0 10bp 0 0]{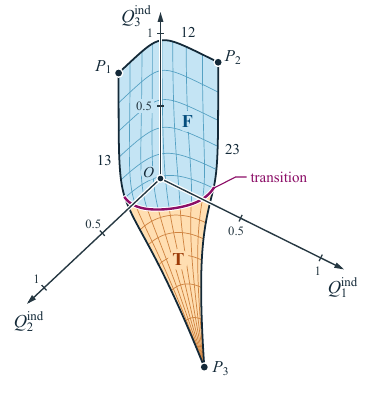}
\caption{\label{fig:charts}Individual Pareto boundary at $g=4/5$.
The three axes start at $O=(0,0,0)$ and use the same
scale before orthographic projection. They pass in front
of the surface. The mesh follows curves of fixed $s$ and
fixed $(p,q)$ in F (blue) and T (orange). The purple transition
$s=g/\sqrt{1+2pq\Delta}$ joins
$((1-g)^2,\Delta^2,(1-\Delta)^2)$ to its reflection under
$Q_1^{\rm ind}\leftrightarrow Q_2^{\rm ind}$. The dark arcs
protect $12$ ($s=1$), $13$ ($p=1$) and $23$ ($q=1$).
The transition belongs to T. At $P_j$ readout $j$ is exact.}
\end{figure}

\emph{From the pair to the surface.}
At $s=1$ Yu and Oh~\cite{yuoh2014}, Eq.~(1), give the sharp
pair bound for $p,q\ge0$, $p^2+q^2=1$,
\begin{equation}\label{eq:pair-support}
 p\sqrt{Q_1^{\rm ind}}+q\sqrt{Q_2^{\rm ind}}
 \ge\sqrt{1+2pq\Delta}-1 .
\end{equation}
Their distances are our unsquared individual errors and
$|\bm a_1\times\bm a_2|=\Delta$. The support coefficients
$p,q$ label the pair boundary independently of the
common-state weights $\alpha_j$. Each choice traces a
curve as $s$ decreases (Fig.~\ref{fig:charts}).

\begin{theorem}\label{thm:atlas}
For $0<g<1$ and $\Delta=\sqrt{1-g^2}$,
the global strong lower Pareto boundary
$\operatorname{Min}\mathcal A$ consists of $P_3=(1,1,0)$
at $s=0$ and the following two charts without duplication.
In both take $p,q\ge0$, $p^2+q^2=1$.

\noindent\emph{Chart F (orthogonal residuals),} $g/\sqrt{1+2pq\Delta}<s\le1$.
\begin{equation}\label{eq:chart-f}
 \begin{aligned}
 Q_1^{\rm ind}&=\left(\frac{p+q\Delta}{\sqrt{1+2pq\Delta}}-sp\right)^2,\\
 Q_2^{\rm ind}&=\left(\frac{q+p\Delta}{\sqrt{1+2pq\Delta}}-sq\right)^2,\\
 Q_3^{\rm ind}&=(1-\sqrt{1-s^2})^2 .
 \end{aligned}
\end{equation}
\noindent\emph{Chart T (copied readout),} $0<s\le g/\sqrt{1+2pq\Delta}$.
\begin{equation}\label{eq:chart-t}
 \begin{aligned}
 Q_1^{\rm ind}&=1+s^2-2s\,\frac{p^2+gq^2+pq\Delta}{\sqrt{1+2pq\Delta}},\\
 Q_2^{\rm ind}&=1+s^2-2s\,\frac{q^2+gp^2+pq\Delta}{\sqrt{1+2pq\Delta}},\\
 Q_3^{\rm ind}&=(1-\sqrt{1-s^2})^2 .
 \end{aligned}
\end{equation}
On this surface the transition belongs to T and obeys
\begin{equation}\label{eq:transition}
 s\sqrt{1+2pq\Delta}=g\quad\Longleftrightarrow\quad
 Q_1^{\rm ind}+Q_2^{\rm ind}=2(1-g).
\end{equation}
Each point fixes the marginals. The joint effects are
nonunique in F and unique in T. In the adjusted labels,
copying one planar sign into the other is compulsory in T
and optional at $P_3$.
\end{theorem}

\begin{proof}
\emph{Starting with the optimal pair.}
For $(p_1,p_2)=(p,q)$ write
\begin{align}
 J&=\sqrt{1+2pq\Delta},\qquad \chi=g/J,\nonumber\\
 h_1&=(p+q\Delta)/J,\qquad h_2=(q+p\Delta)/J .
 \label{eq:frame}
\end{align}
Choose orthonormal axes $\bm u_1,\bm u_2$ in $H$ so that
\begin{equation}\label{eq:pairaxes}
 [\bm a_1\ \bm a_2]=[\bm u_1\ \bm u_2]
 \begin{pmatrix} h_1&\chi p\\ \chi q& h_2\end{pmatrix}.
\end{equation}
Inversion gives the axes since the matrix has determinant
$\Delta>0$ and its columns have the target Gram matrix.
Set $\bm u_3=\bm a_3$.
The Yu--Oh pair measurement~\cite{yuoh2014},
Eqs.~(2)--(4), attains \eqref{eq:pair-support} at
$Q_i^{\rm ind}=(h_i-p_i)^2$ with effects ($a,b=\pm1$)
\begin{equation}\label{eq:pairparent}
 G^{12}_{ab}=\frac{1+ab\chi}{4}
 [I+(ap\bm u_1+bq\bm u_2)\cdot\bm\sigma] .
\end{equation}
Here $\chi$ is the sign correlation on $I/2$ ($c$ in
Ref.~\cite{yuoh2014}). We use the frame of Ref.~\cite{caiyu2026},
Eqs.~(12) and (13), with $(r,p,\delta,D_\delta)$ replaced
by $(p,q,\Delta,J)$. To see the bound directly, test
the two vectors $B_j$ against $p\bm u_1,q\bm u_2$.
The targets give $p h_1+q h_2=J$. In any joint pair
measurement the columns give at most one, since
\[
 \sum_{a,b}(ap\bm u_1+bq\bm u_2)\cdot\bm z_{ab}
 \le\sum_{a,b}\pi_{ab}=1 .
\]
This proves \eqref{eq:pair-support} even with biases by
\eqref{eq:bloch}. For $pq>0$ the pair effects are unique
at these errors [Ref.~\cite{caiyu2026}, Eq.~(23)]. Equality
forces zero biases and residuals along the two axes.
Equation~\eqref{eq:sign-mass} at $s=1$ fixes the two group
masses. Zero sign means split each equally and saturation
of the last bound fixes each Bloch vector.

\emph{Contracting the planar pair.}
For the pair above, $\bm n_1\pm\bm n_2$ have lengths
$1\pm\chi$ and directions $p\bm u_1\pm q\bm u_2$.
Saturation at $s>0$ prescribes total length $2s$.
As a first step keep the directions and split this length
between equal and opposite signs,
\[
 \bm n_1\pm\bm n_2=(s\pm m)(p\bm u_1\pm q\bm u_2),
 \qquad |m|\le s .
\]
Equation~\eqref{eq:sign-mass} gives sign correlation
$\gamma=w_+-w_-=m/s$ on $I/2$. Thus with $c=\sqrt{1-s^2}$,
\begin{equation}\label{eq:marginals}
 \begin{aligned}
 \bm n_1&=sp\bm u_1+mq\bm u_2,\\
 \bm n_2&=mp\bm u_1+sq\bm u_2,\qquad
 \bm n_3=c\bm u_3 .
 \end{aligned}
\end{equation}
Subtracting from \eqref{eq:pairaxes} gives, for $i=1,2$,
\begin{equation}\label{eq:surface}
 Q_i^{\rm ind}=(h_i-sp_i)^2+p_{3-i}^2(\chi-m)^2 .
\end{equation}
In this family both errors are minimized by the feasible
$m$ closest to $\chi$,
\begin{equation}\label{eq:correlation}
 m=\min\{s,\chi\},\qquad \gamma=\min\{1,\chi/s\}.
\end{equation}
Write $\bm v=p\bm u_1+q\bm u_2$ in both charts.
For $s>\chi$ the cross components match exactly, leaving
$B_i=(h_i-sp_i)\bm u_i$ and giving \eqref{eq:chart-f}.
At $s=\chi$ the correlation reaches one. For $0<s\le\chi$
both signs agree and $\bm n_1=\bm n_2=s\bm v$, so
\begin{equation}\label{eq:T}
 \begin{aligned}
 Q_i^{\rm ind}&=1+s^2-2s\,\bm a_i\cdot\bm v,\\
 \bm a_i\cdot\bm v&=p_i h_i+\chi p_{3-i}^2 .
 \end{aligned}
\end{equation}
This yields \eqref{eq:chart-t}, matching \eqref{eq:chart-f}
at the transition. Further axial gains shorten $s\bm v$.

\emph{Realization.}
For any columns in \eqref{eq:block} satisfying \eqref{eq:body},
take $w_\eta=|\bm b_\eta|/\Lambda$ ($1/2$ if $\Lambda=0$). Using \eqref{eq:sign-vectors},
a parent with coordinate readouts is
\begin{equation}\label{eq:mixparent}
 G_\nu=\tfrac14 w_{\nu_1\nu_2}(I+\bm t_\nu\cdot\bm\sigma).
\end{equation}
Indeed $|\bm t_\nu|\le1$, the group probabilities sum to one
and $w_\eta \Lambda\bm d_\eta=\bm b_\eta$. Summing with each
sign gives the prescribed marginals. For \eqref{eq:marginals}
put $\Gamma=[sp\bm u_1\ \ sq\bm u_2\ \ c\bm u_3]$. The parent becomes
\begin{equation}\label{eq:blockparent}
 G_\nu=\frac{1+\gamma\nu_1\nu_2}{8}
 [I+(\Gamma\nu)\cdot\bm\sigma].
\end{equation}
Choose $\{\nu,-\nu\}$ with probability
$(1+\gamma\nu_1\nu_2)/4$, measure spin along the unit
vector $\Gamma\nu$ and multiply $\nu$ by the observed sign.
Restore the original sign convention for target~2.
In T the only nonzero effects are
\begin{equation}\label{eq:copyparent}
 G_{a,a,b}=\tfrac14[I+(as\bm v+bc\bm a_3)\cdot\bm\sigma],
 \qquad a,b=\pm1 .
\end{equation}
At $P_3$ measure target 3 and use two fair coins for the
planar signs. For $Q_j^{\rm ind}>0$ the maximizing states have
$\bm r=\pm B_j/\sqrt{Q_j^{\rm ind}}$. For $Q_j^{\rm ind}=0$ all states maximize.

\emph{Freedom in the joint measurement.}
For \emph{any} joint effects with these marginals,
\eqref{eq:sign-mass} forces $w_-=0$ in T. The remaining
effects obey $\bm z_\nu=\pi_\nu\bm t_\nu$. Since $c>0$,
the vanishing axial component of $\bm n_1$ forces
$\langle\nu_1\nu_3\rangle=0$ on $I/2$. Together with zero
means this fixes the four masses to $1/4$, giving precisely
\eqref{eq:copyparent}. Even stochastic readouts must agree
almost surely, since conditional independent sampling
cannot produce unequal signs.

In F add $\lambda\nu_1\nu_2\nu_3/8$ to each mass
in \eqref{eq:blockparent}, $|\lambda|\le1-\gamma$
[cf.~Ref.~\cite{caiyu2026}, Appendix~C]. This preserves
positivity and moments through order two, giving distinct
joint effects with the same marginals.
At $P_3$ one may copy a single fair coin or use independent
coins.

\emph{Global Pareto optimality.}
If \emph{any} compatible approximation dominated our
point, compactness would give a Pareto point dominating
it. By \eqref{eq:block}--\eqref{eq:body} this competitor is
unbiased with $c'\ge c$, $\Lambda'\le s$. We show that even
with unrestricted planar directions, matching or improving
both errors forces our columns, hence $\Lambda'=s$ and $c'=c$.

At $s=0$ both planar columns must vanish. For $s>0$
write $z_+=\max\{z,0\}$ and put $\delta=\chi-m=(\chi-s)_+$,
$D_i=h_i-\max\{s,\chi\}p_i$. Then
\begin{equation}\label{eq:residual-frame}
 B_i=D_i\bm u_i+\delta\bm v,\qquad
 h_i^2-p_i^2=(1-p_i^2)(1-\chi^2).
\end{equation}
For $pq>0$ both $D_i$ are positive. Set $\beta_i=p_i/D_i$ and
$\bm y_i=\beta_i B_i$. Pairing sums and differences of
any two planar columns with those of $\bm y_1,\bm y_2$
gives
\begin{equation}\label{eq:planar-bound}
 \sum_{i=1}^2\bm y_i\cdot\bm n'_i
 \le \Lambda'\max_\pm|\bm y_1\pm\bm y_2|
 \le s|\bm y_1+\bm y_2|,
\end{equation}
where the last step uses $\bm y_1\cdot\bm y_2\ge0$.
Our columns attain equality. Their sum is parallel to
$\bm y_1+\bm y_2$ along $\bm v$. Their difference vanishes
in T, while in F $\bm y_i=p_i\bm u_i$. Expanding
$\sum_i\beta_i|\bm a_i-\bm n'_i|^2$ about our columns gives
a nonnegative linear increment by \eqref{eq:planar-bound}
and a strictly positive quadratic increment for any change.

At $p=1$, $|\bm n'_1|\le \Lambda'\le s$ makes $s\bm a_1$ the
unique closest first column. Equality in the triangle
inequality confines the second to $[-s,s]\bm a_1$.
Projection gives $\min\{g,s\}\bm a_1$. Exchange 1 and 2
at $q=1$.

\emph{Exhaustion and nonduplication.}
At fixed $s>0$ the continuous curve joins the minima of
the two planar errors. Any Pareto point at this $s$ has
$Q_1^{\rm ind}$ between the endpoint values, or an endpoint
would dominate it. Match this coordinate by continuity.
The second must agree too, by Pareto optimality of both
points.

Conversely $Q_3^{\rm ind}$ fixes $s$. For $s>0$ the unique
marginals determine $\bm v$ as the direction of
$\bm n_1+\bm n_2$. Inverting \eqref{eq:pairaxes} gives
\begin{equation}\label{eq:cone}
 \bm v=\xi_1\bm a_1+\xi_2\bm a_2,\qquad
 J\xi_i=p_i^2+\frac{(1-g)pq}{\Delta}.
\end{equation}
As $p$ runs from zero to one, $\bm v$ runs continuously
from $\bm a_2$ to $\bm a_1$ inside their closed positive
cone, hence covers its unit arc. It does so only once.
Indeed $\xi_1-\xi_2=(p^2-q^2)/J$ increases strictly,
since $2pq=\sqrt{1-(p^2-q^2)^2}$ and $J$ decreases
as $|p^2-q^2|$ increases. Thus at fixed $s>0$,
$Q_1^{\rm ind}$ decreases strictly and $Q_2^{\rm ind}$
increases strictly with $p$. Indeed neither continuous
coordinate can repeat by Pareto optimality and
nonduplication, and the endpoints fix the order.

\emph{Geometry of the transition.}
Consider any trial copy $\bm n_1=\bm n_2=s\bm v$ with
$\bm v$ on this arc. Equation~\eqref{eq:T} gives
$(\bm a_1+\bm a_2)\cdot\bm v=J+\chi$. Since $J\chi=g$,
\begin{equation}\label{eq:copy-dot}
 B_1\cdot B_2=(\chi-s)(J-s).
\end{equation}
For $0<s<1$ this is nonnegative exactly in T since $J\ge1$.
In T both $D_i=h_i-\chi p_i$ are positive even at $pq=0$.
In the ordered planar frame \eqref{eq:residual-frame} gives
\begin{equation}\label{eq:residual-det}
 \det[B_1\ B_2]=D_1D_2+\delta(qD_1+pD_2)>0 .
\end{equation}
In T, \eqref{eq:T} and \eqref{eq:copy-dot} give
$Q_1^{\rm ind}+Q_2^{\rm ind}=2(1-g)+2B_1\cdot B_2$, strictly above
$2(1-g)$ for $s<\chi$. In F the sum is
$2-\chi^2-2sJ+s^2$, strictly decreasing from that value
as $s$ increases. This proves \eqref{eq:transition}.
Putting $s=\chi$ yields the curve
\begin{equation}\label{eq:height}
 \begin{aligned}
 Q_i^{\rm ind}&=\left[\frac{(1-g)p_i+\Delta p_{3-i}}{J}\right]^2,\\
 Q_3^{\rm ind}&=\left(1-\sqrt{1-g^2/J^2}\right)^2 .
 \end{aligned}
\end{equation}
The axial error is smallest at $p=q$, where $Q_1^{\rm ind}=Q_2^{\rm ind}=1-g$.

\emph{Protected-pair seams.}
On each outer arc two errors are Pareto optimal for the
pair alone. For an interior point of the $12$ tradeoff,
the allowed unbiased third vectors form the \emph{fiber}
\begin{equation}\label{eq:fiber}
 \operatorname{conv}\{\pm\bm n_1,\pm\bm n_2\}
\end{equation}
and likewise for either other pair. The unique rank-one
effects \eqref{eq:pairparent} can only be split with conditional
sign means in $[-1,1]$. Each opposite pair thus contributes
a segment with endpoints $\pm(\bm n_1+\eta\bm n_2)/2$,
$\eta=\pm1$. Their sum is \eqref{eq:fiber}, attained by mixing
copies and reversals. Pareto optimality projects the omitted
target onto this fiber. For $12$ this gives zero ($s=1$). For $13$ the
protected vectors are $s\bm a_1,c\bm a_3$, so projection
gives $\min\{g,s\}\bm a_1$ as at $p=1$. Hence
\begin{equation}\label{eq:side-seam}
 Q^{\rm ind}=\bigl((1-s)^2,\Delta^2+(g-s)_+^2,(1-c)^2\bigr).
\end{equation}
Exchange 1 and 2 for $23$ ($q=1$). The three arcs meet
at the sharp endpoints
\[
 P_1=(0,\Delta^2,1),\quad P_2=(\Delta^2,0,1),\quad P_3=(1,1,0).
\]
\end{proof}

\subsection{Critical qubit blocks in finite dimensions}
\label{sec:fd-individual}

Which qubit tradeoff can one apparatus attain when
the planar overlap varies across subspaces?

Since $A_1$ interchanges the two eigenspaces of $A_3$
unitarily, $d$ is even. In bases matched by $A_1$,
\eqref{eq:targets} gives
\begin{equation}\label{eq:operators}
 A_3=\begin{pmatrix}I&0\\0&-I\end{pmatrix},\quad
 A_1=\begin{pmatrix}0&I\\I&0\end{pmatrix},\quad
 A_2=\begin{pmatrix}0&V^\dagger\\V&0\end{pmatrix}
\end{equation}
with $V$ unitary. Use the same eigenbasis of $V$ on
both copies. Each eigenvalue $z_k$, counted with multiplicity,
gives a block $(\sigma_x,\operatorname{Re}(z_k)\sigma_x+\operatorname{Im}(z_k)\sigma_y,\sigma_z)$.
The planar commutator and anticommutator are
$2\mathrm i(\operatorname{Im}z_k)\sigma_z$ and $2(\operatorname{Re}z_k)I$.
For the local analysis multiply target 2 and its readout by
$\epsilon_k=\operatorname{sgn}(\operatorname{Re}z_k)$ ($+1$ at zero),
preserving the local errors. This relabeling is available in a
direct sum. We make no such assumption for a parent coupling
different blocks. Thus $g_k=|\operatorname{Re}z_k|$
and $\Delta_k=\sqrt{1-g_k^2}=|\operatorname{Im}z_k|$, with
\begin{align}
 \Delta_*&=\tfrac12\|[A_1,A_2]\|=\max_k\Delta_k>0,\nonumber\\
 g_*&=\sqrt{1-\Delta_*^2}=\min_k g_k<1 .
 \label{eq:effective}
\end{align}
Call a block \emph{critical} if $g_k=g_*$. These blocks
span $\mathcal H_*=\ker(-[A_1,A_2]^2/4-\Delta_*^2 I)$.
Let $\mathcal A^{(k)}$ denote the individual worst-case
error region on block $k$.

\emph{Orthogonal blocks.}
At $g_k=0$ the three local targets anticommute pairwise.
By Cai and Yu~\cite{caiyu2026}, Sec.~IV A, Eqs.~(29)--(33),
$\operatorname{Min}\mathcal A^{(k)}$ is the surface
\begin{equation}\label{eq:orthatlas}
 \sum_{j=1}^3(1-\sqrt{Q_j^{\rm ind}})^2=1,\qquad 0\le Q_j^{\rm ind}\le1 .
\end{equation}
Every realization has $N_j=\gamma_j A_j$ with
$\gamma_j=1-\sqrt{Q_j^{\rm ind}}$. One parent is
\begin{equation}\label{eq:orthparent}
 G_\nu=\tfrac18\bigl(I+\textstyle\sum_j\nu_j\gamma_j A_j\bigr).
\end{equation}
Reardon-Smith~\cite{reardon2019}, Eqs.~(93)--(96), gives
this covariant parent and the Pauli region. Summing
Eq.~(93) restores the outcome signs in Eq.~(94).
At norm exponent one his distances are $\sqrt{Q_j^{\rm ind}}$.

For a direct check, bias removal, uniqueness and half
turns about each axis as in Sec.~\ref{sec:atlas} force
columns $\gamma_j\bm a_j$ at every Pareto point.
Sign reversal excludes $\gamma_j<0$. Compatibility
\eqref{eq:body} now reads $\sum_j\gamma_j^2\le1$.
Slack permits a strict improvement. At equality any
dominator could be chosen Pareto optimal by compactness
and would require a coordinatewise larger vector of
coefficients, impossible on this sphere.

At $g=0$, $\Delta=1$ the denominator in \eqref{eq:chart-f}
is $p+q$. Thus F extends continuously to \eqref{eq:orthatlas}
with $(\gamma_1,\gamma_2,\gamma_3)=(sp,sq,\sqrt{1-s^2})$
and $P_3$ at $s=0$. T is empty and there is no transition curve.

\begin{theorem}\label{thm:individual-finite}
Under \eqref{eq:targets}, any critical qubit block
determines the entire individual Pareto boundary,
\begin{equation}\label{eq:critical-boundary}
 \boxed{\operatorname{Min}\mathcal A
   =\operatorname{Min}\mathcal A^{(k_*)}}
 \qquad(g_{k_*}=g_*).
\end{equation}
At $g_*>0$ use both charts and the sharp endpoints
of Theorem~\ref{thm:atlas} with $(g,\Delta)=(g_*,\Delta_*)$.
At $g_*=0$ use \eqref{eq:orthatlas}.
\end{theorem}

\begin{proof}
\emph{Critical-block bound.}
Compressing \eqref{eq:parent-definition} to block $k_*$
preserves compatibility and cannot increase any residual
norm, even with bias or interblock couplings. By compactness
each $x\in\mathcal A$ thus satisfies $x\ge Q^{\rm ind}$ for
some $Q^{\rm ind}\in\operatorname{Min}\mathcal A^{(k_*)}$.

\emph{Ordering by overlap.}
To attain $P_3$ measure $A_3$ and toss two fair coins.
For any other critical boundary point use its $s,p,q$
on every block. Apply \eqref{eq:marginals} and \eqref{eq:blockparent}
at each local overlap $g=g_k$ in $(0,1)$. As $g$
increases, so does $\chi=g/\sqrt{1+2pq\Delta}$.
The planar sign correlation $\min\{1,\chi/s\}$ can thus
reach one in T while other blocks remain in F.

To compare errors put $(p_1,p_2)=(p,q)$. By
\eqref{eq:residual-frame},
$h_i=\sqrt{1-(1-p_i^2)\chi^2}\ge p_i$ is nonincreasing.
Thus $(h_i-sp_i)^2$ cannot increase in F.
In T, \eqref{eq:T} and \eqref{eq:pairaxes} give
\begin{align}
 Q_i^{\rm ind}&=(1-s)^2+s|\bm a_i-\bm v|^2\nonumber\\
 &=(1-s)^2+s\big[(h_i-p_i)^2
        +(1-p_i^2)(1-\chi)^2\big].
 \label{eq:ordering}
\end{align}
Both terms in brackets are nonincreasing. The charts
agree at $\chi=s$. Each planar error decreases strictly
for $p_i<1$ and equals $(1-s)^2$ for $p_i=1$.

At $g=0$, \eqref{eq:blockparent} gives \eqref{eq:orthparent}.
At $g=1$ ($z_k=\pm1$) the adjusted planar targets coincide. Use
\eqref{eq:copyparent} with $\bm v=\bm a_1$ directly.
Both planar errors equal $(1-s)^2$, the limit in
\eqref{eq:ordering}. Thus every block meets both planar
bounds at the same axial error $(1-\sqrt{1-s^2})^2$.

\emph{Direct-sum realization.}
Given the local effects $G^{(k)}$ in adjusted labels,
restore the original signs by taking
\begin{equation}\label{eq:sum}
 G_\nu=\bigoplus_k G^{(k)}_{\nu_1,\epsilon_k\nu_2,\nu_3}.
\end{equation}
Return to the original basis and report $\nu$. Positivity
and normalization hold blockwise [cf.~Ref.~\cite{hkr2014},
Proposition~3, for two effects]. For block-diagonal
marginals with local residuals $H_{jk}$ in the original labels,
\begin{equation}\label{eq:block-norm}
 \|H_j\|=\max_k\|H_{jk}\|.
\end{equation}
Thus the direct sum attains $Q^{\rm ind}$. For each $j$
embed an eigenstate of $H_{jk_*}$ with absolute eigenvalue
$\sqrt{Q_j^{\rm ind}}$. If this vanishes all states maximize.
Any dominator would compress to a local dominator.
Conversely every global Pareto point must equal the
attainable critical-block point below it.
\end{proof}

At fixed $g_*$ the boundary is independent of block
count, multiplicities and the remaining overlaps. Thus
Fig.~\ref{fig:charts} applies in full at $g_*=4/5$, even after
adjoining any blocks with $g_k\ge4/5$.

\emph{Full attainable region.}
In fact for every critical block
\begin{equation}\label{eq:upward}
 \mathcal A=\mathcal A^{(k_*)}
 =(\operatorname{Min}\mathcal A+\mathbb R_+^3)\cap[0,4]^3 .
\end{equation}
Each residual norm is at most two. On either space
independently replace report $j$ by $-1$ with probability
$u_j$ [cf.~Ref.~\cite{caiyu2026}, Sec.~III]. The error of
$(1-u_j)N_j-u_j I$ varies continuously from $Q_j^{\rm ind}$
to four since $A_j$ has eigenvalue $+1$. This fills the
region above \eqref{eq:critical-boundary}.

\begin{corollary}\label{cor:rigidity}
Each $Q^{\rm ind}\in\operatorname{Min}\mathcal A$ fixes
the marginals on $\mathcal H_*$, and each critical block
reduces them. On $\mathcal H_*^\perp$ the only requirements
are compatibility and $\|N_j-A_j\|\le\sqrt{Q_j^{\rm ind}}$.
\end{corollary}
\begin{proof}
If $H$ is Hermitian, $\|H\|\le b$ and $P$ is an orthogonal
projection with $(PHP)^2=b^2P$, then
\begin{equation}\label{eq:rigidity}
 0\preceq PH(I-P)HP=PH^2P-b^2P\preceq0 .
\end{equation}
Hence $(I-P)HP=0$. Let $P$ project onto a critical
block. Compression attains all three errors by \eqref{eq:critical-boundary}.
The unique local marginals are unbiased by Theorem~\ref{thm:atlas}
or \eqref{eq:orthatlas}. Thus $PH_jP$ is traceless on the
qubit and squares to $Q_j^{\rm ind}P$. By \eqref{eq:rigidity},
$P$ commutes with $H_j$, hence with $N_j$, even at zero
error. The complementary bounds follow by compression
and suffice by direct sum.
\end{proof}

Thus a critical block fixes the individual errors and
its own marginals. Joint effects can still couple critical
blocks in F. Slack on noncritical blocks can even allow
biased or coupled marginals (Appendix~\ref{app:freedom}).

\section{Common-state boundaries for qubits}\label{sec:common}
How can the readouts share the loss on one worst-case
input? Which Pareto points can one apparatus cover?
Take $\alpha_j>0$. In \eqref{eq:common-region} we retain
all compatible marginals, including biases and interblock
couplings, and every maximizing input, pure or mixed.
We first record facts valid also in Sec.~\ref{sec:fd-common}.

Following Ref.~\cite{caiyu2026}, Sec.~II, define the minimum
worst-case common loss and the intercept vector $Q$ by
\begin{equation}\label{eq:scalar-optimum}
 t_*=\min_{N\text{ compatible}} W_\alpha(N),\qquad
 Q_j=t_*/\alpha_j .
\end{equation}
Compactness gives a minimum, positive by incompatibility.
Call the minimizing marginals and their measurements
\emph{scalar optimal}. Every $y$ realized by $N$ satisfies
$\alpha\cdot y=W_\alpha(N)\ge t_*$. In any finite dimension
the \emph{intercept triangle} and its attainable part, the
\emph{minimum-loss slice}, obey
\begin{align}
 \Sigma_\alpha&=\{y\ge0:\alpha\cdot y=t_*\}
 =\operatorname{conv}\{Q_j\mathbf e_j\}_{j=1}^3,\label{eq:triangle}\\
 \mathcal S_\alpha&=\mathcal C_\alpha\cap\Sigma_\alpha
 =\operatorname{Min}\mathcal C_\alpha\cap\Sigma_\alpha .
 \label{eq:slice}
\end{align}
Here $\mathbf e_j$ are the coordinate unit vectors. For
$z\le y$, dominance is equivalent to $\alpha\cdot z<\alpha\cdot y$.
Any attainable $y$ above the plane is dominated if its
radial projection $t_*y/(\alpha\cdot y)$ belongs to the
slice, even if some errors vanish [cf.~Ref.~\cite{caiyu2026},
Sec.~II]. Hence
\begin{equation}\label{eq:radial}
 \mathcal S_\alpha=\Sigma_\alpha
 \quad\Longleftrightarrow\quad
 \operatorname{Min}\mathcal C_\alpha=\Sigma_\alpha .
\end{equation}

For compatible approximations $N$ write
[cf.~Ref.~\cite{caiyu2026}, Sec.~III B]
\begin{equation}\label{eq:realizing-approximations}
 \begin{aligned}
 \mathfrak L_\alpha&=\{N:W_\alpha(N)=t_*\},\\
 \mathfrak I_X&=\{N:Q^{\rm ind}(N)=X\}.
 \end{aligned}
\end{equation}
Let $D_\alpha$ consist of the points of
$\operatorname{Min}\mathcal C_\alpha$ realized by individually
Pareto-optimal measurements (Sec.~\ref{sec:framework}).
The measurement may vary from point to point.

A fixed parent with fixed readouts and marginals $N$
\emph{covers} a set if each point $y$ in it equals
$q^N(\rho)$ for some $\rho\in M_\alpha(N)$. Only the
maximizing state may vary. If $N$ realizes one point of
$\mathcal S_\alpha$, then $W_\alpha(N)=t_*$, so all its
common-state error vectors lie on the slice. Since the
slice is nonempty, a fixed measurement can cover the full
boundary only if $\operatorname{Min}\mathcal C_\alpha=\mathcal S_\alpha$.

\subsection{Complete intercept triangles and individual Pareto points}\label{sec:qubit-common}

\begin{figure*}[tp]
\capstart
\centering
\includegraphics[width=\textwidth,trim=0 9bp 0 0]{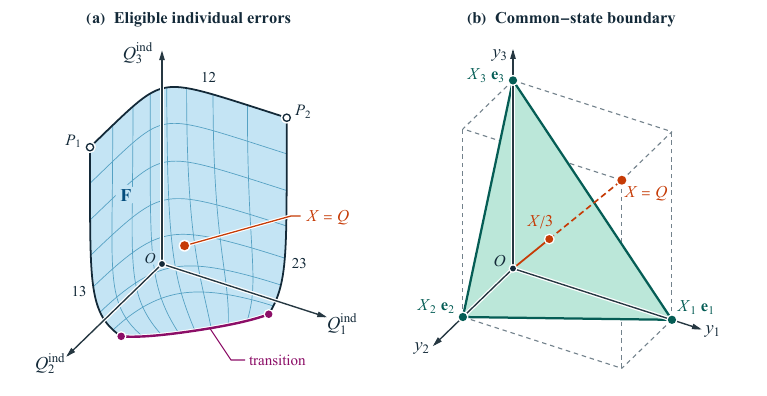}
\caption{\label{fig:correspondence}From an individual Pareto point to a complete
intercept triangle at $g=3/5$.
(a) The eligible points comprise the positive
part of F (blue) and the transition in T (purple), including both
ends. Open circles exclude $P_1,P_2$. The marked point $X$ has
$p=5/8$, $s=21/25$.
(b) The box from $O$ to $X$ gives the intercepts $X_j=Q_j$ for
$\alpha_j\propto1/X_j$. With the parent \eqref{eq:blockparent}
and readouts fixed, the squared components of the pure input
along the residual axes give the loss shares $y_j/X_j$.
Equal shares give the centroid $X/3$, where $OX$ crosses the
triangle. The dashed part of $OX$ lies behind the plane.
Both panels use the same orthographic view and equal axis
scales within each panel, with a uniform enlargement in (b).}
\end{figure*}

Can one apparatus concentrate the entire minimum loss
on any one readout and also give every intermediate
allocation (Fig.~\ref{fig:correspondence})? For the qubit
in \eqref{eq:geometry} fix $\alpha_1,\alpha_2>0$ and
vary $\alpha_3>0$.

On a common input, the relative directions of the
residuals matter as well as their lengths. Let $Z$ have
columns $\sqrt{\alpha_j}B_j$, put $M=ZZ^{\mathsf T}$ and
write $\bm x_\alpha=(\sqrt{\alpha_j}x_j)_j$.
By \eqref{eq:bloch} the loss is $|Z^{\mathsf T}\bm r-\bm x_\alpha|^2$.
For unbiased marginals the maximum $\lambda_{\max}(M)$
is attained precisely on the unit sphere of the top eigenspace.

\subsubsection{What optimality fixes}

\begin{lemma}[Optimal qubit marginals]\label{lem:certificate}
For any incompatible triple of sharp qubit spins and
positive weights, the scalar-optimal marginals $N_*$
are unique and unbiased. The top eigenspace of $M_*$
has dimension at least two.
\end{lemma}
\begin{proof}
Averaging at opposite unit principal eigenvectors gives
\begin{equation}\label{eq:bias}
 W_\alpha(N)\ge\lambda_{\max}(M)+|\bm x_\alpha|^2 .
\end{equation}
Bias removal preserves compatibility (Sec.~\ref{sec:atlas}),
so every optimum is unbiased.

Separate the compact convex set of feasible unbiased $Z$
from the open operator norm ball of radius $R=\sqrt{t_*}$.
Take the separating matrix in singular value form
$Y=\sum_k\sigma_k\bm l_k\bm r_k^{\mathsf T}$ with $\sigma_k>0$,
$\sum_k\sigma_k=1$. Orient it so that $\langle Y,Z\rangle\ge R$
in the Frobenius pairing. Indeed the supremum on the ball
is $R$, approached along $\sum_k\bm l_k\bm r_k^{\mathsf T}$.
At $\|Z\|=R$ the bound certifies optimality. Equality term
by term gives $Z^{\mathsf T}\bm l_k=R\bm r_k$ and
$Z\bm r_k=R\bm l_k$. Thus all optima agree after projection
onto $\operatorname{ran}Y$ in the top eigenspace.

For columns $Y_j$ put $\bm w_\nu=\sum_j\nu_j\sqrt{\alpha_j}Y_j$.
Minimizing the pairing maximizes
\[
 \sum_j\sqrt{\alpha_j}Y_j\cdot\bm n_j
 =\sum_\nu\bm w_\nu\cdot\bm z_\nu\le\max_\nu|\bm w_\nu|
\]
by $|\bm z_\nu|\le\pi_\nu$ (Sec.~\ref{sec:atlas}). Measuring
spin along a maximizing $\bm w_\nu$ and reporting $\pm\nu$
attains this positive bound. Equality forces
$\bm z_\nu=\pi_\nu\bm w_\nu/\max_{\nu'}|\bm w_{\nu'}|$.
Hence all $\bm n_j$ lie in $\operatorname{ran}Y$. Their
projections there are fixed, so they are unique.
If this range were a line, projecting the targets onto
it would give compatible columns (one spin with random
sign reversals) with $\langle Y,Z\rangle=0$, contradicting $R>0$.
\end{proof}

\emph{Planar and axial accuracy.}
The half turn with sign reversals in Sec.~\ref{sec:atlas}
preserves the maximum. Uniqueness therefore forces
\eqref{eq:block}, since reversing a negative axial
coefficient cannot raise the loss. For this form put
\[
 \lambda_H=\lambda_{\max}\Bigl(\sum_{j=1}^2\alpha_j B_jB_j^{\mathsf T}\Bigr),
 \qquad \mu=\alpha_3(1-c)^2 .
\]
The worst loss is $\max\{\lambda_H,\mu\}$. At fixed
$s=\sqrt{1-c^2}$ its minimum is $\max\{R(s)^2,\mu\}$,
where \eqref{eq:body} gives
\[
 R(s)^2=\min_{\bm n_1,\bm n_2\in H,\ \Lambda\le s}\lambda_H .
\]
Pair incompatibility gives $R(s)>0$, and scaling the
compact region gives continuity. Increasing $s$ allows
a small step toward the targets, scaling down both
residuals together. Thus $R(s)$ decreases strictly.

Write $\tau_{ab}$ for the minimum worst-case common loss
of pair $ab$ with its inherited weights. At $s=1$ the
planar minimum is $\tau_{12}$, with unique pair effects
\eqref{eq:pairparent} at the balance [Ref.~\cite{caiyu2026}, Theorem~1]
\begin{equation}\label{eq:pair-balance}
 \alpha_1(h_1-p)^2=\alpha_2(h_2-q)^2=\tau_{12},\qquad pq>0 .
\end{equation}
Indeed, by Theorem~\ref{thm:atlas} the ratio of the two
distances decreases continuously from infinity to zero
as $p$ increases from zero to one. At balance
the residuals are orthogonal. Matching or lowering this
maximum bounds both errors by the displayed values,
so \eqref{eq:pair-support} forces equality and the same
effects, even allowing biases. This argument works for
any nonparallel pair after relabeling, including an
orthogonal pair with $h_1=h_2=1$.
For $\alpha_3\le\tau_{12}$ append a fair third sign.
Otherwise $\mu$ rises from zero to $\alpha_3$ with $s$.
The two losses cross at the unique minimum,
\begin{equation}\label{eq:balance}
 \alpha_3=\frac{R(s)^2}{(1-\sqrt{1-s^2})^2},\qquad t_*=R(s)^2 .
\end{equation}
The ratio decreases strictly from infinity to $\tau_{12}$.
Thus every $0<s\le1$ occurs, and the planar minimizer
there is unique by Lemma~\ref{lem:certificate}.

\subsubsection{The triangle interval and the reciprocal weights}

Order $\{i,h\}=\{1,2\}$ by $\alpha_i\ge\alpha_h$ (either
order at equality). Put $\ell_j=1/\sqrt{\alpha_j}$,
$\zeta=\ell_i/\ell_h=\sqrt{\alpha_h/\alpha_i}$ and
$\zeta_c=(1-g)/\Delta$. Define $R_0,c_0\ge0$ by
\begin{equation}\label{eq:upper}
 (R_0^2,c_0^2)=
 \begin{cases}
 \displaystyle\frac{2(1-g,\ \Delta\ell_1\ell_2)}
                       {\ell_1^2+\ell_2^2}, & \zeta\ge\zeta_c,\\[5pt]
 \bigl(\Delta^2/\ell_h^2,\ \Delta\zeta(2-\Delta\zeta)\bigr),
 & \zeta<\zeta_c .
 \end{cases}
\end{equation}

\begin{theorem}[Complete qubit triangle]\label{thm:axis}
\samepage
For $0<g<1$ and fixed $\alpha_1,\alpha_2>0$,
the closed interval
\begin{equation}\label{eq:interval}
 \boxed{L=\tau_{12}\le\alpha_3\le U=\frac{R_0^2}{(1-c_0)^2}}
\end{equation}
is the exact range of axial weights for which
\[
 \operatorname{Min}\mathcal C_\alpha=\mathcal S_\alpha=\Sigma_\alpha .
\]
Throughout this interval every scalar-optimal measurement
covers the entire triangle with its parent and readouts
fixed, varying only the maximizing pure state.
\end{theorem}
\begin{proof}
\emph{From vertices to isotropy.}
Every slice point requires $N_*$ by Lemma~\ref{lem:certificate}.
Each vertex $Q_j\mathbf e_j$ requires
$Q_j^{\rm ind}(N_*)=Q_j$ by \eqref{eq:fixed-device-bounds}.
Thus even pointwise attainment of the vertices gives
$\operatorname{tr}M_*=\sum_j\alpha_jQ_j=3t_*$.
No eigenvalue exceeds $t_*$, forcing \emph{isotropy},
\begin{equation}\label{eq:isotropy}
 M_*=Z_*Z_*^{\mathsf T}=t_*I_3 .
\end{equation}
Conversely \eqref{eq:isotropy} makes the weighted residuals
orthogonal of length $\sqrt{t_*}$. Their unit directions
$\bm u_j=B_j/\sqrt{Q_j}$ give all inputs realizing $y\in\Sigma_\alpha$,
\begin{equation}\label{eq:states}
 y_j=Q_j(\bm r\cdot\bm u_j)^2,\qquad
 \bm r=\sum_j\delta_j\sqrt{y_j/Q_j}\,\bm u_j .
\end{equation}
The signs $\delta_j=\pm1$ are independent. Since
$\sum_j y_j/Q_j=1$, the input is pure and maximizes
$t_*|\bm r|^2$. Equation~\eqref{eq:radial} now gives
the full boundary against all compatible competitors.

\emph{Balancing orthogonal residuals.}
At fixed $s>0$ seek an individual Pareto point $X$ with
$s\ge\chi$ and $\alpha_1X_1=\alpha_2X_2$. Orthogonality
makes this common value the planar maximum. A smaller
one would reduce both individual planar errors at the
same axial accuracy by \eqref{eq:fixed-device-bounds}
applied to the pair, contradicting Theorem~\ref{thm:atlas}.
Thus
\begin{equation}\label{eq:three-balance}
 \sqrt{X_j}=h_j-sp_j=R(s)\ell_j\qquad(j=1,2).
\end{equation}

On the fixed-$s$ curve of Theorem~\ref{thm:atlas},
balance requires $X_i\le X_h$, hence $p_i\ge1/\sqrt2$
by the strict ordering. On this half $\sqrt{X_i/X_h}$
decreases strictly from one. We seek the ratio $\zeta$
with $\chi\le s$ as $\chi$ rises from $g/\sqrt{1+\Delta}$ to $g$.

As $s$ runs through this last range, the least ratio
allowed by $\chi\le s$ occurs at $\chi=s$. By \eqref{eq:height}
it falls strictly from one to $\zeta_c$ as $p_h/p_i$
falls to zero,
\[
 \sqrt{X_i/X_h}=\frac{(1-g)p_i+\Delta p_h}{(1-g)p_h+\Delta p_i}.
\]
For $g\le s\le1$ the minimum is $(1-s)/\Delta$ on
the $i3$ seam $p_i=1$ [Eq.~\eqref{eq:side-seam}].
Thus balance is possible exactly for $s_0\le s\le1$,
where $s_0$ is the first scale with minimum ratio $\zeta$.
Put $R_0=R(s_0)$ and $c_0=\sqrt{1-s_0^2}$.
For $\zeta\ge\zeta_c$, \eqref{eq:transition} and
\eqref{eq:height} give
\[
 \begin{aligned}
 R_0^2(\ell_1^2+\ell_2^2)&=2(1-g),\\
 R_0^2\ell_1\ell_2&=(1-g)(\Delta+2pq)/J^2
                    =(1-g)c_0^2/\Delta .
 \end{aligned}
\]
For $\zeta\le\zeta_c$ the seam gives $s_0=1-\Delta\zeta$
and $R_0\ell_h=\Delta$. These yield \eqref{eq:upper},
agreeing at $s_0=g$, $c_0=\Delta$ for $\zeta=\zeta_c$.

Thus \eqref{eq:balance} gives three equal weighted lengths
on $[L,U]$. Below $L$ the axial residual is too short.

\emph{Why balance fails above $U$.}
Here $s<s_0$. The planar maximum is simple in both
remaining cases. For $g\le s<s_0$ use the seam
$\bm n_i=s\bm a_i$, $\bm n_h=g\bm a_i$. Its maximum
$\alpha_i(1-s)^2>\alpha_h\Delta^2$ is unavoidable on
$\bm a_i$ since $|\bm n_i|\le\Lambda\le s$.

For $0<s<\min\{g,s_0\}$ copy $s\bm v$. Move $\bm v$ from
$\bm a_i$ toward the bisector along \eqref{eq:cone},
stopping at $\chi=s$ if reached. Let $\theta_j$ be its
angle to $\bm a_j$, so $\theta_i+\theta_h=\arccos g$
and $d_j=\cos\theta_j-s\ge g-s>0$. Solve
\begin{equation}\label{eq:angle}
 \Phi(\theta_i,s)=\alpha_i d_i\sin\theta_i-\alpha_h d_h\sin\theta_h=0 .
\end{equation}
Initially $\Phi<0$. At the bisector $\Phi\ge0$.
If $\chi=s$ is reached, $B_j=\sqrt{X_j}\bm u_j$ gives
$d_j=p_j\sqrt{X_j}$ and $\sin\theta_j=p_{3-j}\sqrt{X_j}$.
Hence $\Phi=p_i p_h(\alpha_iX_i-\alpha_hX_h)>0$ by the
minimum ratio above. A root therefore lies in the strict
interior of T.

At a root the transverse components cancel, giving
\[
 \sum_{j=1}^2\alpha_j d_j B_j
 =\Bigl(\sum_{j=1}^2\alpha_j d_j^2\Bigr)\bm v .
\]
By \eqref{eq:copy-dot} the Gram matrix of the two weighted
residuals has positive off-diagonal entry. Its positive
eigenvector $(\sqrt{\alpha_j}d_j)_{j=1,2}$ therefore gives
the simple maximum $\sum_{j=1}^2\alpha_jd_j^2$. No
feasible columns lower the loss on $\bm v$, since
$|\bm n_j|\le s$ and $d_j>0$. This proves optimality.
Uniqueness at fixed $s$ then fixes the root.

\emph{Recovery.}
Use $s=1$ for $\alpha_3\le L$. Otherwise bisect
\eqref{eq:balance} on $[s_0,1]$ up to $U$ and on $[0,s_0]$
above $U$, using the limit at zero.
For $s\ge s_0$ bisect in $p_i$ on the part of
$[1/\sqrt2,1]$ with $\chi\le s$ to match $\zeta$ in
\eqref{eq:three-balance}. Below $s_0$ take $p_i=1$ on
the seam or bisect \eqref{eq:angle} for the copy direction.
For a balanced point or a seam invert \eqref{eq:pairaxes}
and use \eqref{eq:blockparent} with \eqref{eq:correlation}.
For a copy use \eqref{eq:copyparent} directly. In both
constructions report $\nu_j$ for target $j$, undoing any
reversal of sign 2.
\end{proof}

The reciprocal rule for anticommuting targets
[Ref.~\cite{caiyu2026}, Sec.~IV B, Eqs.~(42)--(44)] extends
to part of the individual surface.

\begin{corollary}\label{cor:correspondence}
For $0<g<1$ the positive weight rays satisfying
\eqref{eq:interval}, their complete intercept triangles
and the individual Pareto points
\begin{equation}\label{eq:eligible}
 \begin{split}
 \overline{\mathrm F}\cap(0,\infty)^3
 =\{X\in\operatorname{Min}\mathcal A:\ &
 X_j>0\ \forall j,\\
 &X_1+X_2\le2(1-g)\}
 \end{split}
\end{equation}
correspond bijectively by
\begin{equation}\label{eq:reciprocal}
 \boxed{\quad X_j=Q_j=t_*/\alpha_j,\qquad
             \alpha_j\propto1/X_j .\quad}
\end{equation}
For \emph{all} positive weights, $X=Q^{\rm ind}(N_*)$
belongs to $\operatorname{Min}\mathcal A$, $X\le Q$ and
\[
 Q\in\operatorname{Min}\mathcal A
 \ \Longleftrightarrow\ X=Q
 \ \Longleftrightarrow\
 \operatorname{Min}\mathcal C_\alpha=\Sigma_\alpha .
\]
Each $y\in\mathcal S_\alpha$ fixes the marginals $N_*$, and
\begin{equation}\label{eq:same-marginals}
 \mathfrak L_\alpha=\mathfrak I_X=\{N_*\}.
\end{equation}
\end{corollary}
\begin{proof}
Every branch of Theorem~\ref{thm:axis} uses the individual
surface of Theorem~\ref{thm:atlas}. Uniqueness in both
problems gives \eqref{eq:same-marginals}. Since $X\le Q$,
Pareto optimality of $Q$ forces equality, equivalent to
isotropy by the trace argument.

By \eqref{eq:transition} and \eqref{eq:copy-dot},
\eqref{eq:eligible} selects precisely the points with
three nonzero mutually orthogonal residuals, as required
by \eqref{eq:isotropy}. For any positive individual Pareto
point $X'$ take
$\alpha_j=1/X'_j$. Then $X\le Q=t_*X'$ forces $t_*\ge1$.
For eligible $X'$ its marginals give loss $|\bm r|^2$,
so $t_*=1$ and $X=Q=X'$. Otherwise equality would force
$X=X'$ and isotropy, a contradiction. Thus $t_*>1$
there and $X'$ dominates $Q$. The intercepts recover
the ray, and rescaling leaves the triangle unchanged.

At $L$ the open $12$ seam gives triangles sharing
$(0,0,1)$, so one vertex need not fix the ray.
As the planar weights vary, $U$ gives the entire transition
in T for $\zeta\ge\zeta_c$, including its two ends at
equality. Smaller ratios give the $i3$ seam in F. Thus
on either side seam precisely $g\le s<1$ qualifies.
Positivity excludes all $P_j$.

Joint effects can vary in F. On the open $12$ seam
the third coin can be tossed in the parent or in the
readout. Even in T, where \eqref{eq:copyparent} is unique,
a parent may split outcomes with identical readouts.
All implementations of $N_*$ cover the slice, so
$\mathcal S_\alpha\subseteq D_\alpha$.
\end{proof}

\subsection{Minimum-loss segments and higher-loss Pareto points}\label{sec:beyond}

If the axial readout carries too much or too little weight,
which tradeoffs can we reach by varying only the input?
Which require changing the apparatus? Retain $0<g<1$,
$X=Q^{\rm ind}(N_*)$ and the planar ordering of
Sec.~\ref{sec:qubit-common}. For the balanced $i3$ pair
the length $s_{i3}$ of column $i$ reaches $g$ at
$\alpha_3=V_i$, where
\[
 s_{i3}=1-\ell_i\sqrt{\tau_{i3}},\qquad
 V_i=\frac{\alpha_i(1-g)^2}{(1-\Delta)^2}.
\]

\emph{Testing arbitrary competitors.}
For any incompatible triple of sharp qubit spins, even
with repeated directions, $y\in\mathcal C_\alpha$ is equivalent
to feasibility of \eqref{eq:parent-definition} with arbitrary
marginal biases, a unit Bloch vector $\bm r$ and a real
$\lambda$ satisfying
\begin{equation}\label{eq:qubit-test}
 \begin{gathered}
 y_j=(B_j\cdot\bm r-x_j)^2,\qquad K=\lambda I-M\succeq0,\\
 K\bm r=-Z\bm x_\alpha .
 \end{gathered}
\end{equation}
$Z\ne0$, since $Z=0$ would force all $x_j=0$ and exact
incompatible targets. A nonconstant convex quadratic cannot
have an interior maximum. On the sphere stationarity of
the weighted loss $f$ gives
$M\bm r-Z\bm x_\alpha=\lambda\bm r$. Expanding about this
stationary point gives, for every $|\bm u|\le1$,
\[
 f(\bm r)-f(\bm u)
 =(\bm r-\bm u)^{\mathsf T}K(\bm r-\bm u)
   +\lambda(1-|\bm u|^2).
\]
At a maximum, reflecting $\bm r$ across the plane normal
to any unit $\bm v$ with $\bm v\cdot\bm r\ne0$ gives
$\bm v^{\mathsf T}K\bm v\ge0$. Continuity covers the remaining
directions. Conversely $K\succeq0$ implies $\lambda>0$ and
proves maximality by the same identity.

Apply \eqref{eq:pareto} with independent effects and
inputs for each potential dominator. For $D_\alpha$
require individual optimality only at $y$. Principal
minors and nonnegative square roots give polynomial
conditions. For real algebraic data, quantifier
elimination and sampling~\cite{basu2017} decide these tests
and recover effects, readouts and inputs.

\subsubsection{Protected pairs and accumulation}

Call a pair $ab$ \emph{protected} if $t_*=\tau_{ab}$.
For nonparallel targets take the balanced columns of
\eqref{eq:pair-balance} and write $\bm P=P_{H_{ab}}\bm a_k$
for the orthogonal projection of the omitted target
onto the pair plane $H_{ab}$. Then
\begin{align}
 t_*=\tau_{ab}\quad\Longleftrightarrow\quad&
 \bm P\in\operatorname{conv}\{\pm\bm n_a,\pm\bm n_b\},\nonumber\\[-2pt]
 &\alpha_k|\bm a_k-\bm P|^2\le\tau_{ab}.
 \label{eq:tie}
\end{align}
Indeed equality forces the unique balanced pair
[Ref.~\cite{caiyu2026}, Theorem~1] and unbiasedness
by \eqref{eq:bias}. Adding $\alpha_k B_kB_k^{\mathsf T}$
to $\tau_{ab}P_{H_{ab}}$ preserves its maximum precisely
when $B_k$ is normal to $H_{ab}$ and $\alpha_k|B_k|^2\le\tau_{ab}$.
Thus $\bm n_k=\bm P$, allowed exactly in the fiber
\eqref{eq:fiber}. The test includes $i3$ at $g=0,1$.

For $0<g<1$ outside \eqref{eq:interval} the last inequality
must be strict to avoid isotropy. The projections
$0$ for $12$ and $g\bm a_i$ for $i3$ give the criteria
\begin{equation}\label{eq:protected-weights}
 \begin{aligned}
  12:\quad &\alpha_3<L,\\
  i3:\quad &g\le s_{i3}<1-\Delta\zeta .
 \end{aligned}
\end{equation}
Indeed a protected $i3$ pair requires
$\alpha_h\Delta^2<\tau_{i3}=\alpha_i(1-s_{i3})^2$
and $s_{i3}\ge g$. Together they force $\alpha_i>\alpha_h$
and $\zeta<\zeta_c$, excluding protection of $h3$.
On this seam $s=s_{i3}$, so \eqref{eq:balance} gives
$U<\alpha_3\le V_i$. For $\zeta\ge\zeta_c$,
$c_0\ge\Delta$ and
$R_0^2/\alpha_i=2(1-g)\zeta^2/(1+\zeta^2)\ge(1-g)^2$,
hence $U\ge V_i$ with equality only at $\zeta_c$.
Thus \emph{strict pair comparison} ($t_*>\tau_{ab}$
for all pairs) outside the interval is equivalent to
$\alpha_3>\max\{U,V_i\}$ and gives the interior copy of
Theorem~\ref{thm:axis}. A side seam at $s<g$ never
gives a scalar optimum.

\begin{theorem}[From a triangle to a segment]\label{thm:beyond}
For $0<g<1$ and $\alpha_3\notin[L,U]$ every scalar-optimal measurement
traces the same minimum-loss segment with its parent and
readouts fixed, varying only the maximizing pure state.
This segment is a proper part of the boundary,
\[
 \mathcal S_\alpha\subsetneq\operatorname{Min}\mathcal C_\alpha .
\]
Strictly positive Pareto points of higher loss approach
every point of the segment, including both ends.
\end{theorem}
\begin{proof}
By \eqref{eq:same-marginals} all scalar optima share
the unbiased marginals $N_*$. The top eigenspace of
$M_*$ has dimension at least two (Lemma~\ref{lem:certificate}).
Theorem~\ref{thm:axis} excludes isotropy. Thus only
the pure inputs on a great circle maximize the loss.

Since $M_*$ preserves $H$ and its normal, this circle
either lies in $H$ or contains $\bm a_3$. In the first
case the two weighted planar residuals are orthogonal
of length $\sqrt{t_*}$, giving the $12$ edge as in
\eqref{eq:states}. In the second, let $\bm u\in H$ be a
unit vector on the circle. As the input rotates,
$z=(\bm r\cdot\bm u)^2$ runs from zero to one. Since
$(\bm r\cdot\bm a_3)^2=1-z$, the errors interpolate
linearly as $(1-z)Q_3\mathbf e_3+zE$, where
\begin{equation}\label{eq:planar-candidate}
 E=((\bm u\cdot B_1)^2,(\bm u\cdot B_2)^2,0).
\end{equation}

For each interior $y^0$ of the segment we construct
attainable $y\to y^0$ with no slice point weakly below $y$.

\emph{Protected edge.}
For the protected pair $ab$ the slice is the edge $y_k=0$,
since the strict inequality in \eqref{eq:tie} leaves just
the pair plane maximizing. Write $t=t_*=\tau_{ab}$. We
tilt the maximizing input so the pair contributes less
than $t$, extending the orthogonal construction of
Ref.~\cite{caiyu2026}, Theorem~3.

Write $\bm a_k=\bm P+\ell\bm e$ for a unit normal $\bm e$
and $\ell>0$. If $\bm P$ is in the relative interior of
the fiber, take any unit $\bm u$ in the pair plane giving
the prescribed pair allocation. Replace the omitted column
by $\bm P-d\bm u$ for small $d>0$, using the readouts
of \eqref{eq:fiber}. The new quadratic form is
\[
 tP_{H_{ab}}+\alpha_k(d\bm u+\ell\bm e)
                   (d\bm u+\ell\bm e)^{\mathsf T}.
\]
Its largest eigenvalue exceeds $t$ by testing $\bm u$.
Its unit principal direction lies in the $\bm u,\bm e$
plane, has nonzero normal component and tends to $\bm u$
up to sign since $\alpha_k\ell^2<t$. Thus the pair contributes
strictly less than $t$. This covers $12$ and $i3$ for
$g<s_{i3}$, including the local case $g=0$.

\emph{A projection at a vertex.}
In the remaining case relabel so $g=s_{13}=s$.
Put $c=\Delta$, $\bm a_2=s\bm a_1+c\bm e$ and
$\kappa=t-\alpha_2c^2>0$. Here a displacement in the
desired direction may leave the fiber. Instead change
one conditional report at order $d$ and tune the pair at
order $d^2$ to select the maximizing direction.

Use coordinates $(1,3)$ along $\bm a_1,\bm a_3$.
Put $v=(s,c)$ and $\bm r=\sqrt{1-w^2}\,u+w\bm e$ with
$|u|=1$. Choose $u_0$ in the first quadrant with
$u_{0j}^2=\alpha_j y_j^0/t$ for $j=1,3$.
With $\beta=\alpha_2t/\kappa$, small fixed $\epsilon>0$ and
$D=\operatorname{diag}(s(1-s),c(1-c))$, set
\[
 \begin{gathered}
 m=\frac{v^{\mathsf T}Dv}{\operatorname{tr}D}
 =\frac{sc(s+c+2sc)}{1+s+c}\le sc,\\
 K=\beta(mI-vv^{\mathsf T}),\quad
 \bm b=-2\beta v+\epsilon u_0 .
 \end{gathered}
\]
To add $d^2(u^{\mathsf T}Ku+\bm b\cdot u)$ to the pair loss
to leading order at $w=0$, put
$D_0=\operatorname{diag}(1-s,1-c)/(2t)$,
$[F_1\ F_3]=-KD_0$ and $\xi=-D_0\bm b$.
For signs $a,b$ use
\[
 \begin{aligned}
 z_{ab}&=(as,bc)+d^2[aF_1+bF_3+ab(\xi_3/s,\xi_1/c)],\\
 G_{ab}&=(|z_{ab}|I+z_{ab}\cdot\bm\sigma)/
                 \sum_{a',b'}|z_{a'b'}|.
 \end{aligned}
\]
These rank-one effects sum to $I$. Since
$\operatorname{tr}(DK)=0$, $s(F_1)_1+c(F_3)_3=0$ and
\[
 |z_{ab}|=1+d^2\{a\xi_1+b\xi_3+
 ab[c(F_1)_3+s(F_3)_1]\}+O(d^4).
\]
Thus the bias and column of report $j=1,3$ change by
$d^2\xi_j$ and $d^2 F_j$ up to $O(d^4)$.

Copy $a$ for report 2 except at $(+,+)$, reversing it
there with probability $2d$. Then
$-\operatorname{Tr}(\rho H_2)=cw+d(1+\sqrt{1-w^2}\,v\cdot u)+O(d^2)$.
At $d=0$ the total loss $t-\kappa w^2$ peaks at zero
with curvature $-2\kappa$. Uniformly in $u$, compactness
confines all maximizers in $w$ to a neighborhood of zero.
There the loss is smooth and strictly concave in $w$.
Differentiating gives
$w=d\alpha_2c(1+v\cdot u)/\kappa+O(d^2)$.
Using $\alpha_1(1-s)^2=\alpha_3(1-c)^2=t$, substitution
gives the optimized loss
\[
 \begin{aligned}
 &t+d^2[u^{\mathsf T}Ku+\bm b\cdot u+\beta(1+v\cdot u)^2]+O(d^3)\\
 &\qquad=t+d^2[\beta(1+m)+\epsilon u_0\cdot u]+O(d^3).
 \end{aligned}
\]
Thus every maximizing $u$ tends to $u_0$. The resulting
allocation tends to $y^0$ and the omitted
contribution divided by $d^2$ tends to
$\beta(t/\kappa)(1+v\cdot u_0)^2>\beta(1+m)+\epsilon$
for small enough $\epsilon$, since $v\cdot u_0\ge\min(s,c)\ge m$.
The pair contribution is therefore below $t$.

\emph{Non-edge segment.}
For strict pair comparison let $s_*\bm v_*$ be the
optimal copy from \eqref{eq:angle}. Rotate it at fixed weights, writing
$\bm v(\omega)=\bm v_*\cos \omega+\bm w\sin \omega$ with $\bm w$ a planar
unit normal to $\bm v_*$. Vary $s$ in \eqref{eq:copyparent}
to keep $\lambda_H=\mu$. At $(0,s_*)$ the planar eigenvalues are
$t_*>\lambda_->0$. The simple principal eigenpair is smooth nearby.
With $b=\sum_{j=1}^2\alpha_j d_j$, differentiation gives
\[
 \partial_\omega \lambda_H=0,\qquad \partial_s \lambda_H=-2b<0,\qquad
 \mu'(s_*)>0 .
\]
Indeed each $\partial_\omega B_j=-s_*\bm w$ is transverse to
$\bm v_*$ and $\partial_s B_j=-\bm v_*$. Hence there is
a unique local smooth tie $s(\omega)$ with $s'(0)=0$ by the
implicit function theorem. It stays in the interior of T.
For $\bm u(0)=\bm v_*$ project the differentiated planar
eigenvector equation on $\bm w$. For $j=1,2$ this gives
\begin{equation}\label{eq:curve-derivative}
 \bm u'(0)=-\frac{s_*b}{t_*-\lambda_-}\bm w,\quad
 E_j'(0)=2d_j\bm a_j\cdot\bm u'(0).
\end{equation}
The two planar error derivatives have opposite nonzero
signs because
$\bm v_*$ lies strictly between the targets.
For $\omega\ne0$ sufficiently small the loss exceeds $t_*$
by uniqueness of the scalar optimum.

For $0<z<1$ the maximizing state
$\sqrt z\,\bm u(\omega)+\sqrt{1-z}\,\bm a_3$ gives $y_j=zE_j(\omega)$
for $j=1,2$ and $y_3=(1-z)Q_3+O(\omega^2)$ since $s'(0)=0$.
A slice point weakly below this allocation would need
\[
 z+O(\omega^2)=1-y_3/Q_3\le z'\le zE_1(\omega)/d_1^2,
\]
impossible for one sign of small $\omega$ by
\eqref{eq:curve-derivative}.

\emph{Global comparison.}
By compactness of the full region (Sec.~\ref{sec:framework})
choose $y'\in\operatorname{Min}\mathcal C_\alpha$ with
$y'\le y$. Since $y'$ lies above the plane,
\begin{equation}\label{eq:box-gap}
 0\le\alpha\cdot(y-y')<\alpha\cdot y-t_*\longrightarrow0 .
\end{equation}
Thus $y'\to y^0$ by positivity of the weights. In the
non-edge case $y^0>0$. On an edge both pair errors stay
positive, and a zero omitted error would let the radial
projection $t_*y'/(\alpha\cdot y')$ dominate $y'$.
Taking $y^0$ toward either end and choosing successively
closer approximants proves the endpoint claim.
\end{proof}

\subsubsection{Which individual optima can contribute?}

We now show that \emph{above} the supporting plane
$D_\alpha$ can contain only planar endpoints of the form
\eqref{eq:planar-candidate}. They must come from T with
a simple planar maximum tied with the axial loss. In
particular, positive Pareto points above the plane require
a measurement off the individual boundary.

\emph{Chart F and sharp endpoints.}
In F, including $P_1,P_2$, both $\bm n_1\pm\bm n_2$
are nonzero. Differentiating $(\Lambda^2+c^2)/2$
within \eqref{eq:block} gives the gradient $\Gamma$
of \eqref{eq:blockparent}. Its columns are nonnegative
multiples of the same axes $\bm u_j$ as the residuals.
The argument also applies at $g=0$ with $\Gamma_j=\gamma_j\bm a_j$
and $\bm u_j=\bm a_j$. Call axis $j$ maximizing
if $\alpha_j|B_j|^2=\lambda_{\max}(M)$.
If every axis with $\Gamma_j\ne0$ is maximizing,
a better scalar optimum would shorten each corresponding
residual. Each such $B_j$ is nonzero and parallel to
$\Gamma_j$, so the derivative toward that optimum would
be positive, contradicting convexity and \eqref{eq:body}.

Otherwise change each maximizing column by $\epsilon B_j$
and one other column with $\Gamma_k\ne0$ by
$-K\epsilon\bm u_k$. For large fixed $K$ the derivative
is negative, so small $\epsilon>0$ preserves compatibility.
The axes stay fixed and the gap preserves the maximizing
eigenspace. All maximizing inputs thus give errors scaled
by $(1-\epsilon)^2$. This includes $P_1,P_2$.
At $P_3$ take $\bm n_j=\epsilon\bm a_j$ for $j=1,2$ and
$(1-\epsilon)\bm a_3$ on the axis. Then $\Lambda=O(\epsilon)$
and the same scaling holds on the top planar eigenspace.
Thus for orthogonal targets too, individual optima
give no Pareto points above the plane.

\emph{Chart T.} If $\mu>\lambda_H$, increase $c$ slightly and adjust
$s$ in \eqref{eq:copyparent}. The only maximizing directions
remain axial with smaller error. If $\lambda_H>\mu$, move both
planar columns a fraction $\epsilon$ toward their targets
and decrease $c$ by $K\epsilon$. Since $c>0$ and the planar
cost is Lipschitz, a fixed large $K$ preserves compatibility
for small $\epsilon$. Every maximizing direction stays
planar with all errors scaled by $(1-\epsilon)^2$.
At $\lambda_H=\mu$ a double planar eigenvalue gives three
orthogonal weighted residuals of equal length. The
reciprocal construction of Corollary~\ref{cor:correspondence}
then gives scalar optimality.

It remains to exclude nonplanar allocations from a
higher tie with a simple planar maximum. Choose
$\bm u$ as in \eqref{eq:planar-candidate} with
$d_j'=\bm u\cdot B_j\ge0$ for $j=1,2$. This is possible
by the nonnegative off-diagonal entry of the planar Gram
matrix. Put $b'=\sum_{j=1}^2\alpha_j d_j'>0$.
If $\bm u$ is parallel to $\bm v$, take $\bm u=\bm v$
since $\bm a_j\cdot\bm v\ge g\ge s$. A smaller scalar
optimum would require $s'<s$ by the axial bound.
But $|\bm n'_j|\le s'$ then increases the loss on
$\bm v$, even if one $d'_j$ vanishes. Thus above the
plane $\bm u,\bm v$ are independent.

To lower the loss \emph{at fixed shares}, use right singular
vectors. Each maximizing input equals $Z\bm b/\sqrt{\lambda_H}$
for a unit top right singular vector $\bm b$, with errors
$\lambda_H b_j^2/\alpha_j$. For $b_3\ne0$ we keep $\bm b$
maximal. Change the copied column to
$\bm n=s\bm v+\epsilon\bm d$ with $\bm d\in H$,
$\bm u\cdot\bm d=1$ and $\bm v\cdot\bm d=-K$.
In planar coordinates let $C$ consist of the two new
weighted residuals. It stays invertible
by \eqref{eq:residual-det}. The simple largest eigenvalue
$\lambda_\epsilon$ of $CC^{\mathsf T}$ has derivative
$-2b'$ at zero by testing $\bm u$.
Put
\[
 P=\lambda_\epsilon I_2-C^{\mathsf T}C,\qquad
 \bm z=(b_1,b_2)^{\mathsf T}/b_3 .
\]
Since $P\bm z=0$ initially and $P\succeq0$ for either sign
of $\epsilon$, smoothness gives $\bm z^{\mathsf T}P\bm z
=O(\epsilon^2)$. Choose the third weighted residual
$\bm w+\eta\bm a_3$ with
\[
 \bm w=C^{-\mathsf T}P\bm z=O(\epsilon),\qquad
 \eta=\sqrt{\lambda_\epsilon-|\bm w|^2-\bm z^{\mathsf T}P\bm z}.
\]
For the resulting $Z_\epsilon$ the matrix
\[
 \lambda_\epsilon I_3-Z_\epsilon^{\mathsf T}Z_\epsilon
 =[I_2\mid{-}\bm z]^{\mathsf T}P[I_2\mid{-}\bm z]\succeq0
\]
annihilates $\bm b$. For the new third column
$\bm n'_3=\bm a_3-(\bm w+\eta\bm a_3)/\sqrt{\alpha_3}$,
the two signs cancel the planar tilt to first order,
\[
 \frac{|\bm n+\bm n'_3|+|\bm n-\bm n'_3|}{2}
 =1+\epsilon\left(-sK+\frac{cb'}{\sqrt{\alpha_3\lambda_H}}\right)
 +O(\epsilon^2).
\]
For large fixed $K$ and small $\epsilon>0$ this is below
one. Use \eqref{eq:mixparent} for the two columns in their
plane with a dummy fair sign, then copy the first report.
The new input $Z_\epsilon\bm b/\sqrt{\lambda_\epsilon}$
maximizes and scales every error by
$\lambda_\epsilon/\lambda_H<1$.
This leaves only $b_3=0$, the planar endpoint.

\emph{Full-boundary coverage.}
Combining this exclusion with Corollary~\ref{cor:correspondence}
and Theorem~\ref{thm:beyond} gives
\begin{equation}\label{eq:D-all}
 L\le\alpha_3\le U\iff
 D_\alpha=\operatorname{Min}\mathcal C_\alpha=\mathcal S_\alpha=\Sigma_\alpha .
\end{equation}
Each of the three adjacent equalities on the right is
individually equivalent to the weight condition. Two
more equivalent conditions are coverage of the entire
boundary by one fixed parent with fixed readouts and
coverage by every scalar-optimal measurement.
Indeed, inside the interval Theorem~\ref{thm:axis} and
$\mathcal S_\alpha\subseteq D_\alpha$ give all assertions.
Outside, the positive higher-loss points of
Theorem~\ref{thm:beyond}
exclude both $D_\alpha=\operatorname{Min}\mathcal C_\alpha$
and $\operatorname{Min}\mathcal C_\alpha=\mathcal S_\alpha$.
A fixed measurement cannot cover two losses, and
isotropy fails.

\subsubsection{Non-edge segments and a local Pareto curve}

\begin{figure*}[tp]
\capstart
\centering
\includegraphics[width=\textwidth]{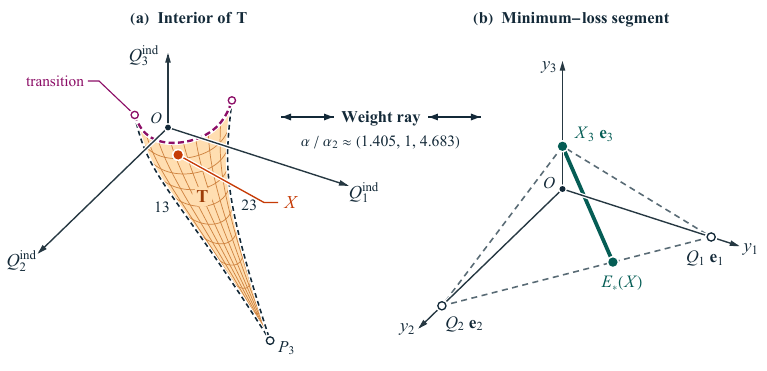}
\caption{\label{fig:segment-correspondence}The non-edge
bijection at $g=17/20$.
(a) The orange region excludes the dashed transition
(purple), both side seams and $P_3$. The point $X$ at
$(p,q,s)=(4/5,3/5,16/25)$ fixes the displayed weight ray.
(b) Only the solid segment is attained on the intercept
plane. Its ends in the original coordinates recover $X$.
Both panels use the view of
Fig.~\ref{fig:correspondence} and equal axis scales in the
original squared errors, enlarged uniformly by $640/186$ in (b).}
\end{figure*}

\begin{corollary}[Non-edge segments]\label{cor:nonedge}
At fixed $g$ there is a bijection among the individual
Pareto points in the strict interior of T ($pq>0$,
$0<s<\chi$), all positive weight rays with
$\alpha_3>\max\{U,V_i\}$ and all non-edge minimum-loss
segments in the original squared-error coordinates.
For $j=1,2$ set
\begin{equation}\label{eq:segment-from-X}
 \begin{gathered}
 c=1-\sqrt{X_3},\qquad s=\sqrt{1-c^2},\\
 d_j=(c^2-X_j)/(2s)>0,\quad E_*(X)=(d_1^2,d_2^2,0).
 \end{gathered}
\end{equation}
Then $X_3=Q_3$ and
\begin{equation}\label{eq:segment}
 \boxed{\begin{aligned}
 \mathcal S_\alpha&=\operatorname{conv}\{X_3\mathbf e_3,E_*(X)\}\\
 &=\{(zd_1^2,zd_2^2,(1-z)Q_3):0\le z\le1\}.
 \end{aligned}}
\end{equation}
At each such ray
\begin{equation}\label{eq:strict-D}
 \mathcal S_\alpha\subsetneq D_\alpha
 \subsetneq\operatorname{Min}\mathcal C_\alpha .
\end{equation}
Locally in $y_3=0$ the Pareto boundary is a smooth curve
in $D_\alpha$ through $E_*(X)$. Each point on this arc
fixes the joint effects and has exactly two antipodal inputs.
\end{corollary}

\begin{proof}
\emph{From the weights to the segment.}
The weights exclude both protected pairs in
\eqref{eq:protected-weights}, giving the interior copy
of Theorem~\ref{thm:axis}. Equivalently, solve the
polynomial conditions for $0<s<1$, $c>0$ and unit $\bm v$ strictly
between the planar targets. With $B_j=\bm a_j-s\bm v$,
\begin{equation}\label{eq:copy}
 \begin{gathered}
 c^2=1-s^2,\quad d_j=\bm v\cdot B_j>0,\quad B_1\cdot B_2>0,\\
 \sum_{j=1}^2\alpha_j d_j B_j=t\bm v,\qquad t=\alpha_3(1-c)^2 .
 \end{gathered}
\end{equation}
Indeed the transverse equation is \eqref{eq:angle}.
Conversely the positive Gram eigenvector and the test
on $\bm v$ in Theorem~\ref{thm:axis} give $R(s)^2=t$,
so \eqref{eq:balance} fixes $t=t_*$ and uniqueness fixes
the copy.

Use \eqref{eq:copyparent} with reports $(a,a,b)$,
undoing any reversal of sign 2. The principal plane
gives all inputs for \eqref{eq:segment},
\begin{equation}\label{eq:segment-states}
 \bm r=\pm\sqrt z\,\bm v\ \pm\sqrt{1-z}\,\bm a_3
\end{equation}
with independent signs. Now $X_j=|B_j|^2=c^2-2sd_j$.
The transverse components in \eqref{eq:cone} give
\begin{equation}\label{eq:copy-gaps}
 d_j^2<X_j=d_j^2+\Delta^2\xi_{3-j}^2<Q_j,\qquad X_3=Q_3 .
\end{equation}
The upper inequality follows by testing along $B_j$,
where the other planar error is positive.

\emph{Recovering the point and the ray.}
From the ends $Q_3\mathbf e_3$ and $E_*$ recover
\begin{equation}\label{eq:segment-inverse}
 X_3=Q_3,\quad d_j=\sqrt{E_{*,j}},\quad X_j=c^2-2sd_j
\end{equation}
with $c,s$ from \eqref{eq:segment-from-X}. The projections
$\bm a_j\cdot\bm v=s+d_j$ give
$\xi_j=[s+d_j-g(s+d_{3-j})]/\Delta^2$ in \eqref{eq:cone}.
Resolving \eqref{eq:copy} in the target basis yields
\begin{equation}\label{eq:copy-ray}
 \frac{\alpha_1}{\alpha_2}=\frac{\xi_1 d_2}{\xi_2 d_1},
 \qquad \alpha_3=\frac{\alpha_1d_1^2+\alpha_2d_2^2}{(1-c)^2}.
\end{equation}
Conversely any strict interior point has $\xi_j>0$,
$\bm a_j\cdot\bm v\ge g\ge\chi>s$ and $B_1\cdot B_2>0$
by \eqref{eq:cone} and \eqref{eq:copy-dot}. Equation~\eqref{eq:copy-ray}
makes $\sum_j\alpha_jd_jB_j$ parallel to $\bm v$ with
projection $t$, proving \eqref{eq:copy}. Both $d_j>0$,
so this non-edge segment requires strict comparison
(Fig.~\ref{fig:segment-correspondence}).

\emph{Varying the measurement at fixed weights.}
The rotation in Theorem~\ref{thm:beyond} gives a smooth
arc of planar endpoints $E$ of tied measurements in T,
with opposite nonzero derivatives at $E_*(X)$. We must rule out \emph{all}
dominators, even those that change the joint effects,
biases and maximizing state.

Along the rotation write $\bm n_1=\bm n_2=s\bm v$ and
$d_j'=\bm u\cdot B_j>0$ near $\omega=0$. Sums here
run over $j=1,2$. We have
$T=\sum_j\alpha_j(d_j')^2=\alpha_3(1-c)^2$ and
$\sum_j\alpha_jd_j'B_j=T\bm u$.
Take arbitrary competitors weakly below $E(\omega)$ as
$\omega\to0$, using tildes for their data. Their losses
lie between $t_*$ and $T\to t_*$. Compactness and
uniqueness give convergence of the marginals to $N_*$.
Since $y_3=0$, the maximizing inputs $\bm r$ giving these
points can tend only to $\pm\bm v_*$ by \eqref{eq:segment-states}.
Arrange $\bm r\to\bm v_*$ by replacing $\bm r$ with
$-\bm r$ and $\widetilde G_\nu$ with the Bloch inversion
of $\widetilde G_{-\nu}$ if needed. This negates the biases but preserves
the columns, errors and maximality. Thus
\[
 0<f_j=-\operatorname{Tr}(\rho\widetilde H_j)
 =\widetilde B_j\cdot\bm r-\widetilde x_j\le d_j',
 \qquad f_j\to d_j>0 .
\]
Put $T'=\sum_j\alpha_j f_j^2$, $\delta=\sum_j(d_j'-f_j)$.
By \eqref{eq:qubit-test},
\[
 \sum_j\alpha_j f_j\widetilde B_j=\lambda\bm r,\qquad
 \lambda=T'+\sum_j\alpha_j f_j\widetilde x_j\le T',
\]
where the inequality follows by testing $-\bm r$ with
planar errors $(f_j+2\widetilde x_j)^2$.

To bound the cost of disagreeing readouts, normalize
$k_j\propto\alpha_j f_j$ to sum to one.
Let $w_-$ be the competitor's probability of unequal planar
signs on $I/2$. Since $T'\le T$, \eqref{eq:fixed-device-bounds}
gives $\bm a_3\cdot\widetilde{\bm n}_3\ge c$. Pair the
Bloch part of each effect with
$s(k_1\nu_1+k_2\nu_2)\bm v+c\nu_3\bm a_3$ as in
\eqref{eq:sign-vectors}. Its norm is one at agreement and
$\sqrt{1-4s^2k_1k_2}$ otherwise, uniformly below one.
Thus $s\sum_jk_j\bm v\cdot\widetilde{\bm n}_j+c^2
\le1-\eta w_-$ for fixed $\eta>0$. Since $\bm v\cdot\bm r\to1$,
stationarity gives for some $C>0$
\begin{align}
 Cw_-&\le\sum_j\alpha_j f_j(s-\bm v\cdot\widetilde{\bm n}_j)
 \nonumber\\
 &\le T'\bm v\cdot\bm r-\sum_j\alpha_j f_j\bm v\cdot B_j .
 \label{eq:disagreement}
\end{align}
Subtract $T'\bm v\cdot(\bm r-\bm u)$ from the last line.
By the eigenvector equation the remainder is the sum of
$-(d_j'-f_j)$ times
$\alpha_j[(d_j'+f_j)\bm v\cdot\bm u-\bm v\cdot B_j]\to
\alpha_j d_j>0$.

Only unequal signs contribute to the report difference,
so $|\widetilde{\bm n}_1-\widetilde{\bm n}_2|
+|\widetilde x_1-\widetilde x_2|\le4w_-$. Subtracting
signed errors yields
$|(\bm a_1-\bm a_2)\cdot(\bm r-\bm u)|\le4w_-+\delta$.
Write $\bm v=a\bm u+b(\bm a_1-\bm a_2)$ with
$a\to1$, $b\to0$, possible since $\bm v_*$ lies strictly
between the targets. For some $C'>0$ we obtain
\[
 \begin{aligned}
 C'(w_-+\delta)&\le T'\bm v\cdot(\bm r-\bm u)\\
 &\le T'[-\tfrac a2|\bm r-\bm u|^2+|b|(4w_-+\delta)] .
 \end{aligned}
\]
Thus for small $|\omega|$, $w_-=\delta=0$ and
$\bm r=\bm u$, excluding even biased dominators.

Equality in \eqref{eq:disagreement} forces
$\bm a_3\cdot\widetilde{\bm n}_3=c$ and saturation at
each nonzero effect. The axial error bound then fixes
$\widetilde{\bm n}_3=c\bm a_3$, $\widetilde x_3=0$.
Each remaining effect is proportional to
$I+(\nu_1s\bm v+\nu_3c\bm a_3)\cdot\bm\sigma$ with
$\nu_2=\nu_1$. Normalization gives zero sign means and
the axial column gives zero correlation. Thus the four
masses are $1/4$, fixing \eqref{eq:copyparent} even after
undoing inversion. Exactly $\pm\bm u$ realize $E$.
Conversely, by \eqref{eq:curve-derivative} the arc
takes every first coordinate near $E_{*,1}$. Matching
that of any nearby planar Pareto point forces the
second coordinate to agree by nondominance. Thus the
arc exhausts the boundary locally in $y_3=0$. Uniqueness
of $N_*$ gives higher loss
on both sides of $E_*(X)$, proving the first strict
inclusion in \eqref{eq:strict-D}. The positive approximants
of Theorem~\ref{thm:beyond} prove the second.
\end{proof}

This local result in $y_3=0$ holds at fixed weights.
The bijection across weights uses the segment in the
original squared errors. Normalizing each axis by its
intercept loses information, as the bisector example
in Appendix~\ref{app:bisector} illustrates.

\subsubsection{Varying the axial weight and protecting a pair}

Changing the weights moves the optimum itself. As
$\alpha_3$ decreases from infinity to $L$ at fixed planar
weights, $N_*$ varies continuously by compactness and
uniqueness. By \eqref{eq:balance}, $s$ increases strictly
from zero to one and $t_*$ decreases strictly. In the
high-weight limit $X\to P_3$ and the planar matrix tends to
$H_0=\sum_{j=1}^2\alpha_j\bm a_j\bm a_j^{\mathsf T}$. Thus
$t_*\to\lambda_{\max}(H_0)$ and $\bm v$ tends to its
principal direction between the targets (the weighted
Gram matrix has positive off-diagonal entry). The axial
endpoint tends to zero and $d_j$ to the corresponding
target projection.

On the strict branch \eqref{eq:angle} the smaller planar eigenvalue is
$\lambda_-=\alpha_i\sin^2\theta_i+\alpha_h\sin^2\theta_h$.
Differentiation gives
\[
 \Phi_{\theta_i}=t_*-\lambda_-+s(\alpha_i d_i+\alpha_h d_h)>0 .
\]
Equal weights fix the bisector. For $\alpha_i>\alpha_h$
the root precedes it, so $d_i>d_h$ and
\[
 \theta_i'(s)=\frac{\alpha_i\sin\theta_i-\alpha_h\sin\theta_h}
                  {\Phi_{\theta_i}}<0
\]
by $\Phi=0$. Now $d_h'=-1+\sin\theta_h\,\theta_i'<-1<d_i'$.
Consequently $d_h/d_i$ decreases and
$\alpha_i d_i^2/t_*=[1+(\alpha_h/\alpha_i)(d_h/d_i)^2]^{-1}$
increases strictly with $s$.

Yet $X_h$ need not be monotone. For $V_i>U$ the limiting
columns at $V_i$ give $\theta_i=0$ and $s=g$ by continuity.
Here $\Phi_{\theta_i}>0$ still holds
since $\alpha_i(1-g)^2>\alpha_h\Delta^2$.
Thus $\theta_i'$ has a strictly negative limit and
$X_h'=-2d_h-2s\sin\theta_h\,\theta_i'$ is positive near $s=g$,
and negative near $s=0$ since $d_h(0)>0$ and $\Phi_{\theta_i}(0)>0$.

\begin{figure*}[tp]
\capstart
\centering
\includegraphics[width=\textwidth]{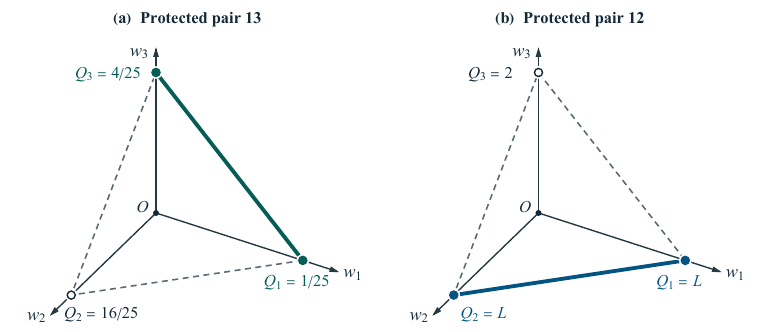}
\caption{\label{fig:segments}Protected edges at $g=4/5$.
Each panel uses the view of Fig.~\ref{fig:segment-correspondence}
with equal scales in $w_j=y_j/Q_j$. The three unit
intercepts are labeled by their original $Q_j$. Only the
solid edge is attained in $\sum_j w_j=1$.
(a) At $\alpha=(1,1/16,1/4)$ the $13$ edge survives at
$\alpha_3=V_1$ with compulsory copying.
(b) At $\alpha=(1,1,L/2)$ with $L=(2/\sqrt5-1/\sqrt2)^2$
the $12$ edge lies at $y_3=0$ although $X_3=1$ and $Q_3=2$.
The axial Pareto point $(0,0,4)$ has $w_3=2$ outside the plot.}
\end{figure*}

\emph{Realizing the protected edges.}
For either protected pair $ab$ outside $[L,U]$,
$\bm n_k$ is the projection of the omitted target
$\bm a_k$ onto the pair plane by \eqref{eq:tie}. Thus
$X_a=Q_a$, $X_b=Q_b$ and $X_k<Q_k$. All edge points
and their realizing states follow from the maximizing circle,
\begin{equation}\label{eq:protected-D}
 \mathcal S_\alpha=\{y\in\Sigma_\alpha:y_k=0\},\quad
 \bm r=\sum_{j=a,b}\delta_j\sqrt{y_j/Q_j}\,\bm u_j
\end{equation}
as in \eqref{eq:states}, with $\bm u_j=B_j/\sqrt{Q_j}$
and independent signs. Lowering $\alpha_k$ alone preserves
the marginals and the edge, so neither edge fixes a ray.

\begin{corollary}[Protected pair $i3$]\label{cor:side}
For $U<\alpha_3\le V_i$, $\mathcal S_\alpha=D_\alpha$
is the $i3$ edge. This range exists exactly when $\zeta<\zeta_c$.
\end{corollary}
\begin{proof}
By \eqref{eq:protected-weights} these weights give
$g\le s=s_{i3}<1-\Delta\zeta$. Use the balanced pair
\eqref{eq:pairparent} with columns $s\bm a_i,c\bm a_3$.
Report sign $i$ or its reverse for $h$ with probabilities
$(1\pm g/s)/2$, giving $\bm n_h=g\bm a_i$.
Every T measurement has planar scale at most $g\le s$, hence
$\mu\le\tau_{i3}=t_*$. No higher endpoint
\eqref{eq:planar-candidate} can contribute to $D_\alpha$.

As $\alpha_3\downarrow V_i>U$, continuity gives
$d_i\to1-g$, $d_h\to0$ and $c\to\Delta$. Thus
\eqref{eq:segment} tends to the $i3$ edge. At $V_i$,
$s=g$ forces copying [Fig.~\ref{fig:segments}(a)].
As $\alpha_3$ falls toward $U$, $s$ increases along
the F seam to $1-\Delta\zeta$.
\end{proof}

\emph{The triangle interval $L\le\alpha_3\le U$.}
At $U$ the omitted direction ties at $t_*=\alpha_h\Delta^2$
if $V_i>U$. Otherwise the strict branch reaches the
transition directly. Since $\bm v=p\bm u_1+q\bm u_2$ there,
$E_*(X)$ tends to $(p^2Q_1,q^2Q_2,0)$, a vertex exactly
when $V_i=U$. In both cases the circle expands to the
whole pure-state sphere. The complete triangle persists
through $L$ (Theorem~\ref{thm:axis}).

\begin{corollary}[Protected pair $12$]\label{cor:base}
For $0<\alpha_3<L$, $\mathcal S_\alpha=D_\alpha$ is the $12$ edge.
\end{corollary}
\begin{proof}
Keep the balanced pair and fair third sign used at $L$.
Only the planar circle still maximizes, so the edge is
unchanged as $\alpha_3$ falls. For every T measurement
$\mu\le\alpha_3<L=t_*$, again excluding higher endpoints.
\end{proof}

\subsubsection{When an axial Pareto point requires bias}\label{sec:axial}

A protected $12$ edge need not preclude a Pareto
point on the third axis above the plane. For weights
$(1,1,\beta)$ no point there is attainable for $\beta<L/2$.
At $\beta=L/2$ its only attainable point is
\begin{equation}\label{eq:bias-axis}
 (0,0,4)\in\operatorname{Min}\mathcal C_\alpha .
\end{equation}
Every realization appends a constant sign to the balanced
pair and uses the opposite pole [Fig.~\ref{fig:segments}(b)].
We give a quantitative bound because the rate at which
the axial error can fall just above threshold will
distinguish a qubit from two copies.

The estimate also allows a small tilt, useful for
comparing unequal blocks. Take any nonparallel pair
with $\widetilde g=\bm a_1\cdot\bm a_2\ge0$ after
relabeling, and put $\delta=|\bm a_3-\bm a|$ for a
unit normal $\bm a$ to the pair. Use the balanced
axes of \eqref{eq:pairaxes} with $p=q=1/\sqrt2$, so
\[
 e=\sqrt{\tau_{12}}=\sqrt{(1+\sqrt{1-\widetilde g^2})/2}-1/\sqrt2 .
\]
If $(0,0,k^2)$ is attainable with $k>0$, then
\begin{equation}\label{eq:axis-bound}
 k\ge2-512(\epsilon_++\delta),\qquad
 \epsilon=2\beta/e^2-1 .
\end{equation}
For $\delta=0$ one must also have $\epsilon\ge0$.

\emph{Stationarity and compatibility.}
By Bloch inversion with reversed signs and the opposite
input if needed, take $-\operatorname{Tr}(\rho H_3)=
B_3\cdot\bm r-x_3=k$. The first two errors vanish.
Stationarity in \eqref{eq:qubit-test}
then gives $\beta k B_3=\lambda\bm r$, hence
\[
 B_3=b\bm r,\quad \lambda=\beta kb,\quad 0<b\le k\le2 ,
\]
using $M\preceq\lambda I$ and $\lambda>0$.
Put $x=k-b=-x_3$, $w=1-x$, $\xi=b\bm a\cdot\bm r$ and
$z=|\bm a_3\cdot\bm a-\xi|$. Thus $0\le x\le1$ and
$z\le|\bm n_3|=|\bm a_3-b\bm r|\le w$.

Group the effects $\pi_\nu I+\bm z_\nu\cdot\bm\sigma$
by the third sign. Their two total masses are $(1\pm x)/2$
in some order, and their vector sums along $\bm a$ have absolute
value $z/2$. Within either group the sum of planar lengths
is bounded by the square root of the squared mass minus
$z^2/4$, by the triangle inequality applied to the planar
length and signed axial component. Since
$|\nu_1\bm u_1+\nu_2\bm u_2|=\sqrt2$, this gives
\begin{align*}
 C&=\sum_{i=1}^2\bm u_i\cdot\bm n_i\le\sqrt2 f,\\
 f&=\tfrac12\left[\sqrt{(1+x)^2-z^2}+\sqrt{w^2-z^2}\right].
\end{align*}
On the other hand
$\sum_{i=1}^2 B_i B_i^{\mathsf T}\preceq
\beta(kbI-b^2\bm r\bm r^{\mathsf T})$.
Taking the trace in the plane and using Cauchy--Schwarz,
\begin{align*}
 2e+\sqrt2(1-f)&\le\sqrt2+2e-C\\
 &=\sum_{i=1}^2\bm u_i\cdot B_i
 \le\sqrt{2\beta(4+T)},\\
 T&=2kb-b^2+\xi^2-4.
\end{align*}

Combining the bounds gives, with $D=\sqrt2/e$,
\begin{equation}\label{eq:axis-trace}
 [2+D(1-f)]^2\le(1+\epsilon)(4+T).
\end{equation}
Since $|\xi|\le b\le k\le2$, $0\le4+T\le8$. Dropping
the quadratic term on the left gives
\begin{equation}\label{eq:axial-est}
 4D(1-f)\le T+8\epsilon_+ .
\end{equation}

\emph{Forcing the third readout toward a constant.}
For $w>0$ we have $1-f\ge z^2/[2w(1+x)]$ by concavity.
Expanding $|\bm a_3-b\bm r|^2\le w^2$ and using
$b\le2$, $|\xi|\le1+z$ gives
\[
 b^2\le2\xi-1+w^2+4\delta\le1+2z+w^2+4\delta .
\]
Use $b\le1+z+w^2/2+2\delta$ in the linear term to get
\begin{align*}
 T-8\delta&=b^2+2xb+\xi^2-4-8\delta\\
 &\le(4+2x)z+z^2+(1+x)w^2-2w\\
 &\le(5+x)z-(1+x^2)w\\
 &\le19(1-f)-w/32 .
\end{align*}
Here $z^2\le wz$. The last step follows by completing the
square in $z$, using
\begin{align*}
 38(1+x^2)-(1+x)(5+x)^2&\ge13-35x+26x^2\\
 &\ge127/104>38/32 .
\end{align*}
Since $4D\ge4\sqrt2/(1-1/\sqrt2)>19$,
\eqref{eq:axial-est} gives $w\le256(\epsilon_++\delta)$.
Since $b\ge1-|\bm n_3|\ge1-w$, we have $k=b+1-w\ge2-2w$,
proving \eqref{eq:axis-bound} also for $w=0$.

\emph{Return to the normal target.}
When $\delta=0$ and $\epsilon\le0$ we must have $w=0$,
so $b=\xi=1$, $k=2$, $T=0$, $\bm r=\bm a_3$ and $N_3=-I$
up to sign. The trace bound gives $2e\le\sqrt{8\beta}$,
hence $\epsilon=0$ and $\lambda=e^2$. Now $M\preceq e^2 I$
gives $|B_i|\le e$ for $i=1,2$, so
$2e\le\sum_{i=1}^2\bm u_i\cdot B_i$ forces $B_i=e\bm u_i$.
Zero planar errors at the pole give $x_i=0$. The constant
third sign and unique pair effects fix the joint
measurement. This proves \eqref{eq:bias-axis}, since
any dominator would have to lie on this same axis.

For $\beta=\alpha_3\ge L/2$ append a sign of mean $x_3=-x$,
$0\le x\le1$. At fixed $u=\bm r\cdot\bm a_3$
the largest loss is $F(u)=L(1-u^2)+\alpha_3(u+x)^2$.
Since
\[
 F(1)-F(u)=(1-u)[(\alpha_3-L)(1+u)+2\alpha_3 x],
\]
both $x=1$ and $x=(L/\alpha_3-1)_+$ give a maximum at
$u=1$. The latter gives $(0,0,(1+x)^2)$, strictly
improving on \eqref{eq:bias-axis} above threshold.

\section{Common-state boundaries in finite dimensions}
\label{sec:fd-common}

One critical block fixes the individual region.
Other blocks can affect the measurements realizing it
(Corollary~\ref{cor:rigidity}). On a common input even
shorter residuals can give a larger loss if they align.
What fixes the supporting plane, which allocations on it
are attainable, and do all such slices determine the
full Pareto boundary?

\emph{Critical and active blocks.}
Use the qubit decomposition \eqref{eq:operators} and write
\[
 g_-=g_*=\min_k g_k,\qquad
 g_+=\tfrac12\|\{A_1,A_2\}\|=\max_k g_k .
\]
Here $g_-<1$, $g_+>0$. Write $t(g,\alpha)$ for the
qubit minimum and $t_k=t(g_k,\alpha)$,
$t_\pm=t(g_\pm,\alpha)$. A block is \emph{critical}
if $g_k=g_-$, \emph{active} if $t_k=t_*$ and
\emph{inactive} if $t_k<t_*$. It is \emph{isotropic}
if its scalar optimum has $M=t_k I$. The weights can
affect activity and isotropy. We will show
\begin{equation}\label{eq:largest}
 \boxed{t_*=\max_k t_k=\max\{t_-,t_+\}.}
\end{equation}

\emph{Direct sums and maximizing states.}
Compression preserves compatibility and all expectations
on a block, so $t_*\ge t_k$ even for coupled marginals.
Conversely, for block-diagonal marginals let $H_{jk}$ be
the local residuals in the original labels and $W_k$ the
local maximum. For block projections $\Pi_k$ put
$w_k=\operatorname{Tr}(\rho\Pi_k)$ and
$\rho_k=\Pi_k\rho\Pi_k/w_k$ when $w_k>0$.
With $\bm\eta_k=(\sqrt{\alpha_j}\operatorname{Tr}(\rho_kH_{jk}))_j$
and $\bar{\bm\eta}=\sum_k w_k\bm\eta_k$,
\begin{align}
 \alpha\cdot q^N(\rho)
 &=\sum_k w_k\bigl(|\bm\eta_k|^2-|\bm\eta_k-\bar{\bm\eta}|^2\bigr),
 \label{eq:direct-states}\\
 W_\alpha(N)&=\max_k W_k .\label{eq:direct-max}
\end{align}
The first line expands $|\bar{\bm\eta}|^2$ and a local
maximizer gives the second. A state maximizes exactly
when each occupied block has $W_k=\max_l W_l$,
$\rho_k$ attains $W_k$ and all occupied blocks have
the same signed vector. This includes mixed
states with all coherences allowed by positivity.

Combine local optima by \eqref{eq:sum}, restoring the
original labels and reporting $\nu$. This attains
$\max_k t_k$. To reduce this maximum to two blocks we
need two different constraints on the planar residuals.

\emph{Testing one block.}
Let $0\le g\le1$, $\Delta=\sqrt{1-g^2}$ and $t=t(g,\alpha)$.
For a trial radius $R\ge0$ put
\[
 e_j=R\ell_j,\qquad c_R=(1-e_3)_+,\qquad
 s_R=\sqrt{1-c_R^2}.
\]

\begin{lemma}[Two planar tests]\label{lem:two-tests}
The bound $t\le R^2$ holds exactly when
\begin{align}
 \sqrt{1+2pq\Delta}&\le s_R+p e_1+q e_2,
   \label{eq:first-test}\\
 \sqrt{1-2(1-g)u(1-u)}&\le s_R+\sqrt{u^2 e_1^2+(1-u)^2 e_2^2}
   \label{eq:second-test}
\end{align}
for all $p,q\ge0$ with $p^2+q^2=1$ and all $0\le u\le1$,
respectively.
At the least passing radius some inequality is tight.
Each tight direction recovers the optimal marginals,
with $s=s_R$ and $c=c_R$.
\end{lemma}
\begin{proof}
Suppose $t\le R^2$. Lemma~\ref{lem:certificate} and the
half turn of Sec.~\ref{sec:qubit-common} give \eqref{eq:block}
also at $g=0,1$. Thus $|B_j|\le e_j$ by
\eqref{eq:fixed-device-bounds}, $c\ge c_R$ and $\Lambda\le s_R$.
In \eqref{eq:pairaxes} we have $p h_1+q h_2=J$ (at $g=1$
choose orthonormal planar axes with $p\bm u_1+q\bm u_2=\bm a_1$).
Pairing the columns with $p\bm u_1,q\bm u_2$ gives
at most $\Lambda$ by \eqref{eq:planar-bound} and the
residuals give at most $p e_1+q e_2$. This proves
\eqref{eq:first-test}.
For $\lambda=(u,1-u)$ put
$\bm b=(\lambda_1\ell_1,\lambda_2\ell_2,0)^{\mathsf T}$.
Then \eqref{eq:second-test} follows from
\[
 \Big|\sum_{j=1}^2\lambda_j\bm a_j\Big|
 \le\sum_{j=1}^2\lambda_j|\bm n_j|+|Z\bm b|
 \le s_R+R|\bm b| .
\]

For $0<g<1$ take $R=\sqrt t$. Theorem~\ref{thm:axis}
gives $s=s_R$. At balance, \eqref{eq:three-balance}
makes \eqref{eq:first-test} tight. On the protected
side seam take $p_i=1$ for the same conclusion. For
the interior copy take $\lambda_j\propto\alpha_jd_j$.
Equation~\eqref{eq:copy} gives
$\sum_j\lambda_j B_j=R|\bm b|\bm v$, saturating
\eqref{eq:second-test}. Both right sides increase strictly
with $R$. Thus failure is certain below $\sqrt t$.
The same reasoning applies to a feasible measurement
saturating a test at its own radius, as at the two
remaining overlaps.

For $g=0$ use \eqref{eq:orthparent} with coefficients
from Ref.~\cite{caiyu2026}, Sec.~IV, Theorem~2 and Appendix~B,
\begin{equation}\label{eq:orth}
 \gamma_j=(1-R\ell_j)_+,\qquad \sum_j\gamma_j^2=1 .
\end{equation}
The sum determines $R$ uniquely, with at least two
positive coefficients. Here $J=p+q$, so
$(p,q)\propto(\gamma_1,\gamma_2)$ makes \eqref{eq:first-test}
tight. The weighted residual lengths are
$\min\{R,\sqrt{\alpha_j}\}$. The maximizing sphere in
the span of the axes with $\alpha_j\ge t$ gives the
corresponding face by \eqref{eq:states} restricted to
these axes. Thus isotropy occurs exactly for
\begin{equation}\label{eq:orth-test}
 t\le\min_j\alpha_j\iff
 \sum_j(1-\ell_j\sqrt{\min_i\alpha_i})^2\le1 .
\end{equation}
Otherwise the two largest weights give a protected edge,
and $D_\alpha=\mathcal S_\alpha$ by \eqref{eq:orthatlas}
and the exclusion in Sec.~\ref{sec:beyond}.

For $g=1$ combine the planar weights as $a=\alpha_1+\alpha_2$.
The opposite variation of the losses fixes $r,c>0$ by
\begin{equation}\label{eq:combined}
 r^2+c^2=1,\qquad a(1-r)^2=\alpha_3(1-c)^2=R^2 .
\end{equation}
Copy $\bm n_1=\bm n_2=r\bm a_1$ by \eqref{eq:copyparent}.
This saturates \eqref{eq:second-test} at $u=\alpha_1/a$.
Use \eqref{eq:segment} and \eqref{eq:segment-states} with
$\bm v=\bm a_1$ and $d_1=d_2=1-r$.
Lemma~\ref{lem:certificate} fixes the marginals. Each
$j3$ pair ($j=1,2$) is individually Pareto optimal by
the orthogonal pair bound, as is the triple.
The two pairs have the same unique rank-one
effects \eqref{eq:pairparent}. At fixed third sign, a
disagreeing effect must lie below two effects with
distinct ranges and hence vanish. This fixes the joint effects
before restoring the original labels.

For recovery, at a coordinate endpoint of either test,
equality $e_j=1-s$ forces $\bm n_j=s\bm a_j$.
Then $\Lambda\le s$ confines the other column to
$[-s,s]\bm a_j$. Testing $\bm a_j$ fixes that column
to $g\bm a_j$, leaving $s\ge g$ and
$e_{3-j}\ge\Delta>1-s$, so $j=i$.

For $pq>0$ equality in \eqref{eq:first-test} forces
$B_j=e_j\bm u_j$ for $j=1,2$. The sums and differences
of the columns are nonnegative multiples of
$p\bm u_1\pm q\bm u_2$ by \eqref{eq:planar-bound}.
Hence \eqref{eq:marginals} holds with $m=\chi\le s$
by comparison with \eqref{eq:pairaxes}.

For $0<u<1$ equality in \eqref{eq:second-test} forces
$\bm n_1=\bm n_2=s\bm v$ along $\sum_j\lambda_j\bm a_j$
and $Z\bm b=R|\bm b|\bm v$ with $s<1$ because $R|\bm b|>0$.
Norm saturation gives
$Z^{\mathsf T}\bm v=R\bm b/|\bm b|$. Both planar entries
of this top right singular direction are positive, so
$B_1\cdot B_2\ge0$ (otherwise changing one sign
raises the Gram quadratic form). Hence this is the
copied chart by \eqref{eq:cone} and \eqref{eq:copy-dot}
for $0<g<1$, or \eqref{eq:combined} at coincidence.
At $g=0$ the optimal planar columns in \eqref{eq:orth}
cannot coincide.
\end{proof}

At fixed $R$ only the left sides depend on $g$.
Thus \eqref{eq:first-test} is most restrictive at $g_-$,
\eqref{eq:second-test} at $g_+$, proving \eqref{eq:largest}.

\emph{Shared allocations.}
Use superscripts $(k),-,+$ for local sets. An allocation
$y$ is realized by every scalar optimum exactly when
\begin{equation}\label{eq:shared-slice}
 y\in\bigcup_{k:\,t_k=t_*}\mathcal S_\alpha^{(k)} .
\end{equation}
Every active compression has the unique local optimal
marginals (Lemma~\ref{lem:certificate}). Its maximizing
inputs thus work for every optimum, even with couplings.
The direct sum of local optima gives precisely this union
by \eqref{eq:direct-states}. An inactive block can have
$W_k=t_*$ in another optimum and add points to the slice.

\emph{Global comparison and measurement recovery.}
To include competitors that couple the blocks, test
$y\ge0$, $y\ne0$ in the full space. Put
$R=\sqrt{\alpha\cdot y}$ and $b_j=\sqrt{\alpha_j y_j}/R$.
Given joint effects $G$ with the coordinate readouts
\eqref{eq:parent-definition}, define
\[
 D_G(v)=\sum_jv_j\sqrt{\alpha_j}\,H_j,\quad
 P_{G,R}(v)=\det[RI-D_G(v)] .
\]
In any finite dimension $y\in\mathcal C_\alpha$ exactly
when there exist effects satisfying
\begin{align}
 &G_\nu\succeq0,\quad \sum_\nu G_\nu=I,\nonumber\\
 &D_G(v)\preceq RI\quad\text{for all real unit }v,\nonumber\\
 &P_{G,R}((\delta_j b_j)_j)=0\quad\text{for some }\delta_j=\pm1 .
 \label{eq:test}
\end{align}
By Euclidean duality the second line bounds the weighted
residual expectation vector by $R$ in length. For any
signs passing the third line, every state supported in
$\ker[RI-D_G((\delta_j b_j)_j)]$ has projection $R$ along
that unit direction. Its vector must be $R(\delta_j b_j)_j$,
so the state maximizes and gives $y$. Conversely any
realizing state supplies such signs, since zero expectation
of a positive operator forces support in its kernel.
This recovers all states and permits a pure witness.
In particular, every unit vector in the support of a
maximizing state gives the same signed residual means.

Use \eqref{eq:test} in \eqref{eq:pareto} with independent
variables for each potential dominator. For $D_\alpha$
require on the \emph{same} $G$ at $y$
\begin{equation}\label{eq:simultaneous}
 -\sqrt{X_j}I\preceq H_j\preceq\sqrt{X_j}I
 \quad(j=1,2,3)
\end{equation}
for some $X\in\operatorname{Min}\mathcal A$ from
Theorem~\ref{thm:individual-finite}. Pareto optimality
forces $N\in\mathfrak I_X$. Minimizing $R^2$ subject
only to the first two lines of \eqref{eq:test} gives
$t_*$. At $R=\sqrt{t_*}$, testing both signs of $v$
gives the scalar optimality condition
\begin{equation}\label{eq:joint-bound}
 \left\|\sum_jv_j H_j/\sqrt{Q_j}\right\|\le1
 \qquad (|v|=1).
\end{equation}

\emph{Coverage.} At this radius $y_j=Q_j b_j^2$ parametrizes $\Sigma_\alpha$
for nonnegative unit $b$. Pointwise attainment requires a
solution of \eqref{eq:test} for each $b$. Coverage by one
apparatus requires one $G$ for all $b$, allowing the signs
to vary. For scalar-optimal $G$ this is equivalent to
\begin{equation}\label{eq:pencil}
 P_{G,R}(v)=0\qquad (|v|=1).
\end{equation}
Indeed a relatively open patch suffices. On its positive
part, $b_j=\sqrt{y_j/Q_j}$ gives a spherical patch covered
by the eight closed zero sets of $P_{G,R}((\delta_j b_j)_j)$.
One contains an open subset, since finitely many closed
sets with empty interior cannot cover a patch. Along
each great circle through an interior point the restriction
is a trigonometric polynomial vanishing on an arc, hence
on the entire circle. Undo the reflection to obtain \eqref{eq:pencil}.
Conversely \eqref{eq:test} then gives a kernel state in
\emph{every signed direction}. To check \eqref{eq:pencil},
reduce modulo $v_3^2=1-v_1^2-v_2^2$. Both coefficients of
the linear remainder must vanish identically, by testing
both signs above the open disk.

For real algebraic data apply real quantifier
elimination~\cite{basu2017} as in Sec.~\ref{sec:beyond},
using real and imaginary parts and enumerating signs.
The restriction \eqref{eq:simultaneous} is semialgebraic
by Theorem~\ref{thm:individual-finite}. To recover witnesses
[Ref.~\cite{caiyu2026}, Appendix~B], keep their variables
free, e.g., $G$ outside the universal test for coverage.
Project onto one coordinate, choose an algebraic point
in a feasible interval or an isolated root, substitute
and repeat. Use coordinate readouts and a kernel state.
These finite procedures carry no efficiency guarantee.

\subsection{Complete triangles and their realizations}
\label{sec:fd-triangles}

\subsubsection{When the intercepts remain individually optimal}

For a qubit a complete triangle forces
$Q\in\operatorname{Min}\mathcal A$ (Corollary~\ref{cor:correspondence}).
When does this correspondence survive? Write
$L_-=\tau_{12}(g_-)$ and $U_-$ for the critical thresholds
\eqref{eq:upper}--\eqref{eq:interval} evaluated at $g_-$,
with $U_-=\infty$ for $c_0=1$. Local isotropy supplies the triangle.
Activity places it on the global supporting plane.

\begin{theorem}[Triangle correspondence]\label{thm:transfer}
Under \eqref{eq:targets} with fixed $\alpha_1,\alpha_2>0$,
the conditions
\begin{equation}\label{eq:transfer-condition}
 \boxed{L_-\le\alpha_3\le U_-,\qquad t_+\le t_-}
\end{equation}
or, equivalently, the closed interval
\begin{equation}\label{eq:finite-window}
 L_-\le\alpha_3\le U_{\rm f},\qquad
 L_-<U_{\rm f}\le U_-,\quad U_{\rm f}<\infty ,
\end{equation}
give the exact range of positive axial weights for which
\[
 \operatorname{Min}\mathcal C_\alpha=\Sigma_\alpha
 \quad\text{and}\quad Q\in\operatorname{Min}\mathcal A .
\]
Each of the following alone is equivalent to
\eqref{eq:transfer-condition}. (i) $Q\in\operatorname{Min}\mathcal A$.
(ii) Some active block is isotropic. (iii) Every scalar
optimum covers $\Sigma_\alpha$ with fixed parent and
readouts. (iv) Some individually Pareto-optimal measurement
covers $\Sigma_\alpha$. Throughout \eqref{eq:finite-window},
\begin{equation}\label{eq:identification}
 \boxed{\operatorname{Min}\mathcal C_\alpha=\mathcal S_\alpha
 =\Sigma_\alpha,\quad \mathfrak L_\alpha\subseteq\mathfrak I_Q .}
\end{equation}
The inclusion is strict exactly when $g_-<g_+$. The upper
threshold obeys
\begin{equation}\label{eq:upper-survives}
 U_{\rm f}=U_-\iff g_+\le\max\{g_-,1-\Delta_*\zeta\}.
\end{equation}
\end{theorem}
\begin{proof}
\emph{Local isotropy.}
For $g_->0$ use Theorem~\ref{thm:axis}. At $g_-=0$,
as $\alpha_3$ increases to $\alpha_h$, the sum in
\eqref{eq:orth-test} falls through one at $L_-$ by
\eqref{eq:pair-balance}. Above $\alpha_h$ it is
$(1-\zeta)^2+(1-\sqrt{\alpha_h/\alpha_3})^2$.
This gives $c_0=\sqrt{\zeta(2-\zeta)}$ and
$U_-=\alpha_h/(1-c_0)^2$, infinite at $\zeta=1$.

\emph{Activity and coverage.}
If $Q\in\operatorname{Min}\mathcal A$, the critical
scalar optimum $N_*^-$ satisfies
\[
 Q^{\rm ind}(N_*^-)\le(t_-/t_*)Q\le Q .
\]
The left side belongs to $\mathcal A$ by \eqref{eq:upward}.
Equality throughout forces activity and, by the trace
argument of Theorem~\ref{thm:axis}, isotropy. This proves
\eqref{eq:transfer-condition}. Conversely these conditions
make the critical block active and isotropic by \eqref{eq:largest}.

On any active isotropic block the local optimum
has Pareto vector $Q$ by Corollary~\ref{cor:correspondence}
or \eqref{eq:orthatlas}. Every global scalar optimum
satisfies $Q^{\rm ind}\le Q$ by \eqref{eq:fixed-device-bounds}.
Compression to that block forces equality and excludes
all individual dominators. The same block supplies
the inputs \eqref{eq:states} for every scalar optimum.
Without an active isotropic block, the finite union of
segments in \eqref{eq:shared-slice} cannot fill the
triangle. Finally, an individually Pareto-optimal
apparatus covering the triangle must be scalar optimal
and its vertices force $Q^{\rm ind}=Q$, proving (i).
This proves the equivalences and
\eqref{eq:identification} by radial dominance \eqref{eq:radial}.

At equal overlaps Corollary~\ref{cor:rigidity} fixes all
marginals even for repeated blocks. Joint effects can
still vary in F.
If $g_+>g_-$ instead, lift $Q$ using the critical $s,p,q$
as in Theorem~\ref{thm:individual-finite}. On a larger-overlap
block some planar index $j$ with $p_j<1$ gives strict slack by
\eqref{eq:ordering}. Replace report $j$ there by $+1$
with small probability $\epsilon>0$. The individual bounds
persist but the loss at its axial pole rises to
$t_*+\alpha_j\epsilon^2$, violating \eqref{eq:joint-bound}.

\emph{The axial interval.}
On the local interval let $R=\sqrt{t_-}$. It increases
continuously and strictly with $\alpha_3$ by
\eqref{eq:balance} or \eqref{eq:orth}. Only
\eqref{eq:second-test} at $g_+$
can prevent activity. For $R_1<R_2$ put $\lambda=R_1/R_2$.
Take $p,q$ tight in \eqref{eq:first-test} at $R_2$ on
the critical block [Eq.~\eqref{eq:three-balance} or
\eqref{eq:orth}]. Testing them at $R_1$ gives
\[
 s_{R_1}\ge(1-\lambda)J+\lambda s_{R_2},\qquad J\ge1 ,
\]
with the respective axial weights. Thus at $R_1$ the
right side of \eqref{eq:second-test} is at least the same
combination of $J$ and its value at $R_2$. The left side
is at most one. Passing at $R_2$ implies passing at $R_1$.

At $L_-$ we have $s_R=1$ and uniform slack in
\eqref{eq:second-test}. If $U_-=\infty$,
$s_R\to0$ and $R\ell_1=R\ell_2\to1$, so $u=1/2$ eventually
fails at $g_+>0$. Continuity proves \eqref{eq:finite-window}.
Bisect for the last passing weight, doubling first to
bracket it if necessary.

At finite $U_-$ with $\zeta\ge\zeta_c$ (evaluated at $g_-$)
the critical point is on the F/T transition. For $pq>0$
take $(u,1-u)\propto(p/\ell_1,q/\ell_2)$. The residual
combination then points along the copied column $s\bm v$,
saturating \eqref{eq:second-test}. Any larger overlap fails.
At either transition endpoint, or for $\zeta<\zeta_c$,
the point lies on the $i3$ seam at $s=1-\Delta_*\zeta$.
Here $R\ell_i=1-s$. For $i=1$, differentiating
\eqref{eq:second-test} in $1-u$ at equality at $u=1$
requires $g_+-1\le s-1$. Conversely for $g_-\le g\le s$
the seam \eqref{eq:side-seam} gives orthogonal residuals of
lengths $1-s,\sqrt{1-g^2},1-\sqrt{1-s^2}$ within the bounds.
Exchange labels for $i=2$. Since $1-\Delta_*\zeta_c=g_-$,
this proves \eqref{eq:upper-survives}, also valid at
$U_-=\infty$ where the right side fails.
\end{proof}

\emph{From an individual point to a triangle.}
Take $X$ in \eqref{eq:eligible} at $g_->0$, or any positive
point of \eqref{eq:orthatlas} at zero. Corollary~\ref{cor:correspondence}
or \eqref{eq:orth} gives critical isotropy at unit loss for
the reciprocal weights. Since $Q=\max\{1,t_+\}X$,
\begin{equation}\label{eq:transfer-ray}
 \alpha_j=1/X_j,\qquad
 \boxed{Q=X\iff t(g_+,1/X)\le1 .}
\end{equation}
The passing points, their positive weight rays and the
triangles of Theorem~\ref{thm:transfer} correspond
bijectively. The intercepts recover $X$ and the ray.
For the direct sum \eqref{eq:sum} and every other scalar
optimum it suffices to vary the critical input.

\emph{How large an overlap is allowed?}
At $R=1$ only \eqref{eq:second-test} can fail as $g$
increases. Put $s=\sqrt{1-(1-\sqrt{X_3})^2}$ and
$\eta(u)=u^2X_1+(1-u)^2X_2$. Squaring the test for
$0<u<1$ (the ends are independent of $g$) gives
$g_+\le g_{\max}(X)$, where
\begin{equation}\label{eq:overlap-limit}
 g_{\max}(X)=\min\left\{1,1+\inf_{0<u<1}
 \frac{(s+\sqrt{\eta(u)})^2-1}{2u(1-u)}\right\}.
\end{equation}
Equivalently, check $d\le0$ or $d^2\le4s^2\eta(u)$ on
$[0,1]$ for $d=1-2(1-g_+)u(1-u)-s^2-\eta(u)$.
At $g=1$ the test is $1\le s+\sqrt{\eta(u)}$.
Minimizing $\eta$ gives the criterion for arbitrary additions,
\begin{equation}\label{eq:all-overlaps}
 g_{\max}(X)=1\iff
 (1-s)^2\left(\frac1{X_1}+\frac1{X_2}\right)\le1 .
\end{equation}

For $pq>0$, $\chi<s<1$ both planar columns in
\eqref{eq:marginals} are shorter than $s$, giving uniform
slack in \eqref{eq:second-test} at $g_-$ and hence
$g_{\max}>g_-$. On the open $12$ seam $s=g_{\max}=1$.
The endpoint arguments in Theorem~\ref{thm:transfer} give
$g_{\max}=s$ on an eligible $i3$ seam and $g_{\max}=g_-$
on the transition assigned to T, including its endpoints.
At zero critical overlap T is absent. Positivity excludes
the sharp endpoints.

\subsubsection{Changing the plane or its attainable part}

Can the triangle survive when $Q$ leaves the individual
boundary? In the notation
\[
 \mathsf A(g)=(\sigma_x,g\sigma_x+\sqrt{1-g^2}\,\sigma_y,\sigma_z)
\]
we first show how an inactive $\mathsf A(1)$ can
redistribute the loss allowed by a critical block.

\begin{figure*}[!t]
\capstart
\centering
\includegraphics[width=\textwidth]{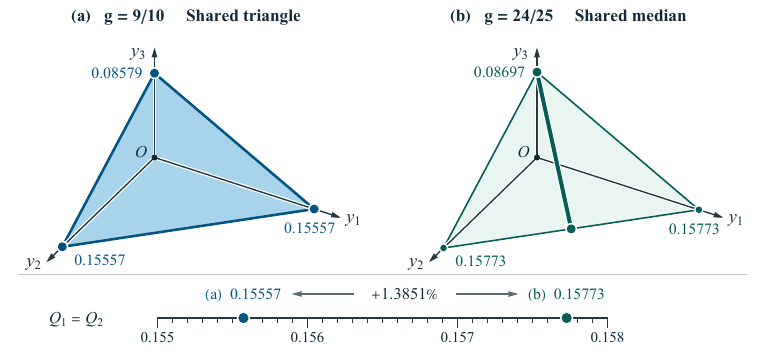}
\caption{\label{fig:noncritical}Changing only the second block of
$\mathsf A(4/5)\oplus\mathsf A(g)$ at weights reciprocal to the F point
$p=q=s=c=1/\sqrt2$ on the first block.
Both shaded triangles are complete Pareto boundaries.
The views have identical origins, scales and projections in the
original squared errors $y_j$. Numbers at the vertices give the
intercepts. (a) Every scalar optimum covers the blue triangle.
(b) One fixed apparatus covers the pale triangle. Only the
green median is shared by all scalar optima. The median and
the two sides meeting the axial vertex form $D_\alpha$.
The enlarged scale below compares the planar intercepts.
All three intercepts increase by about $1.3851\%$.}
\end{figure*}

\emph{Adding coincident planar targets.}
Suppose $g_+=1$ and $0<\alpha_3\le L_-$. The critical
pair requires $L_-$. Lift its balanced measurement to
every block as in Theorem~\ref{thm:individual-finite}
at $s=1$ and append fair third signs. At larger overlaps
both planar errors strictly decrease by \eqref{eq:ordering}
and the residuals stay orthogonal, vanishing at coincidence.
Thus $t_*=L_-$. Below $L_-$ only critical blocks are active,
giving the shared edge by \eqref{eq:shared-slice}. At $L_-$
apply Theorem~\ref{thm:transfer}.

Put $e_j=\sqrt{L_-/\alpha_j}=h_j-p_j<1$ for $j=1,2$
at the critical balance and $a=\sqrt{L_-/\alpha_3}$.
The axial vertex requires $a\le2$ since $y_3\le4$ for any
binary readout. For $a>1$ any attainable axial vertex
is outside $D_\alpha$. Every individual Pareto
coordinate is at most one since a fair sign would
improve a larger error.

Let $1<a\le2$. On a coincident block take adjusted targets
$(\sigma_x,\sigma_x,\sigma_z)$ and prescribe
\[
 y=(e_1^2 b_1^2,e_2^2 b_2^2,a^2 r^2),\quad
 b_1^2+b_2^2+r^2=1,\quad b_1,b_2,r\ge0 .
\]
If $r=1$ measure $\sigma_x$, copy its sign and report
an independent third sign of mean $1-a$. The positive
axial pole attains $y$ at maximum loss $L_-$. Otherwise solve
\begin{equation}\label{eq:tilt}
 r(1-z^2)=az(1-r^2),\quad h=ar-z,\quad k^2=\frac{1-r^2}{1-z^2}.
\end{equation}
On $[\max(0,ar-1),r]$ the difference of the two sides
decreases from $r$ or $a(1+r^2-ar)\ge0$ to a nonpositive
value. Thus $0\le h\le1$ and $k^2z=r/a$ gives $k^2\ge1/a$
(also at $r=0$). Measure $\sigma_x$. For $j=1,2$ keep
its sign with probability $1-e_j b_j/\sqrt{1-z^2}$, valid
since $z\le r$, and otherwise toss a fair coin. Report
an independent third sign of mean $-h$. At Bloch vector
$(u,v,w)$ the loss divided by $L_-$ is
\[
 k^2u^2+(w+h)^2/a^2\le1-(k^2-a^{-2})(w-z)^2
\]
by \eqref{eq:tilt}. The inputs $(\pm\sqrt{1-z^2},0,z)$
give $y$ at equality. Restore signs by \eqref{eq:sum}
and keep the other blocks unchanged. Thus for
$1<a\le2$ the triangle is the entire global boundary by
\eqref{eq:radial}, although the readouts may depend on $y$.

\begin{corollary}[Moving the plane or filling its triangle]\label{cor:compare}
Two triples satisfying \eqref{eq:targets} with the same
individual Pareto boundary have $\mathcal A=\widetilde{\mathcal A}$.
In particular compare, at the same positive weights,
\[
 \mathsf A(g)\quad\text{and}\quad
 \mathsf A(g)\oplus\mathsf A(1),\qquad 0<g<1 ,
\]
using tildes for the extension. For any fixed planar
weights, $L<U_{\rm f}<U$ and the following hold.

(i) For $U_{\rm f}<\alpha_3\le U$, the qubit boundary
is $\Sigma_\alpha$ and $t_*<\widetilde t_*$.

(ii) For $L/4\le\alpha_3<L$, $t_*=\widetilde t_*=L$.
The qubit slice is the $12$ edge. In the extension
$\widetilde{\mathcal S}_\alpha=\Sigma_\alpha$ is the
full Pareto boundary.

(iii) For $L\le\alpha_3\le U_{\rm f}$ both boundaries
are the same complete triangle.

In general, if either triple satisfies
\eqref{eq:transfer-condition}, equality of common-state
Pareto boundaries is equivalent to equality of minima.
\end{corollary}
\begin{proof}
Equation~\eqref{eq:upward} gives equality of regions
irrespective of dimensions or individual realizations.
Equal boundaries imply equal minima by \eqref{eq:slice}.
If the first triple satisfies \eqref{eq:transfer-condition},
its $Q$ is individually Pareto optimal for both. By
\eqref{eq:fixed-device-bounds} a scalar optimum of the
second has individual errors at most $(\widetilde t_*/t_*)Q$,
so $\widetilde t_*\ge t_*$. Equality gives the same $Q$
and hence the same triangle by Theorem~\ref{thm:transfer}.
Thus (ii) requires failure of correspondence in both systems.

In the extension $g_-=g$, $g_+=1$. The critical block
is unchanged. Equations~\eqref{eq:finite-window} and
\eqref{eq:upper-survives} give $L<U_{\rm f}<U$ since
$\Delta_*\zeta>0$. Throughout $[L,U]$ the qubit is
isotropic (Theorem~\ref{thm:axis}). Hence in (i) the
failure of \eqref{eq:transfer-condition} forces $t_+>t_-$.
The copied readout \eqref{eq:combined} gives the shared
segment $y_1=y_2$ on the higher plane by
\eqref{eq:shared-slice}. Every point attainable in the
extension has a strictly smaller radial projection
attainable on the qubit triangle.

In (ii) Corollary~\ref{cor:base} gives the qubit edge.
In the extension the readouts for $1<a\le2$, including
$r=1$, fill the triangle at unchanged loss. Only the
edge is shared. In (iii) the critical inputs \eqref{eq:states}
cover the triangle for every scalar optimum of either
system by Theorem~\ref{thm:transfer}.
\end{proof}

\emph{Two complete triangles.}
For $\mathsf A(4/5)\oplus\mathsf A(g)$ take weights reciprocal
to the F point $p=q=s=c=1/\sqrt2$ on the first block.
Increasing $g$ from $9/10$ to $24/25$ raises $t_*$ from
one to about $1.01385094$ (Fig.~\ref{fig:noncritical}).
In (a) every scalar optimum covers the triangle.
In (b) the second block sets the higher loss and supplies
only the median. Adjusting the first block lets one
apparatus cover the larger triangle. No scalar optimum
retains the chosen F point. Other individual optima give
exactly the median and the two sides through the axial
vertex (Appendix~\ref{app:noncritical}).

\emph{One plane, two slices.}
At the different weights $(1,1,L/2)$ of
Fig.~\ref{fig:segments}(b), adding $\mathsf A(24/25)$
to $\mathsf A(4/5)$ preserves both $t_*=L$ and $Q$.
The extra block is inactive, but its weighted residuals
can be adjusted to give $M=LI$ at the allowed loss.
One fixed apparatus fills the triangle while only the
$12$ edge is shared (Appendix~\ref{app:filled-edge}).

\subsubsection{Three levels of coverage}

\begin{corollary}[Coincident planar targets]\label{cor:coincident}
For $g_+=1$, arbitrary $\alpha_1,\alpha_2>0$ and
$0<\alpha_3\le L_-$ we have $t_*=L_-$ and
\begin{equation}\label{eq:coincident-window}
 \boxed{\operatorname{Min}\mathcal C_\alpha=\Sigma_\alpha
 \iff L_-/4\le\alpha_3\le L_- .}
\end{equation}
At $L_-$ every scalar optimum covers the triangle.
Below $L_-$ only the $12$ edge is shared. At $L_-/4$
in dimension four no fixed apparatus covers the triangle.
\end{corollary}
\begin{proof}
The construction around \eqref{eq:tilt}, including $r=1$,
and the bound $y_3\le4$ leave only the obstruction to
fixed coverage to prove. Set $a=2$ and label the critical
block 1. Choose the global sign of target 2 for a nonnegative
planar inner product there. On block 2 let $A_2=\eta A_1$
with $\eta=\pm1$. Use $A_3=\sigma_z$ on both blocks.
Every scalar optimum compresses on block 1 to the
balanced pair with $N_3=0$. Its planar residuals square
to $e_i^2 I$ for $i=1,2$. Thus \eqref{eq:fixed-device-bounds}
and \eqref{eq:rigidity} exclude planar marginal couplings.

Suppose one fixed apparatus covers the triangle, allowing
couplings in $N_3$.
By \eqref{eq:pencil} both signed extrema of $H_3$, of
magnitude two, are attained. Thus there are unit vectors
$\psi_\pm$ with $A_3\psi_\pm=\pm\psi_\pm$ and
$N_3\psi_\pm=\mp\psi_\pm$, by the contraction bounds.
Each joint effect annihilates one of them by positivity
and the deterministic third sign. In particular
$\langle\psi_+|N_i|\psi_-\rangle=0$ for $i=1,2$.
Write $\psi_\pm=u_\pm|\pm\rangle_1+v_\pm|\pm\rangle_2$
in the axial bases. Projecting $N_3\psi_\pm=\mp\psi_\pm$
on block 1 gives $|u_\pm|\le|v_\pm|$ by contractivity.
Hence the upper off-diagonal entries of the two planar
marginals on block 2 are those on block 1 multiplied by
the same $\lambda=-\bar u_+u_-/(\bar v_+v_-)$, $|\lambda|\le1$.

In the critical frame \eqref{eq:pairaxes} set
\[
 C=\begin{pmatrix}p&\chi p\\ \chi q&q\end{pmatrix},
 \qquad E=\operatorname{diag}(e_1,e_2).
\]
Here $C$ and $C+E$ have the planar marginal and target
columns, respectively. For $b=(b_1,b_2)^{\mathsf T}>0$,
the upper off-diagonal entry of $b_1A_1+\eta b_2A_2$ on
block 2 has modulus $b_1+b_2$. The corresponding marginal
entry has modulus at most $|C(b_1,\eta b_2)^{\mathsf T}|
\le|Cb|$ by the common multiplier and nonnegativity of
$C$. Apply \eqref{eq:joint-bound} in the direction
$(e_1 b_1,\eta e_2 b_2,0)$ to bound the residual norm
by $|Eb|$. Thus
\[
 b_1+b_2\le |Cb|+|Eb| .
\]
If $\chi=0$, $C,E$ are positive diagonal with $C+E=I$,
so each Euclidean norm on the right is strictly below
its $\ell^1$ norm, a contradiction. Otherwise
$\det[Cb\ Eb]$ changes sign between the coordinate axes.
Choose $b>0$ making $Cb$ parallel to $Eb$. Then
$|Cb|+|Eb|=|(C+E)b|<b_1+b_2$ by nonparallelism of
the critical targets, again a contradiction.
\end{proof}

The distinction persists when the targets are held
fixed and only the weights vary. Consider
\begin{equation}\label{eq:example}
 (A_1,A_2,A_3)=\mathsf A(0)\oplus\mathsf A(1).
\end{equation}
At $\alpha=(1,1,L_-/4)$ coverage is only pointwise.
Now take $\alpha=(1,1,\beta)$ with
\[
 \frac{2-\sqrt2}{3}\le r<1-\frac1{\sqrt2},\quad
 c=\sqrt{1-r^2},\quad \beta=\frac{2(1-r)^2}{(1-c)^2}.
\]
By \eqref{eq:combined} the second block requires
$t=2(1-r)^2>1$. Keep its optimal copy. On the first,
$(0,0,\sigma_z)$ has loss one, leaving just the shared
median. Instead set $a=1-\sqrt t$ and use
$(a\sigma_x,a\sigma_y,c\sigma_z)$. The lower bound on
$r$ gives $2a^2\le r^2$, so \eqref{eq:orthparent} is
positive even with $a<0$. Its weighted residuals are
orthogonal of length $\sqrt t$. This fixed apparatus
covers the whole triangle. Finally, at equal weights
the orthogonal block is isotropic and active since
$(1-1/\sqrt3)^2>2(1-1/\sqrt2)^2$ by
\eqref{eq:orth} and \eqref{eq:combined}. Every scalar
optimum then covers it. Appendix~\ref{app:coverage}
compares the individual realizations at explicit weights.

\subsection{Shared segments and the full Pareto boundary}
\label{sec:fd-segments}

If the whole qubit slice survives, can the boundary
above it still change?

\subsubsection{How much of the segment survives?}

\begin{theorem}[Shared segment]\label{thm:preserve}
Suppose \eqref{eq:transfer-condition} fails. The shared
allocations \eqref{eq:shared-slice} form a segment.

(i) If $t_-=t_+$, all blocks are active. The scalar-optimal
marginals are uniquely the direct sum of local optima and
\begin{equation}\label{eq:slice-transfer}
 \mathcal S_\alpha=\mathcal S_\alpha^-
 \subsetneq\operatorname{Min}\mathcal C_\alpha .
\end{equation}
Strictly positive higher-loss Pareto points approach
every point of this segment.

(ii) If $t_-\ne t_+$, only the blocks at the extreme
of larger loss are active. They supply the $12$ edge
for $t_->t_+$ and a non-edge segment for $t_-<t_+$.
The slice contains a relatively open patch of the
triangle. For $t_->t_+$ such a patch lies in $D_\alpha$.

In either case some individually Pareto-optimal measurement
realizes exactly the shared segment. A fixed apparatus
covers the full boundary if and only if it covers
$\Sigma_\alpha$.
\end{theorem}
\begin{proof}
No active block is isotropic by Theorem~\ref{thm:transfer}.
Equal overlaps give identical local segments. At any
overlaps, activity is equivalent to equality in a planar
test at $R=\sqrt{t_*}$ by Lemma~\ref{lem:two-tests}.

\emph{Which blocks are active?}
Equality at an endpoint of either test is independent
of $g$, so all blocks are active. It gives $s_R+R\ell_i=1$,
hence the balanced $i3$ pair on every block. By \eqref{eq:tie} this occurs
precisely when
\begin{equation}\label{eq:protected-global}
 g_+\le s_{i3},\qquad \alpha_h(1-g_-^2)<\tau_{i3},
\end{equation}
where $g_-\le s_{i3}$ and the strict inequality imply
$\alpha_i>\alpha_h$. Equality in the second bound
would give critical isotropy. As in
Corollary~\ref{cor:side}, report sign $i$ or its reverse
for $h$ with probabilities $(1\pm g_k/s_{i3})/2$ in
adjusted labels. For $g_k<s_{i3}$ this gives the F seam,
including the orthogonal limit. At $g_k=s_{i3}$ the
transition endpoint forces copying.

Interior equality in \eqref{eq:first-test} requires
$g=g_-$ by strict monotonicity. The two orthogonal
planar residuals saturate their bounds. For $R\ell_3\le1$
the axial residual would saturate too, giving isotropy.
Hence $R\ell_3>1$ and the block supplies the $12$ edge.
Interior equality in \eqref{eq:second-test} requires
$g=g_+$ and $s_R<1$. It gives the copied segment
\eqref{eq:segment}, with $d_1=d_2=1-r$ from
\eqref{eq:combined} at coincidence. Thus the two interior
cases are mutually exclusive. In particular equal
extreme losses imply activity of every block, and an
unequal pair of losses selects just the larger extreme.
This classifies the shared segment by \eqref{eq:shared-slice}.

\emph{All blocks active.}
Compression fixes the diagonal blocks of the optimal
marginals. For a protected pair $ab$ the local
residuals square to $Q_a I,Q_b I$.
Equations~\eqref{eq:fixed-device-bounds} and \eqref{eq:rigidity}
therefore exclude their off-diagonal blocks. Choose local
bases in the original labels with
$-H_a/\sqrt{Q_a}=\sigma_x$, $-H_b/\sqrt{Q_b}=\sigma_y$
on each block. For signs $\nu_a,\nu_b$ the pair effect
has support in the $+1$ eigenspace of $(\nu_a p\sigma_x+\nu_b q\sigma_y)\otimes I$
by \eqref{eq:pairparent} with common balanced $p,q$.
Positivity forces it to annihilate the orthogonal line
on every block. Each refinement is therefore a multiple
of this equatorial projector with an operator coefficient
on the block index. The omitted marginal has no
$\sigma_z$ term. Every equatorial pure state
tensored with any multiplicity state already gives $t_*$
from the pair. The omitted residual must have zero mean
there. Testing both poles of $\sigma_x$ and $\sigma_y$ forces
its $I,\sigma_x,\sigma_y$ coefficients to vanish. Its
$\sigma_z$ term comes entirely from the block-diagonal
target, excluding marginal couplings.

For an interior copy all overlaps coincide. Disagreeing
adjusted signs have zero effect on each compression by
Theorem~\ref{thm:atlas}. Positivity excludes couplings
between groups with opposite copying conventions.
Within each group $N_1=N_2$ in adjusted labels. Both
$H_3$ and $H_{\parallel}=\sum_{j=1}^2\alpha_j d_j H_j$
in those labels reduce every block by \eqref{eq:rigidity}.
Their compressions square to $Q_3 I$ and $t_*^2 I$,
respectively, by \eqref{eq:copy}. The norm bounds follow
from \eqref{eq:joint-bound} and $\sum_{j=1}^2\alpha_jd_j^2=t_*$.
Since $d_j>0$, the common marginal reduces every block.
Equation~\eqref{eq:direct-states} now gives the segment.

Adjoin local optima to the critical perturbations of
Theorem~\ref{thm:beyond}, using its interior projection
$\bm P=0$ at $g_-=0$. Equation~\eqref{eq:direct-max}
preserves their losses. No point of the unchanged slice
lies weakly below a perturbed allocation. Applying
\eqref{eq:box-gap} on the full space proves accumulation
even against coupled competitors.

For $X=Q^{\rm ind}(N_*^-)$ only the omitted error
$1-g_k^2$ on a protected $i3$ edge can vary across blocks.
It is largest at $g_-$, giving
$\mathfrak L_\alpha\subseteq\mathfrak I_X$ by \eqref{eq:block-norm}.
Equal overlaps give equality by
Corollary~\ref{cor:rigidity}. Otherwise reduce the
omitted column on one larger-overlap block from
$g_k\bm a_i$ to $(g_k-\epsilon)\bm a_i$. For small
$\epsilon>0$ this stays in the pair fiber and below
$1-g_-^2$ in squared error, but the pole $\bm a_i$ now
incurs loss above $t_*$. Hence inclusion is strict.

\emph{An inactive block.}
For $t_-\ne t_+$ mix a local optimum on an inactive
block with $I/8$ for each joint effect. Fair signs
give loss at least $\max_j\alpha_j>t_*$ since
$t_*=L_-<\alpha_h$ on the edge and $t_*<\alpha_3$
on the active copy. Thus some mixture has loss $t_*$
and positive definite effects. Small column changes
$\delta\bm n_j$ are feasible by adding
$\sum_j\nu_j\delta\bm n_j\cdot\bm\sigma/8$ to effect $\nu$.

For a maximizing input put $\bm b=Z^{\mathsf T}\bm r/\sqrt{t_*}$.
Replace $Z$ by $ZO$ for a small rotation $O$, taking
$\bm n_j=\bm a_j-\ell_j(ZO)_j$. This preserves $M$ and
the input gives $y_j=Q_j[(O^{\mathsf T}\bm b)_j]^2$.
Every nearby allocation on $\Sigma_\alpha$ gives such
a unit vector by taking square roots with the original
signs (either at zero). Adjoin local optima elsewhere.

\emph{Individual realizations when $t_->t_+$.}
Use the balanced planar pair on each block (the exact
pair at coincidence) and a fair third sign. Only critical
blocks maximize, giving just the edge and the individual
point $(Q_1,Q_2,1)$. To obtain a patch in $D_\alpha$
start the interpolation from this pair on one inactive
block. Since $\alpha_3<t_*$, the planar loss reaches
$t_*$ in the interior. Add a small positive axial
coefficient, leaving the axial loss below $t_*$.
Small rotations of $Z$ preserve
the maximum and keep the third individual error below one.
The planar bounds follow from \eqref{eq:fixed-device-bounds},
so the same critical point still fixes the individual errors.

\emph{Individual realizations when $t_-<t_+$.}
Let $X^+$ be the individual vector of the active optimum.
Keep its $s,c$ on every block, so
$(1-c)^2=Q_3$. For $j=1,2$ put $b_j=\sqrt{Q_j-X_j^+}>0$
by \eqref{eq:copy-gaps} or \eqref{eq:combined}.
On each inactive block $g_-\le g<g_+$ intersect the
fixed-$s$ individual curve with the line
\[
 X_j=X_j^++\lambda b_j^2,\qquad j=1,2 .
\]
To find the intersection minimize the larger of the two
ratios $(X_j-X_j^+)/b_j^2$ on the curve. The minimum
$\lambda$ is positive. Otherwise lifting the same $p,q$
to $g_+$ would dominate $X^+$ by \eqref{eq:ordering},
since at least one $p_j<1$. Also $\lambda<1$. Indeed
the local scalar optimum has loss below $t_*<\alpha_3$,
hence smaller planar scale and both $X_j<Q_j$.
Increasing its scale to $s$ at fixed $p,q$ cannot raise
either error by \eqref{eq:surface} and \eqref{eq:correlation}.
At fixed $s$ the two ratios vary strictly in opposite
directions with $p$ (Theorem~\ref{thm:atlas} and its
orthogonal limit). Each has minimum at most zero since
$(1-s)^2\le X_j^+$. Thus they coincide at the minimizer,
found by bisection. By \eqref{eq:ordering} $\lambda$ is
largest at $g_-$. The global individual vector is therefore
that of a critical block and is Pareto optimal.

Let $Z_H$ consist of the first two columns of $Z$.
Since $X_j<Q_j$, the planar maximum is below $t_*$
exactly when $\det(t_*I_2-Z_H^{\mathsf T}Z_H)>0$, or
\[
 |B_1\cdot B_2|<(1-\lambda)b_1b_2 .
\]
This holds for orthogonal residuals. In T resolve the
targets along and transverse to the copy as
$(u_1,v_1),(u_2,-v_2)$ with $v_j\ge0$ and $u_j\ge g\ge s$.
Use superscript $+$ for the active copy, including
$u_j^+=1$, $v_j^+=0$ at coincidence. Then
$2s(u_j^+-u_j)=\lambda b_j^2$, so
$v_j^2-(v_j^+)^2=(u_j^++u_j)(u_j^+-u_j)>\lambda b_j^2$.
Applying Cauchy--Schwarz to $(v_j^+,\sqrt\lambda b_j)$
gives $v_1v_2>v_1^+v_2^++\lambda b_1b_2$. The longitudinal
product can only decrease. Thus by \eqref{eq:copy-dot}
\[
 0\le B_1\cdot B_2=(u_1-s)(u_2-s)-v_1v_2
 < B_1^+\cdot B_2^+-\lambda b_1b_2 ,
\]
where $B_1^+\cdot B_2^+=b_1b_2$ by the vanishing
determinant for the active Gram matrix and positivity
of its off-diagonal entry.
Only the axial poles maximize off the active blocks.
With \eqref{eq:blockparent} or its endpoint versions,
\eqref{eq:direct-states} gives exactly the shared segment.

Finally, a fixed apparatus covers only one loss level.
In (i) it therefore misses part of the boundary. In (ii)
covering the boundary would cover the patch, hence all
of $\Sigma_\alpha$ by \eqref{eq:pencil}. The converse follows
from \eqref{eq:radial}.
\end{proof}

The shared-edge conclusion at $t_->t_+$ requires
failure of \eqref{eq:transfer-condition}. With individual
correspondence the same inequality gives a shared
triangle [Fig.~\ref{fig:noncritical}(a)].

\emph{What can be recovered from the segment?}
Outside \eqref{eq:transfer-condition} the bijection of
Corollary~\ref{cor:nonedge} (Fig.~\ref{fig:segment-correspondence})
survives in full exactly for $0<g_-=g_+<1$. Indeed
unequal overlaps give either an edge or a slice with
a two-dimensional patch. At equal overlaps, for the
strict interior of T and $\alpha_3>\max\{U,V_i\}$ use
\eqref{eq:segment-from-X}--\eqref{eq:segment} and
\eqref{eq:segment-inverse}--\eqref{eq:copy-ray}, embedding
\eqref{eq:segment-states} in any block. At $g_-=0$ T is
absent on the critical block. An edge leaves the omitted
weight undetermined.

For $t_-<t_+$ and $g_+<1$ the same maps at $g_+$ relate
the ray to the shared segment alone. Its endpoints even
fix $g_+$, since $\bm v$ lies between the targets and
\[
 g_+=\cos[\arccos(s+d_1)+\arccos(s+d_2)] .
\]
For $t_-<t_+$ and $g_+=1$, only the sum of planar weights
enters \eqref{eq:combined}, so the shared segment cannot
determine the split. In particular, adding $\mathsf A(1)$
to an interior bisector copy at equal planar weights
raises the loss and rescales the shared median. Indeed
the left side of the tight test \eqref{eq:second-test}
at $u=1/2$ increases strictly with overlap.

For $t_-<t_+$ the active vector $X^+$ is itself
unattainable globally. Indeed $X_j^+=c^2-2sd_j<1$
for $j=1,2$, so a critical Pareto point weakly below
it has positive scale. Lifting by \eqref{eq:ordering}
would strictly improve at least one planar error on
the active block, a contradiction.

At equal overlaps we also have
\begin{equation}\label{eq:all-critical-D}
 D_\alpha=D_\alpha^-\cap\operatorname{Min}\mathcal C_\alpha .
\end{equation}
Indeed Corollary~\ref{cor:rigidity} reduces each individual
optimum to its local copies. Equation~\eqref{eq:direct-states}
gives a local witness, and any local dominator extends
by direct sum. Conversely copy the local witness in each
block frame, allowing reflections and restoring signs.
Thus for a protected edge $D_\alpha=\mathcal S_\alpha$.
For a non-edge segment only planar endpoints can contribute
above the plane.

\emph{Does the whole boundary transfer?}
A measurement on a critical block extends with unchanged
loss exactly when its loss is at least $t_*$, by adjoining
local optima in \eqref{eq:direct-max}. Thus
\begin{equation}\label{eq:boundary-transfer}
 \begin{aligned}
 &\operatorname{Min}\mathcal C_\alpha
     =\operatorname{Min}\mathcal C_\alpha^-\\
 &\quad\Longleftrightarrow\quad
 t_*=t_-\ \text{ and }\
 \mathcal C_\alpha\subseteq\mathcal C_\alpha^-+\mathbb R_+^3 .
 \end{aligned}
\end{equation}
Equal boundaries require equal minima. Then
$\mathcal C_\alpha^-\subseteq\mathcal C_\alpha$ and each
compact region generates the same upper set as its
minima. To test the reverse inclusion of upper sets,
require for each $y$ passing \eqref{eq:test} some $z\le y$
passing \eqref{eq:qubit-test} on the critical block.
At equal minima, restricting this test to the plane
decides equality of slices. If some $y$ violates the
inclusion, minimizing $\alpha\cdot x$ over attainable
$x\le y$ gives a new global Pareto point.

\subsubsection{Coupling identical copies}

Can the boundary still change if the entire slice agrees
for \emph{every} choice of positive weights? Fix sharp
qubit targets $A_j^{(2)}$ satisfying \eqref{eq:targets}
and take $A_j^{[r]}=A_j^{(2)}\otimes I_r$. At given
weights let $m_{[r]}$ be the least attainable $y_3$ at
$y_1=y_2=0$ when it exists.

\begin{theorem}[Separation by a second copy]\label{thm:copies}
For every multiplicity $r\ge1$ and every $\alpha\in(0,\infty)^3$,
\begin{equation}\label{eq:invariants}
 \boxed{\begin{aligned}
 \mathcal A^{[r]}&=\mathcal A^{[1]},\\
 t_*^{[r]}(\alpha)&=t_*^{[1]}(\alpha),\\
 \mathcal S_\alpha^{[r]}&=\mathcal S_\alpha^{[1]} .
 \end{aligned}}
\end{equation}
Yet for each $0<g<1$ there is an $\varepsilon_g\in(0,1)$
such that at every
\begin{equation}\label{eq:copy-window}
 \alpha_0=(1,1,\beta),\qquad L/2<\beta<(1+\varepsilon_g)L/2<L
\end{equation}
the full Pareto boundaries differ between one and two
copies. Here $L=\tau_{12}$ for unit planar weights.
The common slice is the $12$ edge and for $r\ge2$
\begin{equation}\label{eq:forbidden-axis}
 \boxed{L/\beta<m_{[r]}=m_{[2]}\le K^2<m_{[1]} .}
\end{equation}
The upper bound $K^2$ is attainable by a conditional
measurement on two copies.

For all positive weights and $r\ge2$,
\begin{equation}\label{eq:copies}
 \mathcal C_\alpha^{[1]}\subseteq\mathcal C_\alpha^{[2]}
 =\mathcal C_\alpha^{[r]} .
\end{equation}
Every realization of a point in
$\mathcal C_\alpha^{[r]}\setminus\mathcal C_\alpha^{[1]}$
requires marginal couplings. Every realizing state has
rank at most $r-1$ and its support contains no nonzero
product vector. On two copies every such state is
therefore pure and entangled.
\end{theorem}
\begin{proof}
\emph{Invariants.}
The individual region is unchanged by \eqref{eq:upward},
the minimum by \eqref{eq:largest}. At equal overlaps
Theorems~\ref{thm:transfer} and \ref{thm:preserve}
give $\mathfrak L_\alpha\subseteq\mathfrak I_X$ for
the individual vector $X$ of the qubit optimum $N_*^{(2)}$.
Corollary~\ref{cor:rigidity} gives
\begin{equation}\label{eq:copies-realizations}
 \mathfrak L_\alpha=\mathfrak I_X
 =\bigl\{(N_{*,j}^{(2)}\otimes I_r)_{j=1}^3\bigr\}.
\end{equation}
Tensor the qubit effects with $I_r$ and retain their
readouts. Only the reduced qubit state enters the loss.
Every maximizing reduction $\rho_0$ is pure, forcing support
in $\operatorname{ran}\rho_0\otimes\mathbb C^r$. The maximizing
states are exactly $\rho_0\otimes\omega$ for arbitrary
multiplicity states $\omega$, proving equality of slices.

\emph{Two copies suffice.}
More generally one can truncate each eigenvalue
multiplicity $m$ of $V$ in \eqref{eq:operators} to
$\min(m,2)$ without changing $\mathcal C_\alpha$.
By \eqref{eq:test} take a pure witness. In each sector
its component is $|0\rangle\otimes u+|1\rangle\otimes v$.
Choose a multiplicity basis whose first $\min(m,2)$
vectors span a subspace containing $u,v$. Compress the
joint effects to the direct sum of the retained sectors.
The loss cannot increase and the witness still attains
it. Conversely, on each omitted copy duplicate
the compression to an identical retained block and use
\eqref{eq:direct-max}. Tensoring a single-copy measurement
then proves \eqref{eq:copies}. Equal absolute overlaps alone need
not give equal eigenvalues.

\emph{Necessary couplings and states.}
If the marginals were block diagonal in any multiplicity
basis, \eqref{eq:direct-states} would give a one-copy
witness, even with coupled joint effects. By
\eqref{eq:test} a product vector in the support of a
realizing state would also give one by compression along
its multiplicity factor. Write support vectors as pairs
$(u,v)$ in $\mathbb C^r\oplus\mathbb C^r$. Projection onto
$u$ is injective since $(0,v)$ is a product, so the rank
is at most $r$. At equality the support would be the graph
of a complex linear map $u\mapsto v$. An eigenvector gives
a product, a contradiction.

\emph{One copy near the axial threshold.}
Set $e=\sqrt L=(\sqrt{1+\Delta}-1)/\sqrt2$,
$\epsilon=2\beta/L-1$ and $D=\sqrt2/e>4$.
The balanced pair with constant third sign gives
$(0,0,4)$ for $\epsilon\ge0$ (Sec.~\ref{sec:axial}).
As $\epsilon\downarrow0$ we claim, uniformly over
one-copy realizations including biased ones,
\begin{equation}\label{eq:one-slope}
 \sqrt{m_{[1]}}\ge 2-\frac{2(D-2)}{D-4}\epsilon
 -O_g(\epsilon^2).
\end{equation}

In Sec.~\ref{sec:axial} take $\delta=0$ and put $u=\xi-1$.
Then $|u|=z\le w\le256\epsilon$ by \eqref{eq:axial-est}
and the estimate following it.
Expanding $|\bm a_3-b\bm r|^2\le w^2$ gives
$0\le b^2-\xi^2\le w^2-u^2$. Thus $b=\xi+O(w^2)$
and $T=6u-2w+O(w^2)$ uniformly over measurements and
inputs at fixed $g$. In \eqref{eq:axis-trace}
use $2(1-f)\ge w-\sqrt{w^2-u^2}$ and drop the
nonnegative quadratic term on the left. This gives
\begin{align*}
 2\epsilon+O(\epsilon^2)
 &\ge(D+1)w-3u-D\sqrt{w^2-u^2}\\
 &=\frac{D-4}{D-2}(w-u)\\
 &\quad+\frac{[(D-2)\sqrt{w+u}-D\sqrt{w-u}]^2}{2(D-2)} .
\end{align*}
As $k=b+1-w\ge2-(w-u)$ and $D>4$, this proves
\eqref{eq:one-slope} without assuming differentiability
of any optimizer.

\emph{A conditional measurement on two copies.}
Use the balanced pair \eqref{eq:pairparent} with
$p=q=1/\sqrt2$, $\chi=g/\sqrt{1+\Delta}$ and Pauli
matrices $\sigma_x,\sigma_y$ along $\bm u_1,\bm u_2$.
Take $A_3^{(2)}=\sigma_z=-\mathrm i\sigma_x\sigma_y$,
reversing target and report together if needed.
Let the pair signs select a spin on the multiplicity
space. Report $(a,b,l)$ from the resulting joint effects.
For $\chi<h<1$ put $v=\sqrt{(1-h^2)(1-\chi^2/h^2)}$ and
\begin{align}
 D_{ab}&=-\frac{(h+ab\chi/h)\sigma_z+
 v(a\sigma_x-b\sigma_y)/\sqrt2}{1+ab\chi},\nonumber\\
 G_{abl}&=G^{12}_{ab}\otimes (I+lD_{ab})/2 .
 \label{eq:copy-parent}
\end{align}
Indeed $(h+ab\chi/h)^2+v^2=(1+ab\chi)^2$, so $D_{ab}^2=I$.
The denominator cancels the pair factor in
\eqref{eq:pairparent}. Summing over the signs gives
$H_1=-e\sigma_x\otimes I$, $H_2=-e\sigma_y\otimes I$ and
\begin{equation}\label{eq:coupled-residual}
 E=-H_3=\sigma_z\otimes I+hI\otimes\sigma_z+
 \tfrac v2(\sigma_x\otimes\sigma_x-\sigma_y\otimes\sigma_y).
\end{equation}
Choose $h$ near one by
\begin{equation}\label{eq:copy-tuning}
 K^2=(1+h)^2+v^2,\quad
 \beta=\frac{L}{K^2}\left(1+\frac{4h^2+v^2}{4h+v^2}\right).
\end{equation}

\emph{Maximizing inputs.}
The conditional spin couples the copies. To see why all
the loss falls on the axis, allow any $h,v>0$ in
\eqref{eq:coupled-residual} and planar residual length
$e'>0$. The only maximizing allocation is $(0,0,K^2)$ if
\begin{equation}\label{eq:parity-condition}
 (e')^2\left(1+\frac{4h^2+v^2}{4h+v^2}\right)\le\beta K^2 .
\end{equation}
Our tuning \eqref{eq:copy-tuning} gives equality at $e'=e$.

With $\Pi=\sigma_z\otimes\sigma_z$ and $C=2h+v^2/2$
we have $E^2=(K^2-C)I+C\Pi$.
For a planar Pauli matrix $P=a\sigma_x+b\sigma_y$, $a^2+b^2=1$,
the anticommutator of $P\otimes I$ and $E$ equals
$2hP\otimes \sigma_z+vI\otimes(a\sigma_x-b\sigma_y)$. It anticommutes
with $\Pi$ and squares to $(4h^2+v^2)I$. For $u^2+z^2=1$
it follows that
\begin{align*}
 &\|e'uP\otimes I+\sqrt{\beta}zE\|^2\\
 &\quad\le \beta z^2 K^2+
 (e')^2 u^2\left(1+\frac{4h^2+v^2}{4h+v^2}\right).
\end{align*}
Indeed the nonscalar part of the square has norm
$\sqrt{a_0^2+b_0}$ with $a_0=\beta z^2 C$ and
$b_0=(e')^2u^2\beta z^2(4h^2+v^2)$. For $uz\ne0$ the bound
is strict by $\sqrt{a_0^2+b_0}<a_0+b_0/(2a_0)$.
At $z=0$ the squared norm is $(e')^2<\beta K^2$.
Thus only $z=\pm1$ reaches $\beta K^2$.
By the duality in \eqref{eq:test}, every maximizing
state is supported on one of the simple eigenspaces
of $E$ at $\pm K$ in the $\Pi=1$ subspace. In the basis
$|00\rangle,|11\rangle$ the even block is
$(1+h)\sigma_z+v\sigma_x$. Take
$(K+1+h,v)/\sqrt{2K(K+1+h)}$ and its orthogonal
partner. Both are entangled and give $(0,0,K^2)$ since
the planar operators exchange parity subspaces.

\emph{Comparing the rates.}
With $d=1-h$, the functions $v^2,K,\epsilon$ from
\eqref{eq:copy-tuning} are analytic near $d=0$. Since
$v^2=2(1-\chi^2)d+O_g(d^2)$,
\[
 K^2=4-2(1+\chi^2)d+O_g(d^2),\quad
 \beta K^2/L=2-d+O_g(d^2).
\]
Thus $\epsilon=\chi^2d/2+O_g(d^2)$ has positive derivative
at zero. Its local analytic inverse gives $h$ for every
sufficiently small positive $\epsilon$ and
\[
 K=2-\frac{1+\chi^2}{\chi^2}\epsilon+O_g(\epsilon^2).
\]
The decrease is steeper than in \eqref{eq:one-slope},
since $\chi^2=1-\Delta$ and
\[
 \frac{1+\chi^2}{\chi^2}-\frac{2(D-2)}{D-4}
 =\frac1{\chi^2}-\frac D{D-4}>0
\]
by $D\Delta=2(1+\sqrt{1+\Delta})>4$.
At fixed $g$ both remainders are bounded by constants
times $\epsilon^2$. Choose $\varepsilon_g$ small enough
for $\chi<h<1$ and strict separation throughout
\eqref{eq:copy-window}.

Compactness gives the axial minima. The shared $12$ edge
exhausts each slice by \eqref{eq:invariants} and
Corollary~\ref{cor:base}, excluding $y_3=L/\beta$ on
the axis. This proves \eqref{eq:forbidden-axis}.
Any dominator of an axial point must itself be axial,
so each minimum is globally Pareto optimal. In particular
$\operatorname{Min}\mathcal C_{\alpha_0}^{[2]}\ne
\operatorname{Min}\mathcal C_{\alpha_0}^{[1]}$.
\end{proof}

Thus even the entire individual region, the minimum loss
and the full slice for \emph{every} positive weight vector
do not determine the common-state Pareto boundaries.
Throughout \eqref{eq:copy-window}, adding $\mathsf A(1)$
to $\mathsf A(g)$ fills the triangle
(Corollary~\ref{cor:compare}). Duplicating $\mathsf A(g)$
leaves only the edge on that plane. The gain occurs
strictly above it and requires both marginal couplings
and an entangled input.

Appendix~\ref{app:coupled-axis} gives explicit separating
weights at small overlap and a gain over both local
minima for unequal blocks. For any $0<g<1$ at
$(1,1,L/2)$ a Bell state improves on both local axial
minima of four for \emph{opposite} axial targets
(Appendix~\ref{app:bell}). These equal-overlap blocks
are inequivalent. A unitary fixing the planar pair
is scalar and cannot reverse the axis.

\section{Conclusions}\label{sec:conclusions}

For qubits each individual Pareto point fixes the
marginals. The residuals are orthogonal in F.
In T one planar sign must be copied, up to relabeling.
Both properties hold at the transition. Complete Pareto
triangles correspond to the positive points of
$\overline{\mathrm F}$ and non-edge minimum-loss segments
to the strict interior of T.

Only on $[L,U]$ are the optimal weighted residuals
orthogonal and equally long. Every pure input then
maximizes the loss. Outside this interval a circle of
maximizing inputs traces a segment. Above $U$ the axial
and maximal planar losses still agree, but only one planar
direction up to sign attains the latter. Higher-loss Pareto
points approach the whole segment. For real algebraic data
the tests in Secs.~\ref{sec:beyond} and \ref{sec:fd-common}
decide global Pareto optimality and recover measurements
and inputs even where we give no general parametrization.

In finite dimensions a critical block, with the least
absolute planar overlap $g_-$, fixes $\mathcal A$.
On a noncritical block, alignment of residuals can
amplify their combined effect on one input. Both extreme
overlaps enter $t_*=\max\{t_-,t_+\}$. Active blocks have
local minimum $t_*$ and supply precisely the allocations shared by
all scalar optima. Inactive blocks have smaller minima,
leaving freedom to redistribute the loss. The triangle
is complete with $Q\in\operatorname{Min}\mathcal A$ exactly when
the critical block is active and isotropic.

Corollary~\ref{cor:compare} compares $\mathsf A(g)$ with
$\mathsf A(g)\oplus\mathsf A(1)$ for any $0<g<1$.
Their individual regions coincide. At fixed positive
planar weights and $U_{\rm f}<\alpha_3\le U$, the
noncritical block is active and raises the minimum.
At $L/4\le\alpha_3<L$ it is inactive. Both minima equal
$L$, yet adding the block expands the minimum-loss slice
from one edge to the entire triangle. At $\alpha_3=L/4$ this
requires changing the apparatus (Corollary~\ref{cor:coincident}).
In the different system of Fig.~\ref{fig:noncritical}(b)
one apparatus covers the triangle, yet only a median is
shared by all scalar optima.

The weights select the maximizing states and can thus
change $\mathcal C_\alpha$ itself. Theorem~\ref{thm:copies}
compares two fixed systems across all weights.
For each $0<g<1$ one qubit block and two identical copies
agree on $\mathcal A$, $t_*(\alpha)$ and $\mathcal S_\alpha$
for \emph{every} positive weight vector. Yet there is an
$\varepsilon_g\in(0,1)$ such that their full boundaries
differ at \emph{every} $\alpha=(1,1,\beta)$ with
$L/2<\beta<(1+\varepsilon_g)L/2$, where $L$ is the planar
pair minimum at unit weights.

Throughout this interval the second copy lowers the least
axial error at zero planar errors. Both axial minima lie
strictly above the common supporting plane. The measurement
in \eqref{eq:copy-parent} gives an attainable upper bound
$K^2$ on the two-copy minimum, already below the one-copy
minimum. Any such gain on two copies requires
marginals coupling the copies and a pure input entangled
across the qubit and its multiplicity space. The entire
individual error region, even together with the minimum
losses and complete minimum-loss slices for all positive
weights, is therefore insufficient to determine the
full common-state Pareto boundaries.

\begin{acknowledgments}
We acknowledge support from the Quantum Science and
Technology--National Science and Technology Major Project
(2021ZD0300804). OpenAI Codex assisted with the mathematical
analysis, literature comparisons, figure code, and
preparation of this manuscript.
\end{acknowledgments}

\appendix

\section{Marginal and joint-effect freedom}\label{app:freedom}

Take a critical point with $s,p,q>0$ and lift it by
\eqref{eq:sum} to two identical noncritical blocks.
Their first error is strictly below its bound by
\eqref{eq:ordering}. With small probability replace
report 1 there by a constant, introducing bias, or by
the outcome of measuring $\sigma_x$ on the multiplicity
space alongside the qubit, coupling the blocks in the
$\sigma_z$ basis. The individual vector is unchanged
by continuity and \eqref{eq:block-norm} on the critical
space and its complement.

\emph{Freedom in the joint effects.}
Even on $\mathcal H_*$ joint effects can couple blocks.
For two identical qubits in F ($0<g<1$), use $\Gamma,\gamma$
from \eqref{eq:blockparent} and the parity perturbation of
Theorem~\ref{thm:atlas} with $0\le\lambda\le1-\gamma$,
\begin{equation}\label{eq:coupled-effects}
 G_\nu=\frac{I+(\Gamma\nu)\cdot\bm\sigma}{8}
 \otimes[(1+\gamma\nu_1\nu_2)I+\lambda\nu_1\nu_2\nu_3 \sigma_x].
\end{equation}
Both factors are positive semidefinite. The parity term
cancels in normalization and all first moments, preserving
the marginals tensored with $I$. For $\lambda>0$ the effects
couple the copies in the multiplicity $\sigma_z$ basis.

\section{A segment on the bisector}\label{app:bisector}

At $g=4/5$ copy the bisector $\bm v\parallel\bm a_1+\bm a_2$
by \eqref{eq:copyparent} with
\begin{equation}\label{eq:bisector-example}
 \alpha=(1,1,8(3+\sqrt{10})^2),\quad
 s=1/\sqrt{10},\quad c=3/\sqrt{10}.
\end{equation}
Here $p=q=1/\sqrt2$, $\chi=\sqrt{2/5}>s$ and
$\bm a_j\cdot\bm v=3/\sqrt{10}$ for $j=1,2$. Thus
$d_j=2/\sqrt{10}$ and $B_1\cdot B_2=3/10$.
The transverse terms cancel in \eqref{eq:copy} and
$2d_j^2=\alpha_3(1-c)^2=4/5=t_*$. The inequalities
\eqref{eq:copy-gaps} reduce to $2/5<1/2<4/5$.
The inputs \eqref{eq:segment-states} give
$y=(2z/5,2z/5,(1-z)(1-3/\sqrt{10})^2)$.
The shares $y_j/Q_j$ trace $(z/2,z/2,1-z)$ for every
interior bisector copy at equal planar weights, losing
the endpoint information in \eqref{eq:segment-inverse}.

\section{Two different complete triangles}\label{app:noncritical}

In Fig.~\ref{fig:noncritical} compare
$\mathsf A(4/5)\oplus\mathsf A(g)$ at $g=9/10$ and $24/25$.
Both have the same critical block. By \eqref{eq:upward}
their entire individual regions coincide, with boundary
shown in Fig.~\ref{fig:charts}. Set $p=q=s=c=1/\sqrt2$,
strictly inside F since $\chi=\sqrt{2/5}<s<1$.
Equation~\eqref{eq:chart-f} gives a common point and ray,
\begin{equation}\label{eq:fixed-X}
 \begin{gathered}
 e=2/\sqrt5-1/2,\qquad f=1-1/\sqrt2,\\
 X=(e^2,e^2,f^2),\qquad \alpha=1/X .
 \end{gathered}
\end{equation}
At $u=1/2$, \eqref{eq:second-test} requires
$\sqrt{1+g}\le1+e$ at unit loss. Conversely, copy the
bisector $\bm v\parallel\bm a_1+\bm a_2$ by \eqref{eq:copyparent}
at these $s,c$. The eigenvalues of $M$ along the two
bisectors and the axis are
\[
 (\sqrt{1+g}-1)^2/e^2,\qquad (1-g)/e^2,\qquad 1 .
\]
For $g\ge9/10$ the second is below one. Thus
\[
 9/10<g_{\max}(X)=(1+e)^2-1=1/20+2/\sqrt5<24/25 .
\]
At $9/10$ both planar eigenvalues are strictly below one.
Decreasing $s$ slightly and increasing $c$ therefore gives
$t_+<1=t_-=t_*$. Hence $Q=X$ and every scalar optimum
covers the triangle by Theorem~\ref{thm:transfer}.

At $24/25$ the common direction requires a radius $R>1$.
The left side of
\begin{equation}\label{eq:bisector-root}
 \sqrt2\,s_R+Re=7/5,\quad c_R=1-Rf,\quad s_R=\sqrt{1-c_R^2}
\end{equation}
increases through $7/5$ on $[1,2/(5e)]$. Copying the
bisector at this root gives eigenvalues
$R^2,1/(25e^2),R^2$ and saturates \eqref{eq:second-test}
at $u=1/2$. Hence
\[
 t_*=R^2\simeq1.01385094,\qquad Q=R^2X .
\]
Only the second block is active. In \eqref{eq:segment}
we have $d_1=d_2=Re/\sqrt2$, so the circle
\eqref{eq:segment-states} traces the median $y_1=y_2$.
Every scalar optimum covers it, and the direct sum of
local optima realizes only this median [Eq.~\eqref{eq:shared-slice}].

Keep this copied readout. On the critical block use
$\bm n_j=\bm a_j-R\sqrt{X_j}\bm u_j$ in the frame
\eqref{eq:pairaxes}. The planar columns are $(a,b),(b,a)$
with $b=1/\sqrt5<a=2/\sqrt5-Re<1/2$.
Then $\Lambda=\sqrt2\,a<1/\sqrt2$ and $0<c_R<1/\sqrt2$,
so \eqref{eq:mixparent} applies. The weighted residuals
$R\bm u_j$ let the critical inputs \eqref{eq:states}
cover the larger triangle with this fixed apparatus.
It is the full boundary by \eqref{eq:radial}, even against
biased or coupled competitors.

Here $X$ dominates $Q$ and
$\mathfrak L_\alpha\cap\mathfrak I_X=\varnothing$.
Indeed the shared axial vertex forces each scalar
optimum's third individual error to be $Q_3>X_3$ by
\eqref{eq:fixed-device-bounds}. Other individual optima give
\begin{equation}\label{eq:median-sides}
 D_\alpha=\{y\in\Sigma_\alpha:y_1=y_2\ \text{or}\ y_1y_2=0\}.
\end{equation}

Such an optimum is scalar optimal since the whole
boundary lies on the plane. Its individual vector $Y$
has $Y\le Q$, $Y_3=Q_3$. Corollary~\ref{cor:rigidity}
separates the blocks. The critical point lies in F at
$s_R$ since $Y_1+Y_2\le2(Re)^2<8/25<2/5$ by
\eqref{eq:transition}. Its weighted eigenvalues are
$\alpha_jY_j$. At most one planar value ties the axial
one since $X$ dominates $Q$. Thus by \eqref{eq:direct-states}
it adds at most one side to the median.

Conversely, start at $p=q$ on the critical curve at
$s_R$. Both planar errors are $(2/\sqrt5-s_R/\sqrt2)^2<e^2$.
Decrease $p$ until $Y_1=Q_1$. This is possible since at
$p=0$ the first error is at least $9/25$ and $Y_2$
decreases (Theorem~\ref{thm:atlas}). Along this arc both errors bound
the corresponding errors of the active copy. Indeed \eqref{eq:planar-bound}
with $\bm y_i=\bm u_i/\sqrt2$ in
the original symmetric frame gives
$\sqrt{Y_1}+\sqrt{Y_2}\ge4/\sqrt5-\sqrt2\,s_R$.
By \eqref{eq:bisector-root} each planar error is at least
$(4/\sqrt5-7/5)^2>1/10$, whereas the copy gives
$(Re)^2/2+1/50<1/10$. Combine \eqref{eq:blockparent} with
this copy. The symmetric choice gives only the median.
At the tie the critical maximizing circle adds the $13$
side. Exchanging indices gives the other side, proving
\eqref{eq:median-sides}.

\section{Filling the triangle at unchanged loss}\label{app:filled-edge}

Add $\mathsf A(24/25)$ to the qubit of Fig.~\ref{fig:segments}(b)
at $L=(2/\sqrt5-1/\sqrt2)^2$, $\alpha=(1,1,L/2)$.
Retain the balanced pair and fair third sign giving
the $12$ edge at loss $L$ (Corollary~\ref{cor:base}).
In a rotated frame on the new block use
\begin{equation}\label{eq:filled-example}
 \begin{aligned}
  A'_1&=(4\sigma_x+3\sigma_y)/5,\quad A'_2=(3\sigma_x+4\sigma_y)/5,\\
  A'_3&=\sigma_z,\qquad N'_3=(1-\sqrt2)\sigma_z,\\
  N'_1&=A'_1-\sqrt L\,\sigma_x,\quad N'_2=A'_2-\sqrt L\,\sigma_y .
 \end{aligned}
\end{equation}
Since $3/5<4/5-\sqrt L<5/8$, the cost
$\Lambda=\sqrt2(4/5-\sqrt L)$ gives
$\Lambda^2+(\sqrt2-1)^2<1$. Use \eqref{eq:mixparent}
with $c=\sqrt2-1$ and reverse the third report.
On this block every pure input $(r_x,r_y,r_z)$ gives
$(Lr_x^2,Lr_y^2,2r_z^2)$ at loss $L$. The critical
lower bound thus stays sharp,
and one fixed apparatus covers the full triangle.
By \eqref{eq:radial} this is the entire boundary.

The individual region is unchanged by \eqref{eq:upward}.
In both systems $(L,L,1)$ dominates $Q=(L,L,2)$, so
neither satisfies \eqref{eq:transfer-condition}. The
added block is inactive since its balanced pair and
fair third sign give loss $\max\{(4/5-1/\sqrt2)^2,L/2\}<L$.
Only the edge remains shared.

\section{Three coverage tests in dimension four}\label{app:coverage}

Take the two blocks $\mathsf A(0)$ and $\mathsf A(1)$ of
\eqref{eq:example}. With $L_-=(1-1/\sqrt2)^2$, weights
$(1,1,L_-/4)$ allow only pointwise coverage by
Corollary~\ref{cor:coincident}.
The axial vertex $(0,0,4)$ forces a deterministic wrong
third sign on its input. Keep the balanced pair and fair
third sign on block 1. On block 2 copy the exact planar
sign and report $-1$ on the axis. Its positive pole attains
the vertex.

\emph{Equal weights.} With $\alpha_j=1$,
block 1 gives $t_1=(1-1/\sqrt3)^2$. On block 2 the copy
$r=c=1/\sqrt2$ has loss $2(1-1/\sqrt2)^2<t_1$.
Every scalar optimum therefore covers the triangle.
Yet $N_j=A_j/\sqrt3$ on both blocks, compatible by
\eqref{eq:mixparent}, gives the same individual point
$Q=(t_1,t_1,t_1)$ with loss $2t_1$ on block 2, violating
\eqref{eq:joint-bound}.

\emph{Large axial weight.}
At $\alpha=(1,1,2048)$ take $r=9/41$ in the construction
following Corollary~\ref{cor:coincident}. Then $c=40/41$,
$t_*=2048/1681$ and $a=1-32\sqrt2/41<0$. The copy
on block 2 supplies the median. On block 1 the choice
$(0,0,\sigma_z)$ adds nothing, while
$(a\sigma_x,a\sigma_y,c\sigma_z)$ fills the triangle by
\eqref{eq:states} since $1-a=\sqrt{2048}(1-c)$ and
$2a^2+c^2<1$. The intercept vector is dominated by $(1,1,0)$.

Here $D_\alpha$ is just the median. Indeed an individual
optimum on the slice must separate the blocks by
Corollary~\ref{cor:rigidity}. The active block gives the
axial vertex, fixing the third individual error at $Q_3$
by \eqref{eq:fixed-device-bounds}. Thus
\eqref{eq:orthatlas} gives on block 1
\[
 (\gamma_1 \sigma_x,\gamma_2 \sigma_y,c\sigma_z),\qquad
 \gamma_1^2+\gamma_2^2=r^2,\quad \gamma_i\ge0 .
\]
Only the axial poles maximize here since
$(1-\gamma_i)^2\le1<t_*$. Conversely each such choice
works since $\gamma_i\le r$ bounds the planar errors of
the copy by those on block 1. Neither apparatus above
has this form. In particular, $(0,0,\sigma_z)$ is
individually Pareto optimal on block 1, but pairing it
with the copy gives $(1,1,1/1681)$, dominated by $(1,1,0)$.

\section{Explicit weights for small overlaps}\label{app:coupled-axis}

In the notation of Sec.~\ref{sec:axial} let $d_0=10^{-3}$,
$0<2g\le d_0^3$, $\Delta=\sqrt{1-g^2}$ and
$e_0=1-1/\sqrt2$. Use working weights
\begin{equation}\label{eq:separate-weights}
 (1,1,\beta_0),\qquad \beta_0=\tfrac12 e_0^2(1+d_0^2/2).
\end{equation}
Start from $(\sigma_x,\sigma_y,\sigma_z)\otimes I_2$.
Write $T_j$ for the change in the sole modified target,
with $j$ in the working order.
\begin{enumerate}
\item For identical copies keep the original order and
replace $\sigma_y$ by $g\sigma_x+\Delta \sigma_y$ on both blocks ($j=2$).
Here $\widetilde g=g$ and $\delta=0$.
\item For unequal blocks take $(\sigma_x,g_k\sigma_x+\Delta_k \sigma_z,\sigma_y)$
in the original order with weights $(1,\beta_0,1)$ and
$(g_1,g_2)=(g/2,g)$. Reorder targets, weights and errors
as $1,3,2$. Thus $j=3$ and the tested pair is $\sigma_x,\sigma_y$.
Here $\widetilde g=0$, $e=e_0$ and
$\delta=\sqrt{2(1-\Delta_k)}$ on block $k$.
\end{enumerate}
In both cases $\|T_j\|\le\sqrt{2(1-\Delta)}<2g$.

\emph{A common joint measurement.}
With $h_0=1-d_0$ and $w_0=\sqrt{1-h_0^2}$, use the
balanced $F_{ab}=G^{12}_{ab}$ of \eqref{eq:pairparent}
at zero overlap. For $\nu=(a,b,l)$ take
\begin{align}
 D_{ab}&=-h_0\sigma_z-w_0(a\sigma_x-b\sigma_y)/\sqrt2,\nonumber\\
 G_\nu&=(1-2g)F_{ab}\otimes(I+lD_{ab})/2\nonumber\\
 &\quad+(2g I+\nu_j T_j)/8 .
 \label{eq:tilted-effects}
\end{align}
Since $D_{ab}^2=I$ and $\|T_j\|<2g$, these are positive
and sum to $I$. Report $(a,b,l)$ or $(a,l,b)$, respectively.
The last term contributes $T_j$ to marginal $j$ alone,
canceling the target change.
With $e'=e_0+\sqrt2g$ and $(h,v)=(1-2g)(h_0,w_0)$,
$H_1=-e'\sigma_x\otimes I$, $H_2=-e'\sigma_y\otimes I$,
and $H_3$ is given by \eqref{eq:coupled-residual} in
working order. Put $K^2=(1+h)^2+v^2$.

The fraction in \eqref{eq:parity-condition} decreases
under the common scaling of $h_0,w_0$, while
$(1-2g)\sqrt{4-2d_0}\le K<\sqrt{4-2d_0}$ and
$e'\le(1+6g)e_0$. Since
\[
 \frac{2}{4-2d_0}\left(1+\frac{4h_0^2+w_0^2}{4h_0+w_0^2}\right)
 =1+\frac{d_0^2}{4h_0+w_0^2}<1+d_0^2/3 ,
\]
the left side of \eqref{eq:parity-condition} is strictly
below $\beta_0 K^2$ if
\[
 (1+d_0^2/3)(1+6g)^2
 <(1+d_0^2/2)(1-2g)^2 ,
\]
which holds even at $2g=d_0^3$. Thus the two even
eigenstates from the proof of Theorem~\ref{thm:copies}
give the sole maximizing allocation $(0,0,K^2)$ in
working order.

\emph{Comparison with each single block.}
On either individual block $e\ge e_0-g^2$ by the pair
formula and $\delta\le2g$. Hence $e_0^2/e^2\le1+10g^2$,
and $\epsilon_++\delta<0.51d_0^2$. By \eqref{eq:axis-bound},
\[
 k\ge2-512(0.51)d_0^2>\sqrt{4-2d_0}.
\]
For identical copies $L/2<\beta_0<L$, so the $12$ edge
persists and we obtain the explicit gap
\[
 m_{[2]}\le K^2<4-2d_0<m_{[1]} .
\]
For unequal blocks this excludes $y_1=y_3=0$,
$y_2\le4-2d_0$ on each block. The coupled witness gives
$(0,K^2,0)$. By \eqref{eq:tie} the $13$ pair is protected
on both blocks since $g<1/\sqrt2$ and $\beta_0<e_0^2$.
Hence the slice remains the $13$ edge by
Theorem~\ref{thm:preserve}.

In this second case the $y_2$ axis still meets each local region.
With the balanced $13$ pair, copy sign 1 for target 2 with probability
$\sqrt2 g_k$ and otherwise report $-1$. For $z=\langle \sigma_z\rangle$
the loss is at most
\[
 e_0^2(1-z^2)+\beta_0(\Delta_k z+1-\sqrt2 g_k)^2 .
\]
This concave quadratic has positive derivative at $z=1$
since $2\beta_0=e_0^2(1+d_0^2/2)$ and $2g_k\le d_0^3$. That pole reaches
the bound with only the second error nonzero. By compactness
the new axial minimum exists and is Pareto optimal, since
any dominator would be on the same axis. Being below both
local minima, it requires marginal couplings by
\eqref{eq:direct-states}.

\section{Opposite axial targets}\label{app:bell}

For $0<g<1$ use the planar pair $A_1,A_2$ of
\eqref{eq:pairaxes} with $p=q=1/\sqrt2$ and
$\chi=g/\sqrt{1+\Delta}$, $\Delta=\sqrt{1-g^2}$.
Use Pauli matrices $\sigma_x,\sigma_y$ along the
balanced residual axes and put $\sigma_z=-\mathrm i\sigma_x\sigma_y$.
With $e=\sqrt L=(\sqrt{1+\Delta}-1)/\sqrt2$ take
\[
 (A_1\otimes I,A_2\otimes I,\sigma_z\otimes\sigma_z),\quad
 \alpha=(1,1,e^2/2).
\]
Put $w=2/(3-\chi)$. Refine the pair effects
\eqref{eq:pairparent} by measuring $D_{ab}$ on the
second factor and report $(a,b,l)$,
\begin{equation}\label{eq:bell-parent}
 D_{ab}=-\tfrac{w}{\sqrt2}(a\sigma_x-b\sigma_y),\quad
 G_{abl}=G^{12}_{ab}\otimes\tfrac{I+lD_{ab}}2 .
\end{equation}
The Bell input $(|00\rangle+|11\rangle)/\sqrt2$ realizes
$(0,0,(1+w)^2)$ as proved below. Each local axial minimum
is four by \eqref{eq:bias-axis}, whereas the joint system
has axial minimum $m$ satisfying
\begin{equation}\label{eq:bell-gap}
 2<m\le(1+w)^2<4 .
\end{equation}
Indeed $Q_3=2$ and the preserved $12$ edge in
Theorem~\ref{thm:preserve} excludes the axial vertex.
Compactness gives the strict lower bound. Attaining the
upper bound suffices to separate the joint system from
both individual blocks.

As $2/3<w<1$ and $D_{ab}^2=w^2 I$, this is a valid
refinement. Its residuals are $H_1=-e\sigma_x\otimes I$,
$H_2=-e\sigma_y\otimes I$ and $H_3=-E$ with
\[
 \begin{aligned}
 E={}&\sigma_z\otimes\sigma_z
 +\tfrac w2(\sigma_x\otimes\sigma_x-\sigma_y\otimes\sigma_y)\\
 &+\tfrac{w\chi}2(\sigma_y\otimes\sigma_x-\sigma_x\otimes\sigma_y).
 \end{aligned}
\]
Indeed the pair marginals on the first factor are
$(\sigma_x+\chi\sigma_y)/\sqrt2$ and
$(\chi\sigma_x+\sigma_y)/\sqrt2$. In parity bases
$(00,11)$ and $(01,10)$ this gives
$E=(I+w\sigma_x)\oplus(-I+w\chi\sigma_y)$.
The Bell input has eigenvalue $A=1+w$ and zero planar means.

Let $p_{\rm e}$ be the even parity mass and
$u=\min(p_{\rm e},1-p_{\rm e})$. Every unit planar Pauli
operator on the first factor exchanges parity subspaces.
Its absolute mean is at most $2\sqrt{p_{\rm e}(1-p_{\rm e})}$
by Cauchy--Schwarz on a purification. Since $w\chi=3w-2$,
the spectral endpoints give, with $B=4-2w$,
\[
 |\langle E\rangle|\le\max\{A-B(1-p_{\rm e}),3w-1-2wp_{\rm e}\}\le A-Bu .
\]
For the last step compare the affine bounds at
$p_{\rm e}=0,1/2,1$. Maximizing over planar directions
bounds the loss in units of $e^2/2$ by
\begin{align*}
 8u(1-u)+\langle E\rangle^2
 &\le A^2+(8-2AB)u+(B^2-8)u^2\\
 &\le A^2 ,
\end{align*}
since $AB\ge4$ and $B^2<8$. Equality requires $u=0$,
and the odd-sector norm $3w-1<A$ excludes $p_{\rm e}=0$.
Thus only the simple top eigenstate, the Bell state, maximizes.

\end{document}